\documentclass[
 aps,
 prb,
 twocolumn,
 showpacs,
 showkeys,
 superscriptaddress,
 dvipsnames,
 10pt,
 ]{revtex4-2}

\usepackage[dvipsnames]{xcolor}
\usepackage{amsmath,amssymb}
\usepackage{graphicx}

\usepackage{hyperref}
\hypersetup{
    colorlinks=true,
    linkcolor=BrickRed,
    citecolor=PineGreen,
    urlcolor=MidnightBlue
}
    
\usepackage{etoolbox}
\usepackage{appendix}
\usepackage[capitalize]{cleveref}
\AtBeginEnvironment{appendices}{\crefalias{section}{appendix}}

\crefname{section}{Sec.}{Secs.}
\Crefname{section}{Sec.}{Secs.}
\crefname{subsection}{Sec.}{Secs.}
\Crefname{subsection}{Sec.}{Secs.}
\crefname{subsubsection}{Sec.}{Secs.}
\Crefname{subsubsection}{Sec.}{Secs.}
\crefname{appendix}{App.}{Apps.}
\Crefname{appendix}{App.}{Apps.}
\crefname{subappendix}{App.}{Apps.}
\Crefname{subappendix}{App.}{Apps.}
\crefname{table}{Table}{Tables}
\Crefname{table}{Table}{Tables}

\newcommand{\mainsectionlabel}{\arabic{section}}
\newcommand{\mainsubsectionlabel}{\arabic{section}.\arabic{subsection}}

\newcommand{\setmainsectionlabels}{%
  \renewcommand{\thesection}{\mainsectionlabel}%
  \renewcommand{\thesubsection}{\mainsubsectionlabel}%
}

\setmainsectionlabels
\makeatletter\AtBeginDocument{\renewcommand{\p@subsection}{}}\makeatother
\makeatletter\appto\appendix{\renewcommand{\p@subsection}{\thesection.}}\makeatother

\setmainsectionlabels
\makeatletter\AtBeginDocument{\renewcommand{\p@subsection}{}}\makeatother
\makeatletter\appto\appendix{%
  \renewcommand{\p@subsection}{\thesection.}%
  \crefalias{section}{appendix}%
  \crefalias{subsection}{subappendix}%
  \crefalias{subsubsection}{subsubappendix}}\makeatother
\crefname{subsubappendix}{App.}{Apps.}
\Crefname{subsubappendix}{App.}{Apps.}

\usepackage{verbatim}
\usepackage{braket}
\usepackage{tikz}
\usepackage[compat=1.1.0]{tikz-feynman}
\usepackage{soul}
\usepackage[normalem]{ulem}

\newcommand{\vk}{\mathbf{k}}

\newcommand{\Lc}{\Lambda_{\mathrm{c}}}
\newcommand{\VH}{V_{\mathrm{H}}}

\usetikzlibrary{decorations.pathmorphing, arrows.meta, decorations.markings, calc}
\allowdisplaybreaks

\newif\ifshowkeys \showkeystrue
\newcommand{\keydef}[3]{
  \definecolor{ph#1}{HTML}{#2}
  \expandafter\newcommand\csname k#1\endcsname{\mbox{\colorbox{ph#1}{\rule{0pt}{1.7ex}\rule{1.7ex}{0pt}}~#3}\hspace{0.9em plus 0.3em}}}
\keydef{SCs}{A6CEE3}{sSC$_\sigma$}   \keydef{OrbSCs}{1F78B4}{sSC$_\tau$}
\keydef{SCd}{B2DF8A}{dSC$_\sigma$}   \keydef{OrbSCd}{33A02C}{dSC$_\tau$}
\keydef{SDW}{FB9A99}{SDW}           \keydef{iSDW}{E31A1C}{iSDW}
\keydef{CDW}{FDBF6F}{CDW}           \keydef{iCDW}{FF7F00}{iCDW}
\keydef{FDW}{CAB2D6}{FDW}           \keydef{iFDW}{6A3D9A}{iFDW}
\keydef{SFDW}{FFFF99}{SFDW}         \keydef{iSFDW}{B15928}{iSFDW}
\newcommand{\phasekey}[1]{\ifshowkeys\par\smallskip{\centering\footnotesize\setlength{\fboxsep}{0pt}#1\par}\fi}

\begin{document}


\title{
    Hund's coupling in SU($N$)$\times$SU($M$) Hubbard models at Van Hove filling:\\ parquet and truncated-unity renormalization group
}

\newcommand{\TUM}{\affiliation{School of Natural Sciences, Technische Universit\"at München, D-85748 Garching, Germany}}

\newcommand{\MPI}{\affiliation{Max Planck Institute for Solid State Research, D-70569 Stuttgart, Germany}}

\newcommand{\RUB}{\affiliation{Institute for Theoretical Physics III, Ruhr-University Bochum, D-44801 Bochum, Germany}}

\author{Hannes Braun}       \MPI\TUM
\author{Michael M. Scherer} \RUB
\author{Laura Classen}       \MPI\TUM

\begin{abstract}
Multicomponent fermions with enlarged internal symmetry occur in moir\'e materials, multi-orbital compounds and cold-atom systems.
In many of these systems an SU($NM$) symmetry is reduced to SU($N$)$\times$SU($M$) by an on-site Hund's exchange $V_{\mathrm{H}}$ between the spin and flavor sectors.
We study how this symmetry breaking reshapes the competition between ordering tendencies at Van Hove filling on the square and triangular lattices.
We use a parquet renormalization group approach for the Van Hove patches and  truncated-unity functional renormalization group calculations for a resolution of the full Brillouin zone.
On the square lattice, increasing the number of components drives a transition from spin-density-wave order to an imaginary charge-density wave, a staggered-flux state of orbital loop currents, above a critical number of components $(NM)^{\mathrm{crit}}$.
This number is $3$ in the patch model and grows significantly once the full momentum dependence is included, e.g., to $11$ at $U = 3t$.
A Hund's coupling of either sign confines the staggered-flux state to a narrow window around $V_{\mathrm{H}} = 0$.
Outside this window, the sign of $V_{\mathrm{H}}$ decides between spin- and flavor-density-wave order.
When $N \neq M$, the larger multiplicity can stabilize imaginary flavor-density waves for $N>M$ and imaginary spin-density waves for $M>N$, which correspond to flavor or spin loop currents.
On the triangular lattice, the weaker nesting lets $d$-wave superconductivity compete at small $NM$ in the patch model.
With the full momentum dependence, however, density waves dominate. Overall,
Hund's exchange acts as a symmetry-selective tuning knob for spin, flavor, and loop-current order in multicomponent Van Hove systems such as moir\'e transition-metal dichalcogenides and alkaline-earth cold atoms.
\end{abstract}

\maketitle

\section{Introduction}\label{sec:introduction}

Multicomponent fermionic systems with enlarged internal symmetries can facilitate interesting many-body behavior in both solid-state and ultracold-atom physics.
In quantum materials, spin, valley, orbital, and layer degrees of freedom generate multiple fermionic flavors of interacting electrons often describable via generalized Hubbard models.
In suitable limits, these flavors were argued to combine into an enlarged SU($N$) symmetry, for example, in orbitally degenerate transition-metal compounds~\cite{khaliullinOrbitalOrderFluctuations2005}, fullerides~\cite{gunnarssonHubbardModelOrbital1997}, moiré graphene and transition-metal dichalcogenides~\cite{makSemiconductorMoireMaterials2022,liaoCorrelatedInsulatingPhases2021,PhysRevLett.121.087001}, and effective models of iron pnictides~\cite{stanescuOrbitalFluctuationMechanism2008}.
Most notably an underlying SU(4) symmetry was considered in spin-orbital oxides and honeycomb magnets~\cite{liSU4TheorySpin1998,kugelSpinorbitalInteractionFacesharing2015,yamadaEmergent$mathrmSU4$Symmetry2018}, twisted bilayer graphene~\cite{chichinadzeSU4SymmetryTwisted2022a,liaoCorrelatedInsulatingPhases2021}, ABC trilayer graphene aligned with hexagonal boron nitride~\cite{zhangBridgingHubbardModel2019,zhangSpinLiquidsPseudogap2020,kieseEmergenceStabilitySpinvalley2020,gresistaSpinvalleyMagnetismTriangular2023}, and moiré TMDs~\cite{zhangSU4ChiralSpin2021,zhangApproximateSU4Spin2023}, as well as in effective two-orbital models of the pnictides~\cite{stanescuOrbitalFluctuationMechanism2008}.

Perturbations naturally reduce high symmetries in realistic systems. 
In the weakest case, an SU($NM$) symmetry breaks to SU($N$)\,$\times$\,SU($M$) only through interactions, while the single-particle states remain degenerate in all $NM$ components. 
A systematic study of symmetry enlargement and breaking, however, requires platforms in which the relevant symmetries can be controlled. 
Moir\'e materials offer a promising route to this physics.
For example, in twisted homobilayer transition-metal dichalcogenides such as tWSe$_2$, the moiré superlattice traps electrons in isolated, narrow flat bands that realize generalized triangular-lattice Hubbard models, with spin and an additional valley or layer index furnishing extra flavor degrees of freedom beyond the conventional spin-1/2 case~\cite{zhangApproximateSU4Spin2023,zhangSU4ChiralSpin2021,xuTunableBilayerHubbard2022}. 
When interlayer tunneling is suppressed and spin-valley locking is strong, the low-energy interactions acquire an approximate SU(4) structure which by interactions can be broken to SU($2$)\,$\times$\,SU($2$) so that twisted TMD bilayers realize the SU($N$)\,$\times$\,SU($M$) paradigm in a solid-state platform.
Cold-atom simulators are another established, controllable platform. Alkaline-earth-like atoms such as ${}^{173}$Yb and ${}^{87}$Sr can realize SU($N$)-symmetric Hubbard models with $N$ as large as 10; combining the nuclear-spin and internal electronic-state degrees of freedom naturally produces a product symmetry SU($N$)\,$\times$\,SU($M$)~\cite{richaudMimickingMultiorbitalSystems2022, yamamotoEngineeringLowEntropyQuantum2024,cazalillaUltracoldFermiGases2014,taieRealizationSU2xSU6System2010}.

Generally, when several flavors can be populated, more complex interactions and interaction-induced phases become possible.
A paradigmatic example is the Hund's coupling, the interaction associated with on-site exchange. 
Here we consider an exchange coupling between SU($N$) spins of fermions on a site, which we call the Hund coupling $\VH$ in the following. If $\sigma$ is the electron spin ($N=2$) and $\tau$ an orbital (or valley) index, it is the usual Hund's rule coupling; for systems where $\sigma$ describes a two-level electronic orbital and $\tau$ the nuclear spin, it is an orbital exchange.
In the strong-coupling regime, Hund's coupling has pronounced effects on correlations, such as orbital selectivity and the formation of a Hund's metal \cite{medici2017hundsmetalsexplained,Yin2011kineticfrust,Hirjibehedin2015}.

The effect of Hund's coupling on Fermi-liquid instabilities and on the Van Hove scenario at weak coupling is much less explored.
There, it provides an additional energy scale in the interplay of orders and reduces the SU($NM$) flavor symmetry to SU($N$)$\times$SU($M$), which can tip the balance between competing ordering tendencies. 
Notably, tuning the Fermi level to a Van Hove singularity (VHS) enhances the susceptibility of an electronic system towards interaction-induced instabilities.
Because the divergent density of states (DOS) boosts several channels simultaneously, ordering tendencies in different channels compete, and their interplay can even generate superconductivity from purely repulsive bare interactions.
In systems with a large SU($N$) flavor degeneracy, it was previously shown that unconventional charge density waves, such as loop-current order, can emerge as the winner of this competition~\cite{honerkampUltracoldFermionsSUN2004,linChiralTwistHigh$T_c$2019,classenCompetingPhasesInteracting2019,PhysRevB.111.195157}.
More generally, additional flavor degrees of freedom enrich the landscape of quantum and statistical fluctuations, and thereby open more possibilities for the interplay of correlated phases.

Suitable methods to analyze the interplay of competing ordering tendencies around a Van Hove singularity are, e.g., the parquet renormalization group (PRG)~\cite{HUR20091452,PhysRevLett.81.3195,nandkishoreChiralSuperconductivityRepulsive2012,classenCompetingOrdersHigherorder2020} and the functional renormalization group (fRG) because they treat different ordering channels and their coupling on equal footing~\cite{metznerFunctionalRenormalizationGroup2012,plattFunctionalRenormalizationGroup2013,dupuisNonperturbativeFunctionalRenormalization2021,Honerkamp2022}.
Most PRG and fRG studies of correlated electrons at Van Hove filling, however, are restricted to fully SU($NM$)-symmetric models~\cite{linChiralTwistHigh$T_c$2019,halbothRenormalizationgroupAnalysisTwodimensional2000,furukawaRenormalizationGroupStudy2000,metznerFunctionalRenormalizationGroup2012, honerkampElectrondopingHoledoping2D2001}.
The intermediate case of a product symmetry SU($N$)\,$\times$\,SU($M$), in which the spin and flavor sectors interact but transform independently, has been addressed so far with fRG only for the spin-orbital model with $N=M=2$~\cite{classenCompetingPhasesInteracting2019}.
Here, we study how the Hund's coupling $\VH$ controls the competition between symmetry-preserving and symmetry-breaking orders systematically as a function of $N$ and $M$ in two lattice geometries, the square and triangular lattices.

To address the competition we use both PRG and fRG. The parquet renormalization group yields analytical scaling laws for near-critical susceptibilities by retaining only the dominant scattering processes between a small number of high-symmetry patches.
The truncated-unity fRG (TUfRG) resolves the momentum dependence over the entire Brillouin zone in a hybrid real-momentum-space scheme~\cite{eckhardtTruncatedUnityParquet2020, gneistCompetingInstabilitiesExtended2022, gneistCompetingOrdersTriangular2022, gneistFunctionalRenormalizationSpinless2022, hilleQuantitativeFunctionalRenormalization2020, kuglerMultiloopFunctionalRenormalization2018, lichtensteinFunctionalRenormalizationGroup2018, lichtensteinHighperformanceFunctionalRenormalization2017, oConsistentCombinationTruncatedunity2024, profeTU$$^2$$FRGScalableApproach2022, schoberTruncatedUnityFunctionalRenormalization2018}, which allows for a closer connection to microscopic models and includes subleading logarithms, at the cost of analytical tractability.
Comparing the two allows us to test whether the singular behavior identified analytically at the patches persists once the full momentum dependence is retained.

We focus on Van Hove filling on the square and triangular lattices, where the Fermi surface passes through saddle points of the dispersion; the nesting between them is perfect on the square lattice and less effective on the triangular lattice.
The divergent DOS makes the particle-particle (PP) and particle-hole (PH) channels compete particularly strongly.
This provides an ideal setting to isolate the role of flavor symmetry: the simultaneous $\ln^2$ divergences put both channels on equal footing, so that the number of components acts as the tie-breaker that decides the leading ordering tendency~\cite{linChiralTwistHigh$T_c$2019,isobeUnconventionalSuperconductivityDensity2018}.

In our analysis, we exploit that symmetry and fermionic antisymmetry reduce the two-particle vertex to two scalar functions, which yields a closed one-loop flow and a duality $(N,M,\VH)\leftrightarrow(M,N,-\VH)$ between the spin and flavor sectors. 
We show how a Hund's exchange coupling $\VH$ reshapes the Van Hove scenario in SU($N$)\,$\times$\,SU($M$) symmetric Hubbard models.
In the SU($NM$)-symmetric limit, both approaches find that SDW order gives way to an imaginary CDW (iCDW; a.k.a.\ $d$-wave charge-density wave or staggered-flux state)~\cite{honerkampUltracoldFermionsSUN2004, marstonLarge$n$LimitHubbardHeisenberg1989, affleckLargenLimitHeisenbergHubbard1988, hsuTwoObservableFeatures1991, isobeUnconventionalSuperconductivityDensity2018} above a critical number of components $(NM)^{\rm crit}$, which depends on the interaction strength in the TUfRG. 
At the same time, the ordering scales decrease rapidly with $NM$.
We find that a finite $\VH$ selects between SDW and flavor-density-wave (FDW) order according to its sign, and confines the iCDW to a narrow window around $\VH=0$. 
The SDW and FDW can be real or imaginary, with imaginary orders benefiting from large differences between $N$ and $M$.
On the triangular lattice, where nesting is less effective, superconductivity competes with the density waves at small $NM$ within the PRG framework, whereas the density waves dominate in the TUfRG.

The remainder of this paper is organized as follows.
In \cref{sec:model} we define the model and the symmetry hierarchy SU($NM$)\,$\to$\,SU($N$)\,$\times$\,SU($M$). In 
\cref{sec:exact_vertex_decomposition,sec:frg_flow_equations} we present the vertex decomposition and the resulting flow equations.
We introduce the patch model, its $\beta$-functions, and the classification of instabilities in \cref{sec:van_hove_patch_model}.
In \cref{sec:results} we present the PRG and TUfRG results, which we compare in \cref{sec:results:comparison}. 
We summarize our findings and discuss extensions in
\cref{sec:conclusion}. 
All technical derivations, including the numerical solution of the PRG flow and the TUfRG implementation, are given in the appendices.

\section{Model}\label{sec:model}

We consider a two-dimensional single-band Hubbard model on a lattice where each site $i$ hosts fermions $\psi_{i,\sigma,\tau}$ carrying a spin index $\sigma\in\{1,\ldots,N\}$ transforming under SU($N$) and a pseudospin index (flavor) such as orbital, valley, or nuclear-spin $\tau\in\{1,\ldots,M\}$  transforming under a separate SU($M$).
Each site thus hosts $NM$ fermion components.
The interacting Hamiltonian reads
\begin{equation}
    \mathcal{H} =
    \mathcal{H}_0
    + \mathcal{H}_U
    + \mathcal{H}_{\VH},
    \label{eq:hamiltonian}
\end{equation}
where the kinetic, Hubbard, and Hund terms are, respectively,
\begin{align}
    \mathcal{H}_0
    &=
    \sum_{\braket{ij},\sigma,\tau}
    t_{ij}
    \left(
        \psi^\dagger_{i,\sigma,\tau}
        \psi^{\phantom\dagger}_{j,\sigma,\tau}
        + \text{h.c.}
    \right)
    -\mu
    \sum_i \sum_{\sigma,\tau}
    n_{i,\sigma,\tau}
    ,
    \label{eq:H0}
    \\
    \mathcal{H}_U
    &= \frac{\tilde U}{2}\sum_i
    \sum_{\sigma,\sigma',\tau,\tau'}
    \psi^\dagger_{i,\sigma,\tau}
    \psi^\dagger_{i,\sigma',\tau'}
    \psi^{\phantom\dagger}_{i,\sigma',\tau'}
    \psi^{\phantom\dagger}_{i,\sigma,\tau}
    ,
    \label{eq:HU}\\
    \mathcal{H}_{\VH} &= 
    2\VH 
    \sum_{i} 
    \mathbf{S}_i \cdot  \mathbf{S}_i,  \label{eq:HJ}
\end{align}
with $t_{ij}=-t$ for nearest neighbors being the hopping amplitude between sites $i$ and $j$ and $\mu$ the chemical potential.
We consider tight-binding dispersions $\varepsilon(k)$ on the square and triangular lattices at Van Hove filling, where the density of states (DOS) diverges logarithmically.
They read
\begin{align}
    \varepsilon^{\square}(k) &=
    -2t(\cos k_x + \cos k_y),
    \qquad \mu_{\rm VH}^{\square} = 0, \\
    \varepsilon^{\triangle}(k) &= -2t\!\left(\cos k_x +
      2\cos\tfrac{k_x}{2}\cos\tfrac{\sqrt{3}k_y}{2}\right),
    \quad \mu_{\rm VH}^{\triangle} = 2t\,,
\end{align}
with $k=(k_x,k_y)$.
Both $\mathcal H_0$ and $\mathcal H_U$ are invariant under the full SU($NM$) symmetry, since the dispersion is degenerate in all $(\sigma,\tau)$ and the Hubbard interaction treats all $NM$ components equally.

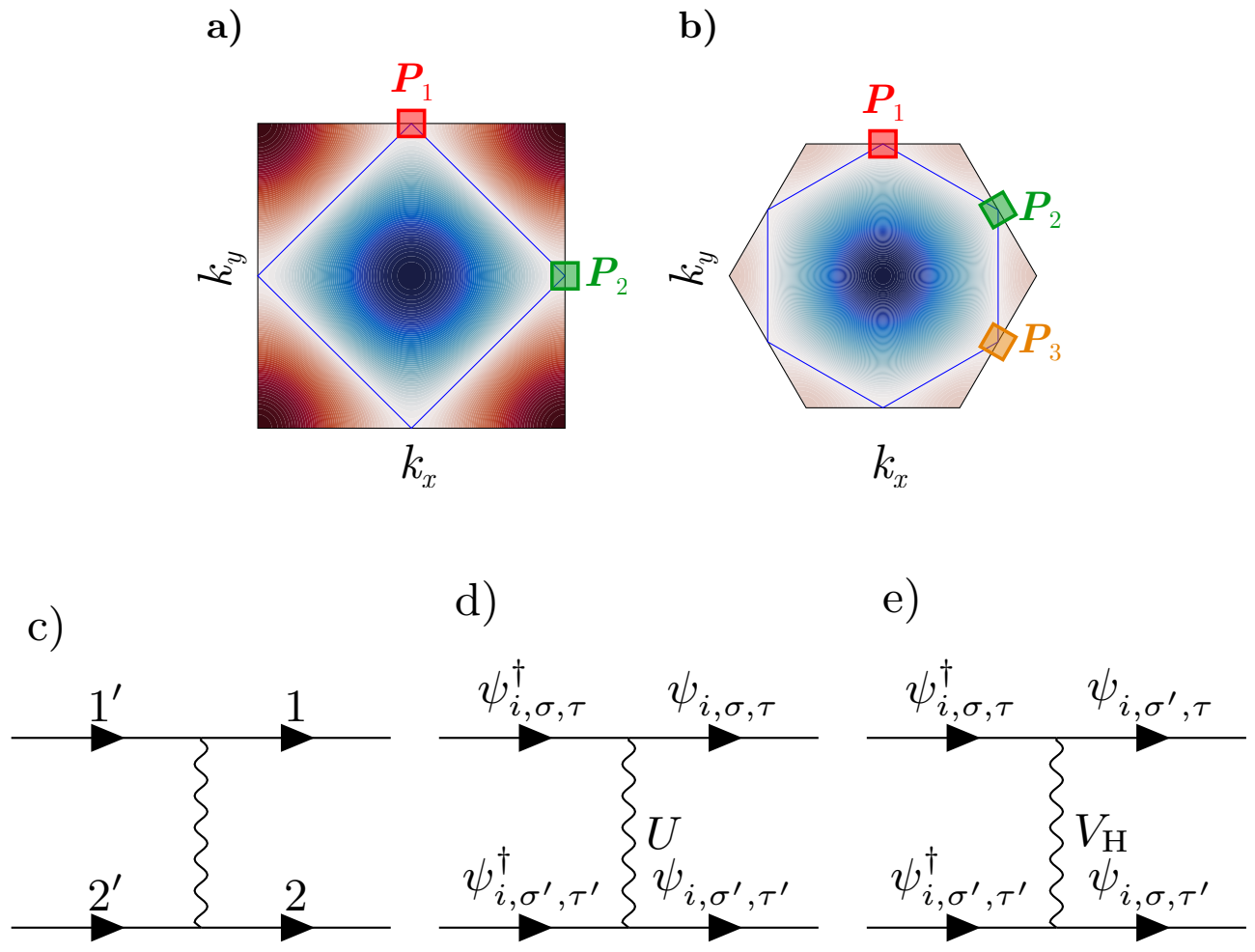
\begin{figure}[t]
    \centering
    \includegraphics[width=0.8\columnwidth]{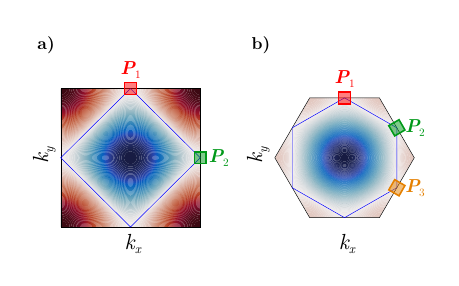}
    \begin{tikzpicture}
        \begin{feynman}
            \vertex (a1);
            \vertex [right=1.3cm of a1] (v1);
            \vertex [right=1.3cm of v1] (a2);
            \vertex [below=1.3cm of a1] (b1);
            \vertex [right=1.3cm of b1] (v2);
            \vertex [right=1.3cm of v2] (b2);
            \diagram* {
                (a1) -- [fermion, edge label=$1'$] (v1)
                     -- [fermion, edge label=$1$] (a2),
                (b1) -- [fermion, edge label=$2'$] (v2)
                     -- [fermion, edge label=$2$] (b2),
                (v1) -- [photon] (v2),
            };
        \end{feynman}
        \node[anchor=south west] at (current bounding box.north west) {c)};
    \end{tikzpicture}
    \hspace{0.1cm}
    \begin{tikzpicture}
        \begin{feynman}
            \vertex (a1);
            \vertex [right=1.3cm of a1] (v1);
            \vertex [right=1.3cm of v1] (a2);
            \vertex [below=1.3cm of a1] (b1);
            \vertex [right=1.3cm of b1] (v2);
            \vertex [right=1.3cm of v2] (b2);
            \diagram* {
                (a1) -- [fermion, edge label=$\psi^{\dagger}_{i,\sigma,\tau}$] (v1)
                     -- [fermion, edge label=$\psi^{\phantom\dagger}_{i,\sigma,\tau}$] (a2),
                (b1) -- [fermion, edge label=$\psi^\dagger_{i,\sigma',\tau'}$] (v2)
                     -- [fermion, edge label=$\psi^{\phantom\dagger}_{i,\sigma',\tau'}$] (b2),
                (v1) -- [photon, edge label=$U$] (v2),
            };
        \node[anchor=south west] at (current bounding box.north west) {d)};
        \end{feynman}
    \end{tikzpicture}
    \hspace{0.1cm}
    \begin{tikzpicture}
        \begin{feynman}
            \vertex (a1);
            \vertex [right=1.3cm of a1] (v1);
            \vertex [right=1.3cm of v1] (a2);
            \vertex [below=1.3cm of a1] (b1);
            \vertex [right=1.3cm of b1] (v2);
            \vertex [right=1.3cm of v2] (b2);
            \diagram* {
                (a1) -- [fermion, edge label=$\psi^{\dagger}_{i,\sigma,\tau}$] (v1)
                     -- [fermion, edge label=$\psi^{\phantom\dagger}_{i,\sigma',\tau}$] (a2),
                (b1) -- [fermion, edge label=$\psi^\dagger_{i,\sigma',\tau'}$] (v2)
                     -- [fermion, edge label=$\psi^{\phantom\dagger}_{i,\sigma,\tau'}$] (b2),
                (v1) -- [photon, edge label=$\VH$] (v2),
            };
        \node[anchor=south west] at (current bounding box.north west) {e)};
        \end{feynman}
    \end{tikzpicture}
    \caption{
        (a)~Energy dispersion $\varepsilon_\vk$ of the square lattice tight-binding model at Van Hove filling, with the saddle points (patch momenta) $P_1=(0,\pm\pi)$ and $P_2=(\pm\pi,0)$.
        The Fermi surface (blue line) connects these points and has perfect nesting at $Q=(\pi,\pi)$.
        (b)~Same for the triangular lattice, with patches at the three inequivalent $M$ points $P_i$.
        (c)~Convention for the index order of the vertex $\Gamma^{(4)}(1',2',1,2)$.
        (d)~SU($NM$)-invariant Hubbard interaction $U$: spin ($\sigma$) and flavor ($\tau$) are conserved along each fermion line.
        (e)~Hund exchange $\VH$: the spin indices are exchanged ($\sigma\leftrightarrow\sigma'$) while the flavor indices are conserved, which breaks SU($NM$) to SU($N$)\,$\times$\,SU($M$).
    }    
    \label{fig:interactions}
\end{figure}

The spin operators $\mathbf{S}_i^n = \tfrac{1}{2}\sum_{\sigma, \sigma', \tau}\psi_{i,\sigma,\tau}^\dagger T^n_{\sigma\sigma'} \psi_{i,\sigma',\tau}^{\phantom{\dagger}}$ are fermion bilinears built from the SU($N$) generators $T^{n},\ n\in \{1,\dots,N^2-1\}$ normalized as $\mathrm{Tr}[T^a T^b]=\delta^{ab}$.
The $n$~sum in \cref{eq:HJ} runs over all SU($N$) generators.
The Hund term exchanges spin indices while preserving flavor, see \cref{fig:interactions}.
For $N=2$, $\mathbf S^n$ is a spin-1/2 operator  and \cref{eq:HJ} is an exchange coupling between the spins of the particles on a site. 
It is ferromagnetic for $\VH<0$ corresponding to the Hund's rule coupling, and it is antiferromagnetic for $\VH>0$. 
For $\VH\neq0$, SU($NM$) is broken down to SU($N$)\,$\times$\,SU($M$).
Going over to normal-ordered products and using the Fierz completeness relation for the SU($N$) generators
\begin{equation}
    \sum_n 
    T^n_{ab}
    T^n_{cd}=
    \delta_{ad}\delta_{bc}
    -
    \tfrac{1}{N}\delta_{ab}\delta_{cd}\, , \label{eq:Fierz_completeness_relation}
\end{equation}
the Hund term becomes
\begin{align}
    \mathcal{H}_{\VH} = 
    \frac{\VH}{2}\sum_{i}\sum_{\sigma\sigma'\tau\tau'}
    \Bigl(
    &
    \psi^\dagger_{i,\sigma,\tau}\psi^\dagger_{i,\sigma',\tau'}
    \psi^{\phantom\dagger}_{i,\sigma,\tau'}\psi^{\phantom\dagger}_{i,\sigma',\tau}
    \nonumber \\
    -\frac{1}{N}\,
    &
    \psi^\dagger_{i,\sigma,\tau}\psi^\dagger_{i,\sigma',\tau'}
    \psi^{\phantom\dagger}_{i,\sigma',\tau'}\psi^{\phantom\dagger}_{i,\sigma,\tau}
    \Bigr),
    \label{eq:HJ_fierz}
\end{align}
up to a one-body term which is absorbed into $\mu$.
The first term exchanges the spins of the two fermion lines while the flavor is conserved along each line (\cref{fig:interactions}); it has the same form as the Hubbard interaction \cref{eq:HU} with the spin indices crossed.
Interchanging the two annihilation operators, it equals minus the corresponding term with the flavor indices crossed and the spin conserved, $\psi^\dagger_{i,\sigma,\tau}\psi^\dagger_{i,\sigma',\tau'}\psi^{\phantom\dagger}_{i,\sigma,\tau'}\psi^{\phantom\dagger}_{i,\sigma',\tau}=-\psi^\dagger_{i,\sigma,\tau}\psi^\dagger_{i,\sigma',\tau'}\psi^{\phantom\dagger}_{i,\sigma',\tau}\psi^{\phantom\dagger}_{i,\sigma,\tau'}$, which is the form we use to fix our conventions.
The second term conserves spin and flavor along each line and has exactly the form of $\mathcal H_U$.
In the remainder of this work, we absorb it into the Hubbard interaction
\begin{equation}
    U = \tilde U-\frac{\VH}{N}
    \quad.
    \label{eq:Utilde}
\end{equation}

\section{Exact vertex decomposition} \label{sec:exact_vertex_decomposition}

We generalize the SU($2$) treatment~\cite{metznerFunctionalRenormalizationGroup2012, salmhoferFermionicRenormalizationGroup2001, honerkampBreakdownLandauFermiLiquid2001} by combining the SU($N$)\,$\times$\,SU($M$) invariance with fermionic anti-symmetry to reduce the full multi-index two-particle vertex to exactly two independent scalar functions . 
We summarize the result here; the complete proof is given in~\cref{app:sec:exact_vertex_decomposition}.

The one-particle irreducible two-particle vertex
\begin{align}
    \Gamma^{(4)}(K_1', K_2', K_1^{\phantom{'}}, K_2^{\phantom{'}})\,,
    \label{eq:vertex}
\end{align}
with multi-index $K_i=(k_i,\sigma_i,\tau_i)$ must be invariant under independent SU($N$) and SU($M$) rotations of the fermion fields.
By the Fierz completeness theorem for the fundamental representations, every SU($N$)-invariant rank-4 tensor  with two incoming and two outgoing flavor indices is spanned by
\begin{align}
    D_{\rho_1'\rho_2'\rho_1^{\phantom{'}}\rho_2^{\phantom{'}}}
    &= 
    \delta_{\rho_1'\rho_1^{\phantom{'}}}
    \delta_{\rho_2'\rho_2^{\phantom{'}}},
    \label{eq:Dtensor}\\
    E_{\rho_1'\rho_2'\rho_1^{\phantom{'}}\rho_2^{\phantom{'}}}
    &= 
    \delta_{\rho_1'\rho_2^{\phantom{'}}}
    \delta_{\rho_2'\rho_1^{\phantom{'}}}\,,
    \label{eq:Etensor}
\end{align}
for $\rho \in \{\sigma, \tau\}$.
The four \textit{a priori} independent scalar amplitudes multiplying $(D_\sigma,E_\sigma)\otimes(D_\tau,E_\tau)$ are reduced to two by the fermionic anti-symmetry condition
\begin{align}
    \Gamma^{(4)}(K_1', K_2', K_1^{\phantom{'}}, K_2^{\phantom{'}}) 
    &= 
    -\Gamma^{(4)}(K_2', K_1', K_1^{\phantom{'}}, K_2^{\phantom{'}})
    \nonumber\\
    &= 
    -\Gamma^{(4)}(K_1', K_2', K_2^{\phantom{'}}, K_1^{\phantom{'}}),
    \label{eq:anti-symmetry}
\end{align}
which links the amplitudes of the $E$ tensors to those of the $D$ tensors via exchange of arguments.
The result is the decomposition
\begin{align}
    \Gamma^{(4)}(K_1',K_2',K_1^{\phantom{'}},K_2^{\phantom{'}})
    &= 
    -\varphi(k_1',k_2',k_1^{\phantom{'}},k_2^{\phantom{'}})
    \,
    D_\sigma D_\tau
    \nonumber\\
    &\quad - \phi(k_1',k_2',k_1^{\phantom{'}},k_2^{\phantom{'}})
    \,
    D_\sigma E_\tau
    \nonumber\\
    &\quad + 
    \tilde \phi(k_1',k_2',k_1^{\phantom{'}},k_2^{\phantom{'}})
    \,
    E_\sigma D_\tau
    \nonumber\\
    &\quad + 
    \tilde \varphi(k_1',k_2',k_1^{\phantom{'}},k_2^{\phantom{'}})
    \,
    E_\sigma E_\tau ,
    \label{eq:vertex_decomposition}
\end{align}
where $\varphi$ and $\phi$ are scalar functions of three independent momenta (momentum conservation $k_1'+k_2'=k_1^{\phantom{'}}+k_2^{\phantom{'}}$ is implicit) and $\tilde \phi(k_1',k_2',k_1^{\phantom{'}},k_2^{\phantom{'}})=\phi(k_1',k_2',k_2^{\phantom{'}},k_1^{\phantom{'}})$ and $\tilde \varphi(k_1',k_2',k_1^{\phantom{'}},k_2^{\phantom{'}})=\varphi(k_1',k_2',k_2^{\phantom{'}},k_1^{\phantom{'}})$ are the corresponding functions with the arguments permuted $(k_1',k_2',k_1^{\phantom{'}},k_2^{\phantom{'}})\to(k_1',k_2',k_2^{\phantom{'}},k_1^{\phantom{'}})$.

The physical content of the two amplitudes is transparent: $\varphi$ multiplies the SU($NM$)-invariant tensors $D_\sigma D_\tau$ and $E_\sigma E_\tau$; $\phi$ multiplies the SU($NM$)-breaking tensors $D_\sigma E_\tau$ and $E_\sigma D_\tau$. 
The latter is sourced at the bare level by $\VH$ and vanishes identically when $\VH=0$, since its flow is proportional to $\phi$.
The decomposition \cref{eq:vertex_decomposition} is exact for fermions in the fundamental representations of SU($N$)\,$\times$\,SU($M$) at any coupling strength.
The decomposition makes a duality between the spin and flavor sectors explicit.
Relabeling the spin and flavor indices, $\sigma\leftrightarrow\tau$, interchanges $N\leftrightarrow M$ and $D_\sigma E_\tau\leftrightarrow E_\sigma D_\tau$ in \cref{eq:vertex_decomposition}.
Since the $E_\sigma D_\tau$ amplitude is $+\tilde\phi$, the vertex keeps its form with $\varphi\to\varphi$ and $\phi\to-\tilde\phi$.
Hence for fixed $U$ the model with $(N,M,\VH)$ is exactly equivalent to the one with $(M,N,-\VH)$, at any coupling strength and to all orders, with spin- and flavor-type orders interchanged (\textit{e.g.}\ SDW$\leftrightarrow$FDW).
Finally, we note that $U$ and $\VH$ enter the bare vertex as $\Gamma^{(4)}_0=
- U D_\sigma D_\tau
+ \VH D_\sigma E_\tau
- \VH E_\sigma D_\tau
+ U E_\sigma E_\tau$, \textit{i.e.}, $\varphi_0=U$ and $\phi_0=-\VH$. 

\section{fRG flow equations} \label{sec:frg_flow_equations}

We employ standard fRG flow equations~\cite{salmhoferFermionicRenormalizationGroup2001,metznerFunctionalRenormalizationGroup2012,plattFunctionalRenormalizationGroup2013} based on the Wetterich equation for the scale-dependent effective action~\cite{wetterichExactEvolutionEquation1993,dupuisNonperturbativeFunctionalRenormalization2021}.
Truncating at the level of the two-particle interaction~$\Gamma^{(4),\Lambda}$, the flow of~$\Gamma^{(4),\Lambda}$ with respect to the scale~$\Lambda$
\begin{equation}\label{eq:FRGflow}
    \frac{d\Gamma^{(4),\Lambda}}{d\Lambda} = 
    \tau^{\mathrm{PP}, \Lambda}
    +
    \tau^{\mathrm{PHD}, \Lambda}
    +
    \tau^{\mathrm{PHC}, \Lambda}
\end{equation}
is governed by the one-loop particle-particle (PP) and the direct (PHD) and crossed (PHC) particle-hole diagrams \cite{salmhoferFermionicRenormalizationGroup2001}, whose explicit expressions $\tau^{\rm X, \Lambda}$ in terms of the multi-index vertex and the regulated propagator $\mathcal G^{\Lambda,0}$ are given in~\cref{app:sec:one_loop_flow_equations_in_the_decomposed_basis:momentum_space_flow_equations_and_channel_parametrization}.
We use the temperature flow scheme~\cite{PhysRevB.64.184516}, in which the temperature $T$ plays the role of the flow parameter $\Lambda$ (see~\cref{app:sec:tufrg_implementation_details:numerical_parameters}), and neglect self-energy corrections, which is justified to order $\mathcal{O}(V^2)$ in the interaction $V$~\cite{honerkampInteractionFlowMethod2004,metznerFunctionalRenormalizationGroup2012}, so that for weak to intermediate coupling we expect the leading instabilities to be captured by the renormalization of the two-particle vertex alone.

We relabel the momenta in each diagram in terms of a bosonic loop momentum $q$ and two further fermionic momenta $k,k'$~\cite{husemannEfficientParametrizationVertex2009}, and decompose the vertex into the bare interaction and the three channel contributions $V^{\rm X}$, X$\in\{$PP, PHD, PHC$\}$, with $\partial_\Lambda V^{\rm X}=\tau^{\rm X}$ (\cref{app:sec:one_loop_flow_equations_in_the_decomposed_basis:momentum_space_flow_equations_and_channel_parametrization}).
Substituting the decomposition \cref{eq:vertex_decomposition} into the one-loop contributions (\cref{app:eq:tau_pp,app:eq:tau_phd,app:eq:tau_phc}) with relabeled momenta, the tensor contractions (\cref{app:sec:one_loop_flow_equations_in_the_decomposed_basis:tensor_contractions}) yield a closed system of flow equations for $\varphi$ and $\phi$ alone.
To display its structure compactly, we denote by the subscripts $_L$ and $_R$ the vertices to the left and right of the loop in the respective diagram, \textit{e.g.}, $\varphi^{\rm PHD}_{L}$; their momentum arguments are fixed by the channel kinematics and listed in~\cref{app:sec:one_loop_flow_equations_in_the_decomposed_basis:momentum_space_flow_equations_and_channel_parametrization}.
Introducing the scale derivative of the PP (PH) bubbles, into which the loop-momentum integration is absorbed,
\begin{equation}
    \dot \Pi_{\pm, \nu_1' \nu_2' \nu_1^{\phantom{'}} \nu_2^{\phantom{'}}}^\Lambda\!(q)
    =
    \mp
    \frac{d}{d\Lambda}
    \!\int_k\! 
    \mathcal{G}_{\nu_1', \nu_1^{\phantom{'}}}^{\Lambda,0}(i\omega, k\!+\!q)
    \mathcal{G}_{\nu_2', \nu_2^{\phantom{'}}}^{\Lambda,0}(\pm i\omega, \pm k)\,,\label{eq:bubble_derivatives}
\end{equation}
the PP channel schematically reads
\begin{align}
    \partial_\Lambda \varphi^{\rm PP}
    &= \dot\Pi_-\varphi_L^{\rm PP}\varphi_R^{\rm PP}
       + \dot\Pi_-\phi_L^{\rm PP}\phi_R^{\rm PP},
    \label{eq:pp_V}\\
    \partial_\Lambda \phi^{\rm PP}
    &= \dot\Pi_-\varphi_L^{\rm PP}\phi_R^{\rm PP}
       + \dot\Pi_-\phi_L^{\rm PP}\varphi_R^{\rm PP}\,,
    \label{eq:pp_W}
\end{align}
the PHD channel contributions are
\begin{align}
    \partial_\Lambda \varphi^{\rm PHD}
    &= -N M \,\dot\Pi_+\varphi_L^{\rm PHD}\varphi_R^{\rm PHD}
    \nonumber\\
    &\quad
       +\dot\Pi_+ \varphi_L^{\rm PHC}\varphi_R^{\rm PHD}
       +\dot\Pi_+ \varphi_L^{\rm PHD}\varphi_R^{\rm PHC}
       \nonumber\\
    &\quad
       + \dot\Pi_+\phi_L^{\rm PHC}\phi_R^{\rm PHD}
       + \dot\Pi_+\phi_L^{\rm PHD}\phi_R^{\rm PHC}
       \nonumber\\
    &\quad
       - N \bigl(
       \dot\Pi_+\varphi_L^{\rm PHD}\phi_R^{\rm PHD}
       + 
       \dot\Pi_+\phi_L^{\rm PHD}\varphi_R^{\rm PHD}
       \bigr)
       \nonumber\\
    &\quad
       + M \bigl(
       \dot\Pi_+\varphi_L^{\rm PHD}\phi_R^{\rm PHC}
       + 
       \dot\Pi_+\phi_L^{\rm PHC}\varphi_R^{\rm PHD}\bigr),
       \label{eq:phd_V}
    \\
    \partial_\Lambda \phi^{\rm PHD}
    &= 
       + \dot\Pi_+\varphi_L^{\rm PHC}\phi_R^{\rm PHD}
       + \dot\Pi_+\phi_L^{\rm PHD}\varphi_R^{\rm PHC}
    \nonumber\\
    &\quad
       - N \,\dot\Pi_+\phi_L^{\rm PHD}\phi_R^{\rm PHD}
       \,,
       \label{eq:phd_W}
\end{align}
and the PHC channel reads
\begin{align}
    \partial_\Lambda \varphi^{\rm PHC}
    &= +\dot\Pi_+\varphi_L^{\rm PHC}\varphi_R^{\rm PHC},
    \label{eq:phc_V}\\
    \partial_\Lambda \phi^{\rm PHC}
    &= +\dot\Pi_+\varphi_L^{\rm PHC}\phi_R^{\rm PHC}
       + \dot\Pi_+\phi_L^{\rm PHC}\varphi_R^{\rm PHC}
       \nonumber\\
    &\quad
       + M \,\dot\Pi_+\phi_L^{\rm PHC}\phi_R^{\rm PHC}\,.
    \label{eq:phc_W}
\end{align}

The flow equations \cref{eq:pp_V,eq:pp_W,eq:phd_V,eq:phd_W,eq:phc_V,eq:phc_W} preserve the SU($NM$)-symmetric subspace: if $\phi=0$ at the initial scale $\Lambda_0$, it remains zero throughout the flow, since every right-hand side of the $\phi$-equations contains at least one factor $\phi$.
This is the expected consequence of the SU($NM$) symmetry at $\VH=0$ and provides a consistency check of the equations.

\subsection{Truncated-unity fRG}\label{sec:frg_flow_equations:truncated_unity_frg}

To reduce the computational cost of having three independent external momenta and an internal loop momentum on the right-hand side of the flow equations, we employ the TUfRG scheme \cite{gneistFunctionalRenormalizationSpinless2022,profeTU$$^2$$FRGScalableApproach2022,schoberTruncatedUnityFunctionalRenormalization2018, lichtensteinHighperformanceFunctionalRenormalization2017}.
In each channel the dependence on the transfer momentum $q$ is fully resolved on a high-resolution Brillouin-zone grid, since it carries the singular momentum dependence near an instability, whereas the dependence on the two remaining momenta $k,k'$ is expanded in a finite set of plane-wave form factors $f_l(k)$ (App.~\ref{app:sec:tufrg_implementation_details:truncated_unity_scheme}).
The flow equations then become matrix equations in form-factor space, schematically
\begin{equation}
    \partial_\Lambda\varphi^{\rm X,(l,l')}(q)
    =
    \sum_{a,b}
    \varphi^{\rm X,(l,a)}_L(q)\,
    \dot\Pi_\pm^{(a,b)}(q)\,
    \varphi^{\rm X,(b,l')}_R(q)\, ,
\end{equation}
with $\varphi^{\rm X}_L$, $\varphi^{\rm X}_R$ (and likewise $\phi$) as in \cref{eq:pp_V,eq:pp_W,eq:phd_V,eq:phd_W,eq:phc_V,eq:phc_W}.

In contrast to the patch model (Sec.~\ref{sec:van_hove_patch_model}), which keeps only the leading logarithms from a few saddle points, the TUfRG resolves the momentum dependence of the vertex on the whole Brillouin zone and treats leading and subleading logarithms on the same footing.
Its resolution is controlled by the number of form factors and of $q$-points; the values we use are listed in App.~\ref{app:sec:tufrg_implementation_details:numerical_parameters}.

\section{Van Hove patch model and instability analysis}\label{sec:van_hove_patch_model}

\subsection{Van Hove singularity and patch geometry}\label{sec:van_hove_patch_model:van_hove_singularity_and_patch_geometry}

At Van Hove filling the DOS diverges logarithmically,
\begin{equation}
    \rho(\varepsilon) \simeq \rho_0\,\ln(\Lambda_0/|\varepsilon|),
    \label{eq:dos}
\end{equation}
where $\Lambda_0$ is an ultraviolet cut-off indicating the range of validity of the saddle-point approximation around Van Hove points and $\rho_0$ is the prefactor of the logarithm, set by the curvature of the dispersion at the saddle points.
The Fermi surfaces of both lattices are shown in \cref{fig:interactions}.
On the square lattice, the Fermi surface at $\mu_{\rm VH}^{\square}=0$ connects the two inequivalent Van Hove points $P_1=(0,\pi)$ and $P_2=(\pi,0)$ and is perfectly nested at $Q=(\pi,\pi)$.
The triangular lattice has three inequivalent Van Hove points at the $M$ points of the hexagonal Brillouin zone, $P_i=M_i$, which are connected to each other by the vectors $Q=M_i$.
The combination of a Van Hove singularity at the Fermi level with inversion symmetry (PP channel) and nesting (PH channel), respectively, makes the bare particle-particle and particle-hole susceptibilities log-square divergent,
\begin{align}
    \Pi_-(\Gamma)&\simeq \tfrac{1}{2}\rho_0 \ln^2(\Lambda_0/T),\\
    \Pi_+(Q)&\simeq d_0\,\tfrac{1}{2}\rho_0\ln^2(\Lambda_0/T)\,,
\end{align}
where $d_0$ is the relative weight of the nested PH bubble (see below) and the argument $\Gamma = (0,0)$.
We write $\Pi_\pm$ for the PP ($-$) and PH ($+$) susceptibility, cf.\ \cref{eq:bubble_derivatives}.
Here, the divergence is cut off by temperature, $\varepsilon\to T$.

In the patch approximation we restrict our attention to fermion excitations in a small momentum range surrounding the $N_p$ Van Hove points ($N_p=2$ for the square lattice, $N_p=3$ for the triangular lattice), within which the dispersion is well approximated by its leading saddle-point behavior.
The patch size is set by the ultraviolet energy cut-off $\Lambda_0$; modes with energies above $\Lambda_0$ are treated as integrated out and enter only implicitly, through the bare parameters of the resulting effective patch model. 
Naturally, $\Lambda_0$ is then considerably smaller than the bandwidth.
The patch geometry is illustrated in \cref{fig:interactions}. 
All vertices are evaluated at the patch centers, and momentum conservation is imposed modulo reciprocal lattice vectors.
The patch approximation becomes asymptotically exact for the leading logarithmic contributions in the limit $T \to 0$, which controls the parquet expansion at weak coupling. 

\subsection{Patch couplings and initial conditions}\label{sec:van_hove_patch_model:patch_couplings_and_initial_conditions}

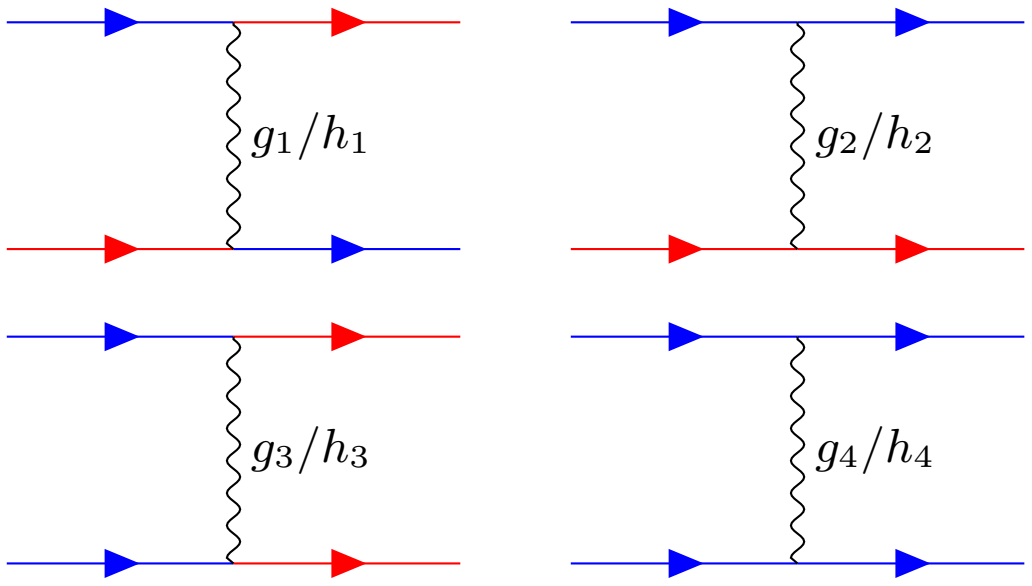
\begin{figure}[t]
    \begin{tikzpicture}
        \begin{feynman}
            \vertex (a1);
            \vertex [right=1.5cm of a1] (v1);
            \vertex [right=1.5cm of v1] (a2);
            \vertex [below=1.5cm of a1] (b1);
            \vertex [right=1.5cm of b1] (v2);
            \vertex [right=1.5cm of v2] (b2);
            \diagram* {
                (a1) -- [fermion, blue] (v1) -- [fermion, red] (a2),
                (b1) -- [fermion, red] (v2) -- [fermion, blue] (b2),
                (v1) -- [photon, edge label=$g_1/h_1$] (v2),
            };
        \end{feynman}
    \end{tikzpicture}
    \hspace{0.5cm}
    \begin{tikzpicture}
        \begin{feynman}
            \vertex (a1);
            \vertex [right=1.5cm of a1] (v1);
            \vertex [right=1.5cm of v1] (a2);
            \vertex [below=1.5cm of a1] (b1);
            \vertex [right=1.5cm of b1] (v2);
            \vertex [right=1.5cm of v2] (b2);
            \diagram* {
                (a1) -- [fermion, blue] (v1) -- [fermion, blue] (a2),
                (b1) -- [fermion, red] (v2) -- [fermion, red] (b2),
                (v1) -- [photon, edge label=$g_2/h_2$] (v2),
            };
        \end{feynman}
    \end{tikzpicture}\\[10pt]
    \begin{tikzpicture}
        \begin{feynman}
            \vertex (a1);
            \vertex [right=1.5cm of a1] (v1);
            \vertex [right=1.5cm of v1] (a2);
            \vertex [below=1.5cm of a1] (b1);
            \vertex [right=1.5cm of b1] (v2);
            \vertex [right=1.5cm of v2] (b2);
            \diagram* {
                (a1) -- [fermion, blue] (v1) -- [fermion, red] (a2),
                (b1) -- [fermion, blue] (v2) -- [fermion, red] (b2),
                (v1) -- [photon, edge label=$g_3/h_3$] (v2),
            };
        \end{feynman}
    \end{tikzpicture}
    \hspace{0.5cm}
    \begin{tikzpicture}
        \begin{feynman}
            \vertex (a1);
            \vertex [right=1.5cm of a1] (v1);
            \vertex [right=1.5cm of v1] (a2);
            \vertex [below=1.5cm of a1] (b1);
            \vertex [right=1.5cm of b1] (v2);
            \vertex [right=1.5cm of v2] (b2);
            \diagram* {
                (a1) -- [fermion, blue] (v1) -- [fermion, blue] (a2),
                (b1) -- [fermion, blue] (v2) -- [fermion, blue] (b2),
                (v1) -- [photon, edge label=$g_4/h_4$] (v2),
            };
        \end{feynman}
    \end{tikzpicture}
    \caption{
        The four momentum combinations of the patch couplings $g_i/h_i$.
        Colors indicate distinct patches $P_\alpha, P_\beta$. 
        The $g_i$ carry $D_\tau$ flavor structure (SU($NM$) preserving) and the $h_i$ carry $E_\tau$ flavor structure (SU($NM$) breaking) analogous to the spin-flavor dependence of the vertices depicted in \cref{fig:interactions}.
        }
    \label{fig:couplings}
\end{figure}

Projecting the vertex decomposition \cref{eq:vertex_decomposition} onto the patch centers yields eight independent scalar couplings, four in the SU($NM$)-symmetric sector,
\begin{align}
    g_1 &= \varphi(P_\alpha,P_\beta,P_\beta,P_\alpha),   &
    g_2 &= \varphi(P_\alpha,P_\beta,P_\alpha,P_\beta), \nonumber \\
    g_3 &= \varphi(P_\alpha,P_\alpha,P_\beta,P_\beta),   &
    g_4 &= \varphi(P_\alpha,P_\alpha,P_\alpha,P_\alpha),
    \label{eq:g_couplings}
\end{align}
and four in the SU($NM$)-breaking sector,
\begin{align}
    h_1 &= \phi(P_\alpha,P_\beta,P_\beta,P_\alpha),   &
    h_2 &= \phi(P_\alpha,P_\beta,P_\alpha,P_\beta), \nonumber \\
    h_3 &= \phi(P_\alpha,P_\alpha,P_\beta,P_\beta),   &
    h_4 &= \phi(P_\alpha,P_\alpha,P_\alpha,P_\alpha),
    \label{eq:h_couplings}
\end{align}
where $\alpha\neq\beta$ are patch indices. 
The couplings $g_i$ and $h_i$ correspond physically to inter-patch exchange scattering ($i=1$), inter-patch forward scattering ($i=2$), inter-patch pair scattering ($i=3$), and intra-patch scattering ($i=4$); see \cref{fig:couplings} and \cref{app:sec:complete_derivation_of_the_beta_functions:effective_lagrangian_at_the_van_hove_patches} for the full effective Lagrangian.
The remaining couplings from the $E_\sigma$ structure in \cref{eq:vertex_decomposition}, $\tilde g_i$ and $\tilde h_i$, are fixed by anti-symmetry, \textit{i.e.}, $\tilde g_1=g_2$, $\tilde g_2=g_1$, $\tilde g_3=g_3$, $\tilde g_4=g_4$, and analogously for~$h$.
For the bare initial conditions at the ultraviolet cut-off $\Lambda_0$ of the patch theory, we set the initial couplings at RG-time $y=0$
\begin{align}
    g_1(0) &= g_2(0) = g_3(0) = g_4(0) =  U, \nonumber\\
    h_1(0) &= h_2(0) = h_3(0) = h_4(0) = - \VH,
    \label{eq:initial_conditions}
\end{align}
so that $\VH=0$ sets $\phi=0$ at the bare level and the flow remains in the SU($NM$)-symmetric manifold throughout.

\subsection{Parquet RG $\beta$~functions and invariant manifold}\label{sec:van_hove_patch_model:parquet_rg_beta_functions_and_invariant_manifold}

The RG flow is parametrized by the dimensionless ``RG time'' $y = \Pi_{-}(\Gamma)= \tfrac{1}{2}\rho_0\ln^2(\Lambda/T)$, which scales with the dominant PP singularity at Van Hove filling.
The nesting parameter
\begin{equation}
    d(y) \equiv \frac{d\Pi_{+}(Q)}{dy} \label{eq:nesting_parameter}
\end{equation}
measures the relative growth of the PH susceptibility, which for perfect nesting is equal to $d=1$ in the square lattice and $d=1/2$ in the triangular lattice~\cite{linChiralTwistHigh$T_c$2019}. 
For the asymptotic analysis of the flow we evaluate $d(y)$ at its nesting-saturated value, $d(y)\equiv d_0$, with $d_0=1$ ($N_p=2$) and $d_0=1/2$ ($N_p=3$); this value is used for all phase diagrams below.
We derive the $\beta$~functions that encode the flow of the couplings $g_i,h_i$ from projecting the fRG flow equations onto the patches as detailed in \cref{app:sec:complete_derivation_of_the_beta_functions:derivation_of_the_beta_functions}. 

\paragraph*{$\beta$-functions:} The complete $\beta$~functions  are
\begin{align}
    \frac{dg_1}{dy} &= d(y) \Big[
    -N M (g_1^2 +g_3^2)
    -2N  (g_1 h_1+ g_3 h_3)
    \nonumber \\
    &\quad
    +2 (g_1 g_2 + g_3^2 + h_1 h_2 + h_3^2)
    +2M  (g_1 h_2 +g_3 h_3)
    \Big],\nonumber \\
    \frac{d g_2}{dy} &= d(y) \Big[ g_2^2 +g_3^2 \Big],\nonumber \\
    \frac{d g_3}{dy} &= -2(g_3g_4 + h_3 h_4) - (N_p-2)(g_3^2+h_3^2)\nonumber \\
    & \quad + d(y)\Big[
        -2N M  g_1 g_3
        -2N  (g_1 h_3+ h_1 g_3)
        \nonumber \\
        &\quad
        +2 (g_1 g_3  +2 g_2 g_3 + h_1 h_3+ h_2 h_3)
        \nonumber \\
        &\quad
        +2M  (g_1 h_3 + h_2 g_3)
    \Big],\nonumber\\
    \frac{d g_4}{dy} &= -g_4^2 - h_4^2 - (N_p-1)(g_3^2 + h_3^2),\nonumber \\
    \frac{dh_1}{dy} &= d(y) \Big[
    -N (h_1^2 + h_3^2)
    +2(h_1g_2   +g_3h_3)
    \Big],\nonumber\\
    \frac{dh_2}{dy} &= d(y) \Big[M  (h_2^2+  h_3^2) + 2 (g_2h_2  +  g_3h_3)\Big],\nonumber\\
    \frac{d h_3}{dy} &=
        -2(g_3h_4 + g_4 h_3)
        - 2(N_p-2)g_3h_3
        \nonumber \\
        &\quad
        + d(y)\Big[
            - 2 N  h_1 h_3
            + 2 h_1 g_3
            + 4 g_2 h_3
        \nonumber \\
        &\quad
            + 2 M  h_2 h_3
            +2 h_2 g_3
        \Big],\nonumber \\
    \frac{d h_4}{dy} &= -2 g_4 h_4 -2 (N_p-1)g_3h_3 .
    \label{eq:betafunctions}
\end{align}
Inspection of \cref{eq:betafunctions} shows that every $\beta$~function for $h_i$ is at least linear in the $h_j$, so that the SU($NM$)-symmetric subspace $\{h_i=0\;\forall\,i\}$ is closed under the flow.
On this manifold, the $g_i$ equations reproduce the known SU($NM$) results \cite{linChiralTwistHigh$T_c$2019,nandkishoreChiralSuperconductivityRepulsive2012,furukawaRenormalizationGroupStudy2000} (\textit{e.g.}, $NM=2$ for the SU(2) and $NM=4$ for the SU(4) Hubbard model), as we demonstrate explicitly in \cref{app:sec:invariant_manifold_sun_symmetric_limit}.

\paragraph*{Fixed trajectories.}
For constant $d\equiv d_0$ the right-hand side of \cref{eq:betafunctions} has a homogeneous quadratic form in the couplings $\mathbf g=(g_1,\dots,g_4,h_1,\dots,h_4)$, which we denote by $\boldsymbol\beta(\mathbf g)$, \textit{i.e.}, $d\mathbf g/dy=\boldsymbol\beta(\mathbf g)$ with $\boldsymbol\beta(\lambda\mathbf g)=\lambda^2\boldsymbol\beta(\mathbf g)$.
Rescaling the bare couplings, $(U,\VH)\to\lambda(U,\VH)$, therefore only rescales the critical scale, $y_{\rm c}\to y_{\rm c}/\lambda$, whereas the couplings approach a scale-invariant fixed trajectory (FT)
\begin{equation}
    \mathbf g(y)\to\frac{\mathbf G}{y_c-y}\,,
    \label{eq:fixedtraj_ansatz}
\end{equation}
before they diverge. 
Inserting the ansatz into $d\mathbf g/dy=\boldsymbol\beta(\mathbf g)$, both sides scale as $(y_c-y)^{-2}$, and the FT $\mathbf G$ has to satisfy the resulting algebraic condition for $\mathbf G$.
The amplitudes $\mathbf G$, and hence the leading instability, depend only on $(N,M,N_p)$ and on the direction of $(U,\VH)$, \textit{i.e.}, on the angle $\alpha$ defined by $(U,\VH)=r(\cos\alpha,\sin\alpha)$, but not on the magnitude $r$ of the bare couplings.
We determine $\mathbf G$ numerically, retain only attractive (stable) FTs, and cross-check them against all solutions of $\boldsymbol\beta(\mathbf G)=\mathbf G$ found by a multi-start root search (\cref{app:sec:parquet_rg_fixed_trajectories_and_numerical_determination}).

\subsection{Instability classification via test vertices}\label{sec:van_hove_patch_model:instability_classification_via_test_vertices}

To identify the leading instability along the flow, we add an infinitesimal test vertex $\Delta^X$ for each candidate order $X$ to the action and follow its renormalization (\cref{app:sec:test_vertex_projections}).
The test vertex also renormalizes through one-loop diagrams as the interaction, but only linearly in itself, with the running couplings of channel $X$ as the kernel
\begin{equation}
    \frac{d\Delta^X(y)}{dy}=-\,g^X(y)\,\Delta^X(y)\,,\qquad \Delta^X(0)=1\,.
    \label{eq:testvertex_flow_main}
\end{equation}
Here $g^X(y)$ is the effective interaction in channel $X$, a fixed linear combination of the running patch couplings that we list below.
To indicate the difference between running couplings of a physical channel $X$ and the momentum structure index $i$ of an interaction $g$, we denote the former by a superscript, the latter by a subscript.

\paragraph*{Order parameters.}
We consider pairing instabilities $\Delta^{\rm SC}(K)=\braket{\psi_{K}M_{\sigma_1\sigma_2}T_{\tau_1\tau_2}\psi_{-K}}$ and density waves $\Delta^{\rm DW}(K,Q)=\braket{\psi^\dagger_{K+Q}M_{\sigma_1\sigma_2}T_{\tau_1\tau_2}\psi_{K}}$, where $M$ ($T$) acts in spin (flavor) space and is either the identity or a generator of SU($N$) (SU($M$)), as listed in \cref{tab:OP_generators}.
Because Fermi statistics require $\Delta^{\rm SC}$ to be antisymmetric under the exchange of the two fermions, the pairing channels with an antisymmetric matrix $M$ or $T$ and the identity in the other space have an even spatial part ($s$- or $d$-wave).
Odd-parity pairing is not captured by the patch model, where the patch momenta satisfy $P_\alpha\equiv-P_\alpha$ and lattice harmonics evaluate to zero at $P_\alpha$~\cite{raoVanHoveSingularities2025}.
The pairing channel $\Delta^{\rm SC}_\sigma$ ($\Delta^{\rm SC}_\tau$) describes a pair that is antisymmetric in spin (flavor) and symmetric in flavor (spin).
We refer to them as spin-antisymmetric and flavor-antisymmetric pairing, respectively. 
For $N=2$ ($M=2$) the antisymmetric pair is the usual spin (flavor) singlet; for $N>2$ ($M>2$) it transforms in the $N(N-1)/2$- [$M(M-1)/2$-] dimensional antisymmetric representation. 
Among the density waves, the CDW is a charge modulation at wave vector $Q$ without flavor structure, whereas the SDW modulates the polarization of the SU($N$) index, the FDW that of the SU($M$) index, and the SFDW the combined spin-flavor polarization.
Each density wave can occur with an $s$-wave form factor (``real'' order) or with a $d$-wave form factor that is odd under $K\to K+Q$ (``imaginary'' order).
The $d$-wave form factor $d_{x^2-y^2}(K)$ obeys $d_{x^2-y^2}(K+Q)=-d_{x^2-y^2}(K)$, which makes the order parameter purely imaginary, $\Delta^{\rm iCDW}=-[\Delta^{\rm iCDW}]^\ast$ (\cref{app:sec:test_vertex_projections:density_wave_channels}).

The iCDW corresponds to a pattern of staggered orbital currents (staggered flux, loop currents)~\cite{christosModelDwaveSuperconductivity2023, ghoshInterplayStaggeredFlux2002}, which breaks time-reversal symmetry.
For iSDW (iFDW) these orders accordingly describe spin (flavor) loop currents. 
\begin{table}[t]
    \centering
    \begin{tabular}{c|c|c|c|c|c|c}
        &$\Delta^{\rm SC}_{\sigma}$ & $\Delta^{\rm SC}_{\tau}$&CDW & SDW & FDW & SFDW\\
         \hline
        $M$ & $\mathbf{M}^n$ & $\mathbf{1}_\sigma$ & $\mathbf{1}_\sigma$ & $\mathbf{M}^n$ & $\mathbf{1}_\sigma$ & $\mathbf{M}^n$ \\
        $T$ & $\mathbf{1}_\tau$ & $\mathbf{T}^n$ & $\mathbf{1}_\tau$ & $\mathbf{1}_\tau$ & $\mathbf{T}^m$ & $\mathbf{T}^m$
    \end{tabular}
    \caption{
        The matrix combinations $M$ and $T$ for the respective pairing and density wave order parameter.
        Note that only anti-symmetric generators of the respective Lie algebra appear for $\Delta^{\mathrm{SC}}_{\sigma,\tau}$, \textit{i.e.}, $\mathbf{M}_{i,j}=-\mathbf{M}_{j,i}$ or analogously for $\mathbf{T}$, corresponding to even spatial part of the pairing. 
        }
    \label{tab:OP_generators}
\end{table}

The effective interactions in the pairing channels, for $\Delta^{\rm SC}_{\sigma/\tau}$ and $s$- or $d$-wave symmetry, are
\begin{align}
    g_{\sigma/\tau}^{s\rm SC} &= g_4\pm h_4 + (N_p-1)(g_3\pm h_3),
    \label{eq:sc_swave}\\
    g_{\sigma/\tau}^{d\rm SC} &= g_4\pm h_4 - (g_3\pm h_3),
    \label{eq:sc_dwave}
\end{align}
where the upper (lower) sign refers to $\Delta^{\rm SC}_{\sigma}$ ($\Delta^{\rm SC}_{\tau}$).
For the density waves, the real and imaginary effective interactions are
\begin{align}
    g^{\rm CDW}   &= d(y)\bigl(-g_2 - M h_2 + N h_1 + N M g_1\nonumber\\
                  &\phantom{{}=d(y)(}\,
                     - g_3 - M h_3 + N h_3 + N M g_3\bigr)\label{eq:gCDW}\\
    g^{\rm iCDW}  &= d(y)\bigl(-g_2 - M h_2 + N h_1 + N M g_1\nonumber\\
                  &\phantom{{}=d(y)(}\,
                     + g_3 + M h_3 - N h_3 - N M g_3\bigr)\label{eq:giCDW}\\
    g^{\rm SDW}   &= d(y)(-g_2 - M h_2 - g_3 - M h_3)\label{eq:gSDW}\\
    g^{\rm iSDW}   &= d(y)(-g_2 - M h_2 + g_3 + M h_3)\label{eq:giSDW}\\
    g^{\rm FDW}   &= d(y)(-g_2 + N h_1 - g_3 + N h_3)\label{eq:gFDW}\\
    g^{\rm iFDW}   &= d(y)(-g_2 + N h_1 + g_3 - N h_3)\label{eq:giFDW}\\
    g^{\rm SFDW}  &= d(y)(-g_2 - g_3)\label{eq:gSFDW}\\
    g^{\rm iSFDW}  &= d(y)(-g_2 + g_3).\label{eq:giSFDW}
\end{align}
The effective interactions of the imaginary orders follow from those of the real orders by reversing the sign of the pair-hopping terms, $g_3,h_3\to-g_3,-h_3$, which transfer the particle-hole pair from $K$ to $K+Q$, where the $d$-wave form factor changes sign.

\paragraph*{Critical exponents and divergence criterion.}
Along the fixed trajectory \cref{eq:fixedtraj_ansatz} the channel couplings behave as $g^{X}(y)=G^{\rm X}/(y_c-y)$, where $G^{\rm X}$ is the corresponding combination of the amplitudes $\mathbf G$.
Integrating \cref{eq:testvertex_flow_main} gives the power law
\begin{equation}
    \Delta^X(y)\sim(y_c-y)^{\beta^X}\,,\qquad \beta^X=G^{\rm X}\,.
\end{equation}
The associated susceptibility obeys $d\chi^X/dy=\kappa^X(\Delta^X)^2$ with $\kappa^X=O(1)$ (\cref{app:sec:test_vertex_projections:susceptibility}), so that $\chi^X\sim(y_c-y)^{2\beta^X+1}$ diverges if and only if $\beta^X<-1/2$.
A channel with $-1/2<\beta^X<0$ is attractive, but its susceptibility remains finite.
We therefore identify the leading instability as the channel with the most negative exponent, provided that it satisfies $\beta^X<-1/2$.


\section{Results}\label{sec:results}

\subsection{Parquet RG phase diagrams}\label{sec:results:parquet_rg_phase_diagrams}

\begin{figure}
    \centering
    \includegraphics[width=1\linewidth]{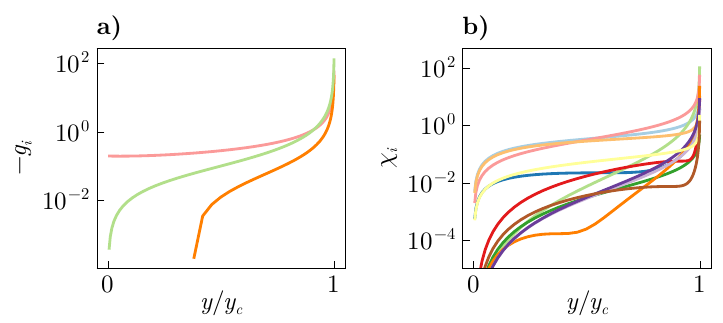}
    \phasekey{a): \kSCd\kSDW\kiCDW\\ b): \kSCs\kOrbSCs\kSCd\kOrbSCd\kSDW\kiSDW\kCDW\kiCDW\kFDW\kiFDW\kSFDW\kiSFDW}
    \caption{
        \textbf{Parquet RG flow} for the triangular lattice for $N_p=3$, $(U,\VH)=(0.1,-0.05)$ and $(N ,M)=(2,2)$.
        a) Flow of the SDW, iCDW and $d$-wave SC couplings.
        b) Flow of the susceptibilities $\chi_i$.
        }
    \label{fig:PRG_flow}
\end{figure}
\cref{fig:PRG_flow} shows a representative flow on the triangular lattice for $(N,M)=(2,2)$ and $(U,\VH)=(0.1,-0.05)$, \textit{i.e.}, a ferromagnetic Hund coupling.
At $\VH=0$, the SU($4$) symmetric model orders in the iCDW channel on the triangular lattice~\cite{linChiralTwistHigh$T_c$2019}; the finite $\VH$ breaks this symmetry and favors spin-antisymmetric $d$-wave superconductivity, which is the leading instability for this parameter set.

\begin{figure}
    \centering
    \includegraphics[width=1.0\linewidth]{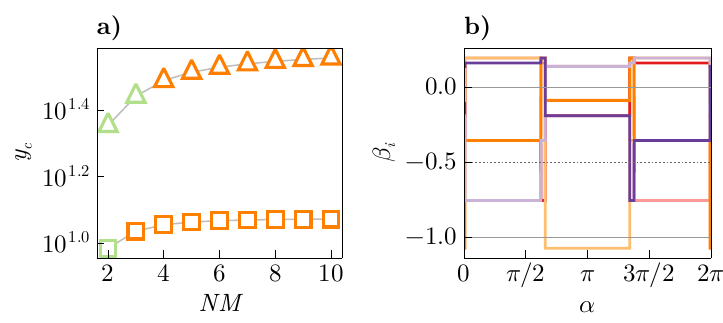}
    \phasekey{\kSCd\kSDW\kiSDW\kCDW\kiCDW\kFDW\kiFDW}
    \caption{
        \textbf{Parquet instabilities} for the square ($\square$) and triangular ($\triangle$) lattice.
        a) Instabilities as function of $NM$ for initial values $g_i(0)=0.05$ and $h_i=0$. 
        b) The critical exponents $\beta^{\rm CDW}, \beta^{\rm iCDW}, \beta^{\rm SDW}, \beta^{\rm iSDW}, \beta^{\rm FDW}$ and $\beta^{\rm iFDW}$  for $(N,M) = (2,2)$ on the square lattice with $(U,\VH)=0.1\cdot(\cos (\alpha), \sin( \alpha))$.
        }
    \label{fig:prg_sun}
\end{figure}

\textit{SU($NM$)-symmetric case.}
We first discuss the SU($NM$)-symmetric case ($\VH=0$) on both lattices, see \cref{fig:prg_sun}~a).
On the square lattice, the $d$-wave SC and SDW instabilities are degenerate at leading order for SU($2$)~\cite{PhysRevLett.81.3195}.
Increasing $NM>2$ lifts this degeneracy in favor of the iCDW, in accordance with the large-$NM$ limit~\cite{affleckLargenLimitHeisenbergHubbard1988,marstonLarge$n$LimitHubbardHeisenberg1989}, and the critical scale converges with $NM$.
On the triangular lattice, the SDW is always subleading. 
We find that $d$-wave SC wins for $NM<4$ and the iCDW takes over for $NM\ge4$, in agreement with \cite{linChiralTwistHigh$T_c$2019} for $NM=4$.

The ordering scale on the triangular lattice is lower than on the square lattice, \textit{i.e.}, the triangular lattice is less prone to ordering.
The triangular geometry reduces the nesting of the Fermi surface and thereby the growth of the PH bubble, which explains the subleading SDW and the persistence of $d$-wave SC up to $NM=3$.
This is visible in \cref{eq:betafunctions}, where the PH contributions, \textit{i.e.}, all terms $\propto d(y)$, are weighted only with $d_0=1/2$ relative to the PP contributions, which drive the pairing couplings $g_3,g_4$ (and $h_3,h_4$) entering \cref{eq:sc_swave,eq:sc_dwave}, and the third patch adds further PP terms $\propto(N_p-2)$ to $dg_3/dy$ and $dh_3/dy$. 
With increasing $NM$, the iCDW gains relative to the SDW and to pairing, because $NM$ multiplies $g_1 - g_3$ in the iCDW \cref{eq:giCDW}, enhancing its attraction once $g_3 > g_1$, while it makes the CDW \cref{eq:gCDW} more repulsive for $U > 0$.
As for pairing, the iCDW becomes attractive primarily through second-order processes~\cite{linChiralTwistHigh$T_c$2019,PhysRevB.111.195157}: at the bare level $g_1=g_2=g_3$, so that $g^{\rm iCDW}=0$, and $g_3>g_1$ is only generated by the flow.

\begin{figure}
    \centering
    \includegraphics[width=1\linewidth]{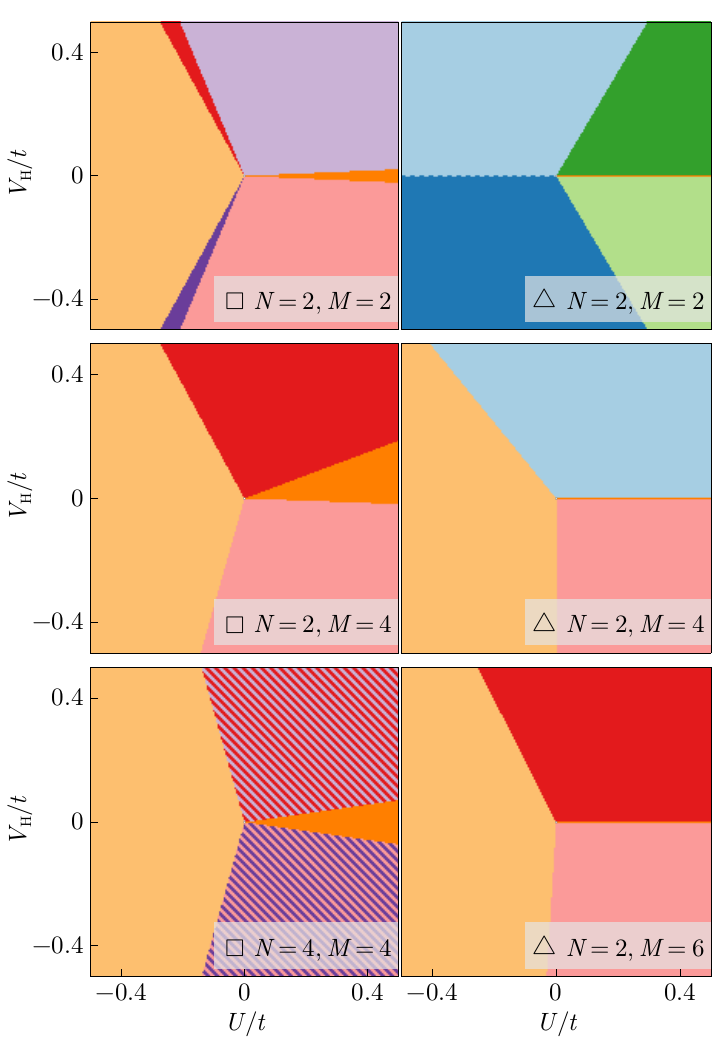}
    \phasekey{\kSCs\kOrbSCs\kSCd\kOrbSCd\kSDW\kiSDW\kCDW\kiCDW\kFDW\kiFDW}
    \caption{
        \textbf{Parquet RG phase diagrams} as a function of $U$ and $\VH$ for varying $N, \ M$ and lattice geometry (see plot labels). 
        Hatched regions indicate two degenerate leading instabilities. 
    }
    \label{fig:prg_phasediagrams}
\end{figure}

\textit{Dependence on Hund's coupling.}
We now turn to the effect of Hund's coupling $\VH$.
\cref{fig:prg_sun}~b) shows a scan over the angle $\alpha$, with $(U,\VH)=0.1\cdot(\cos\alpha,\sin\alpha)$, for the square lattice at $N=M=2$, which is a circular cut through the phase diagram in the top left of \cref{fig:prg_phasediagrams}.

The iCDW is the leading instability only within a narrow window $|\alpha|\lesssim\pi/72$ around $\VH=0$ ($U>0$).
Away from this window, the sign of $\VH$ selects the type of density wave: for $\VH<0$ ($11\pi/8\lesssim\alpha\lesssim2\pi-\pi/72$) the SDW leads, and for $\VH>0$ ($\pi/72\lesssim\alpha\lesssim5\pi/8$) the FDW.
For $N=2$ this means that a ferromagnetic Hund's coupling ($\VH<0$) favors magnetic (SDW) order, whereas an antiferromagnetic one favors the FDW.
This selection is already encoded at the bare level in \cref{eq:gSDW,eq:gFDW}, where with $h_i(0)=-\VH$, $g^{\rm SDW}\propto-(U-M\VH)$ and $g^{\rm FDW}\propto-(U+N\VH)$, so that $\VH<0$ ($\VH>0$) makes the SDW (FDW) channel more attractive.
For attractive $U$ ($2\pi/3\lesssim\alpha\lesssim4\pi/3$) a CDW leads, since the RPA bubble resummation of the charge channel for large $NM\gg1$
\begin{equation}
    \Gamma^{\rm CDW}=\frac{U}{1+NM\,U\Pi_+}
    \label{eq:CDW_RPA_ladder}
\end{equation}
becomes unstable already at the bare level once $U<0$ (note that $\Pi_+>0$), without requiring a fluctuation-induced (second-order) mechanism; it also has an advantage via the factor $NM$ over s-wave SC.
Two narrow intervals of iSDW ($5\pi/8\lesssim\alpha\lesssim2\pi/3$) and iFDW ($4\pi/3\lesssim\alpha\lesssim11\pi/8$) separate the CDW from the FDW and the SDW.
The diagram is invariant under $\alpha\to2\pi-\alpha$, \textit{i.e.}, $\VH\leftrightarrow - \VH$, combined with SDW$\leftrightarrow$FDW and iSDW$\leftrightarrow$iFDW, as required by the duality for $N=M$.

\cref{fig:prg_phasediagrams} collects phase diagrams in the $(U,\VH)$ plane for the square ($\square$) and triangular ($\triangle$) lattices and several combinations of $N$ and $M$; further combinations are shown in \cref{app:sec:additional_data:prg_data}.
In all panels, the leading instability is constant along rays of fixed direction in the $(U,\VH)$ plane, \textit{i.e.}, writing $(U,\VH)=r(\cos\alpha,\sin\alpha)$ as before, the phase diagram depends on $\alpha$ but not on $r$ (cf.\ \cref{fig:prg_sun}~b)), a direct consequence of the fixed trajectories.
For all combinations of $N$, $M$ and $N_p$, the SU($NM$)-symmetric line $U>0$, $\VH=0$ hosts an iCDW, consistent with \cref{fig:prg_sun}, since $N,M\geq2$ implies $NM\geq4$.
On the triangular lattice the iCDW window is very narrow and not resolved on the scale of \cref{fig:prg_phasediagrams}; for a more detailed view, see \cref{fig:prg_results_triangular_lattice_icdw_wedge} below.

\emph{Square lattice.} For the combinations $(N,M)=(2,2)$, $(2,4)$ and $(4,4)$, the CDW is the leading instability for $U<0$. 
Of the candidate orders in \cref{tab:OP_generators}, neither pairing nor the SFDW leads anywhere on the square lattice. 
As required by the duality, the phase diagrams for $N=M$ are symmetric under $\VH\to-\VH$ with (i)SDW$\leftrightarrow$(i)FDW.
Going from $N=M=2$ to $N=M=4$, the iCDW window widens, and the SDW (FDW) for $\VH<0$ ($\VH>0$) becomes degenerate with the iFDW (iSDW).
The widening follows from the effective coupling \cref{eq:giCDW}, which contains the closed-loop factor $NM$.
Above $N=M=4$, the iCDW window shrinks, see \cref{app:fig:prg_results_square_lattice_icdw_wedge}.
The competing iSDW and iFDW couplings grow only with $N$ or $M$ separately. 
Physically, fluctuations in the iCDW channel benefit from all additional components, whereas the iSDW and iFDW are adjoint orders that benefit only from increasing the flavor and spin degeneracies, respectively, which are summed over in the closed loop.
For $N \neq M$, the phase diagrams are no longer symmetric under $\VH\to-\VH$.
We observe that the iCDW window shifts towards $\VH>0$ for $N<M$ and towards $\VH<0$ for $N>M$.
Likewise, for $N<M$ neither the FDW nor the iFDW leads anywhere: the FDW region at $\VH>0$ is taken over by the iSDW, and the narrow iFDW interval between the CDW and the SDW at $\VH<0$ disappears.
For $N>M$ the roles of the (i)SDW and the (i)FDW are interchanged. 
This follows from the multiplicities in the effective couplings \cref{eq:gSDW,eq:giSDW,eq:gFDW,eq:giFDW}, where $h_2,h_3$ enter the (i)SDW with a factor $M$ and $h_1,h_3$ enter the (i)FDW with a factor $N$.
Further changing $N$ and $M$ modifies the phase boundaries only quantitatively, see \cref{app:fig:prg_phasediagram_square}.

\emph{Triangular lattice.} The triangular lattice has weaker nesting than the square lattice ($d_0=1/2$), which reduces the growth of the PH bubble. 
This results in more pairing phases throughout the phase diagram.
At $N=M=2$ the diagram is governed mostly by pairing. 
For $U>0$, $d$-wave pairing dominates, with antisymmetric spin pairing for $\VH<0$ ($5\pi/3\lesssim\alpha<2\pi$) and antisymmetric flavor pairing for $\VH>0$ ($0<\alpha\lesssim\pi/3$).
These pairing states meet at $\VH=0$, where the iCDW leads only at exactly $\alpha=0$ (cf.\ \cref{fig:prg_results_triangular_lattice_icdw_wedge}).
Naturally, attractive $U<0$ leads to $s$-wave pairing, which is flavor-antisymmetric for $\VH<0$ and spin-antisymmetric for $\VH>0$.
For $N=M=2$, the $s$-wave states also extend into the $U>0$ region: the bare $s$-wave interaction in the spin-antisymmetric (flavor-antisymmetric) channel is proportional to $U-\VH$ ($U+\VH$) and is therefore attractive already for $\VH>U$ ($\VH<-U$). 
They overtake the $d$-wave states for $|\alpha|\gtrsim\pi/3$.
The two halves are again mapped onto each other by the duality.
\begin{figure}
    \centering
    \includegraphics[width=1\linewidth]{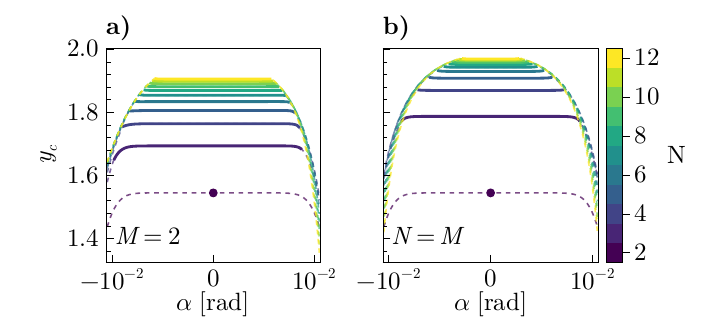}
    \caption{
        A closer look into the triangular lattice phase diagrams as a function of small $\alpha$ for $N_p=3$.
        Left: constant $M=2$ and varying $N$; 
        right: varying $N$ and $M$ with $N=M$.
        Shown is the critical scale $y_c$; solid lines mark the range of $\alpha$ in which the iCDW is the leading instability, dashed lines the continuation where another instability leads. 
        For $N=M=2$ the iCDW leads only at $\alpha=0$ (dot). 
        Note the symmetric-logarithmic $\alpha$ axis.
        }
    \label{fig:prg_results_triangular_lattice_icdw_wedge}
\end{figure}

The SU($NM$)-symmetric iCDW window around $\VH=0$ is considerably smaller on the triangular lattice than on the square lattice, consistent with the reduced nesting. 
\cref{fig:prg_results_triangular_lattice_icdw_wedge} shows a closer look at the small-$\alpha$ region for $N_p=3$.
For $N=M=2$ the window is infinitesimally small, \textit{i.e.}, the iCDW is present only at exactly $\VH=0$; for all other combinations of $N$ and $M$ it is finite but decreases with increasing $N$ and $M$.
For strongly unequal $N$ and $M$ ($2=N\ll M$ with $M>5$, or $N\gg M=2$ with $N>5$), the phase diagram resembles that of the square lattice, and the closer $N$ and $M$ are, the fewer phases appear, see \cref{app:fig:prg_phasediagram_triangular}.
For intermediate asymmetry $2<M<N-2$ ($2<N<M-2$), a FDW (SDW) phase survives on the $\VH>0$ ($\VH<0$) $U>0$ side, whereas the other side is dominated by CDW order.
Finally, for $2<M$, $2<N$ and $|N-M|<3$, the only non-CDW phase is the iCDW at $\VH\sim 0$, $U>0$, consistent with the SU($NM$)-symmetric case.


\subsection{TUfRG results}\label{sec:results:tufrg_results}

To complement the parquet RG analysis, we now resolve the entire Brillouin zone and study the underlying lattice models with the TUfRG approach introduced above in \cref{sec:frg_flow_equations} (implementation details in \cref{app:sec:tufrg_implementation_details:numerical_parameters}).
\begin{figure}
    \centering
    \includegraphics[width=1\linewidth]{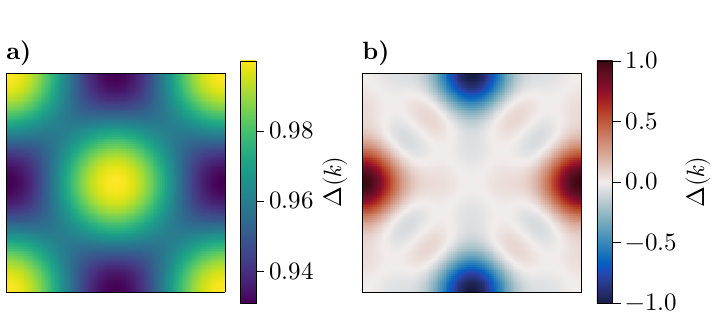}
    \caption{
    \textbf{Eigenvector of the leading eigenvalue} for
    a) the SDW corresponding to the $A_1$ ($s$-wave) irreducible lattice representation.
    b) Eigenvector of the leading eigenvalues for the iCDW corresponding to the $B_1$ ($d$-wave) irreducible lattice representation. 
    They correspond to the square lattice SDW ($NM=2$) and iCDW ($NM=11$) instabilities in \cref{fig:tufrg_sun_ncrit}.
    }
    \label{fig:momentum_structure}
\end{figure}
As in the PRG, we distinguish real and imaginary density waves, now according to the momentum structure of the leading order-parameter eigenfunction.
The form-factor structure of the leading eigenvector is shown in \cref{fig:momentum_structure} for an SDW and an iCDW on the square lattice. 
It is obtained by inverting the form-factor projection, \cref{app:eq:ff_projection}.

\textit{SU($NM$)-symmetric case.}
\begin{figure}
    \centering
    \includegraphics[width=1\linewidth]{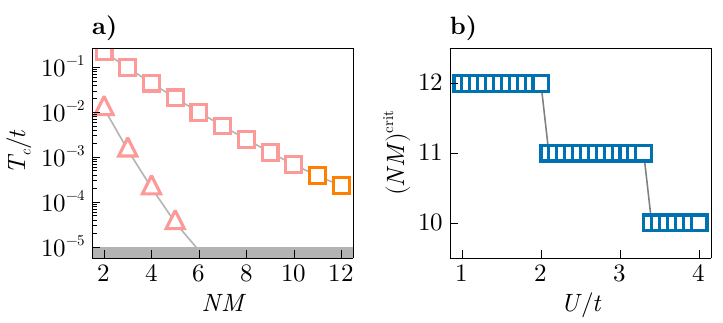}
    \phasekey{\kSDW\kiCDW}
    \caption{
    \textbf{SU($NM$) TUfRG results}
    a) $T_c$ as function of $NM$ for fixed $U=3t$ for the square ($\square$) and triangular ($\triangle$) lattice; the gray band is below the numerical infrared temperature cutoff.
    The marker color indicates the leading instability.
    b) The critical flavor number $(NM)^{\rm crit}$  at which the leading instability changes from the SDW to the iCDW as a function of $U$ in the SU($NM$) invariant square lattice case. 
    }
    \label{fig:tufrg_sun_ncrit}
\end{figure}
At $\VH/t=0$ the model is SU($NM$)-symmetric, so that only the product $NM$ matters.
\cref{fig:tufrg_sun_ncrit}~a) shows the ordering temperature and the leading instability obtained from the TUfRG at $U=3t$ for the square ($\square$) and triangular ($\triangle$) lattices.
The critical temperature drops rapidly with $NM$; $\ln T_c$ decreases approximately linearly. 
On the triangular lattice $T_c$ falls below the cutoff $T_{\rm cutoff}=10^{-5}t$ already for $NM\gtrsim6$.

This suppression affects all ordering channels and follows from the structure of the flow equations. 
For $\phi=0$, \cref{eq:phd_V} reads $\partial_\Lambda\varphi^{\rm PHD}=NM\,\dot\Pi_+\varphi^{\rm PHD}_L\varphi^{\rm PHD}_R-\dot\Pi_+(\varphi^{\rm PHC}_L\varphi^{\rm PHD}_R+\varphi^{\rm PHD}_L\varphi^{\rm PHC}_R)$, and the number of components enters the one-loop flow \emph{only} through the first term, the closed fermion loop of the direct diagram.
This term screens the repulsive interaction, $\varphi^{\rm PHD}\simeq U/[1+NM\,U\Pi_+]$.
Since the screened vertex enters the PP, PHD and PHC diagrams quadratically, the fluctuation-induced attraction generated from it at second order decrease with $NM$, and the logarithmically growing bubbles must compensate this reduction, which lowers all critical temperatures together. 
The iCDW is the exception that eventually wins: once the fluctuation-induced $d$-wave part of the effective interaction in the PHD channel is attractive, the same closed loop $\propto NM$ counters the screening. 

On the triangular lattice, the ordering scales are much smaller. 
Where they are resolved ($NM\le5$ at $U=3t$), the SDW is the leading instability, \textit{i.e.}, the density wave wins over pairing; for $NM\ge6$ they fall below our infrared temperature cutoff, so that the transition to the iCDW cannot be assessed.
We checked that the triangular-lattice model at $U=4t$ shows a similar picture, only with slightly higher $T_c/t$ (not shown).

On the square lattice at $U=3t$, the SDW is the leading instability up to $NM=10$, followed by an iCDW for $NM\ge11$.  
We denote the critical number of components at which the instability changes from the SDW to the charge-type orders by $(NM)^{\rm crit}$.

In contrast to the PRG, where the leading instability does not depend on the bare interaction strength $|U|$, $(NM)^{\rm crit}$ depends on the interaction strength in the TUfRG. 
It decreases from $(NM)^{\rm crit}\ge12$ at $U\lesssim2t$ to $(NM)^{\rm crit}=10$ at $U\gtrsim 3.4t$ (\cref{fig:tufrg_sun_ncrit}~b).
A qualitative understanding follows from the RPA bubble resummation in the CDW channel, \cref{eq:CDW_RPA_ladder}, with $U$ replaced by $V_{\rm eff}$.
Since $|V_{\rm eff}|$ grows with $U$ (the fluctuation-induced attraction starts at order $U^2$) and $V_{\rm eff}\Pi_+ <0$, the divergence condition $1+NM\,V_{\rm eff}\Pi_+=0$ can already be reached at smaller $U$ for larger $NM$, and vice versa.
In addition, $V_{\rm eff}$ has to be attractive ($<0$) for the CDW to diverge, which can  be achieved through the spin-fluctuation-induced mechanism for bare interactions with $U>0$ and $NM\gg 1$~\cite{braunKohnLuttingerlikeMechanismUnconventional2025}.
In the PRG, by contrast, the $\beta$~functions are homogeneous in the couplings, so that $U$ only sets the critical scale $y_c$ but not the fixed trajectory and hence not the leading instability. 
In the TUfRG, the subleading (single-logarithmic and regular) contributions break this scale invariance: their weight relative to the leading $\ln^2$ terms depends on the critical scale and thereby on $U$.

For comparison, patched-Fermi-surface RG calculations report $(NM)^{\rm crit}\approx6$ at $U=3t$~\cite{honerkampUltracoldFermionsSUN2004}, and the patch model of the PRG gives $(NM)^{\rm crit}=3$ for the square lattice and $(NM)^{\rm crit}=4$ for the triangular lattice.
The critical value on the square lattice thus increases with the momentum resolution of the method from $(NM)^{\rm crit}=3$ (two patches) over $(NM)^{\rm crit}=6$ (patched Fermi surface) to $(NM)^{\rm crit}=11$ (TUfRG at $U=3t$).
We attribute this trend to the different momentum structure of the two orders.
The SDW is driven by the momentum-independent part of the $s$-wave PHC kernel, which every resolution represents well.
The $d$-wave iCDW, in contrast, is driven exclusively by the part of the kernel $V_{\rm eff}\Pi_+$ that is odd under $k\to k+Q$ because of its $d$-wave nature. 
Since the attraction in this channel is generated by the PHC diagram, \textit{i.e.}, by spin fluctuations, it is sensitive to the difference $\varphi^{\rm PHC}(q+Q)-\varphi^{\rm PHC}(q)$ of the effective interaction in the crossed channel.
For a given bubble, this difference is maximal if only a single pair of nested Van Hove momenta contributes coherently and the regular bubble $\Pi_+(\Gamma)$, which enters the flow of the iCDW channel via the spin fluctuations with opposite sign, is absent.  
These are precisely the assumptions of the patch model.
Any description that resolves the momentum dependence spreads the weight over several momenta and keeps $\Pi_+(\Gamma)$, which lowers the attraction and thus shifts $(NM)^{\rm crit}$ upwards.

For comparison, patched-Fermi-surface RG calculations report $(NM)^{\rm crit}\approx6$ at $U=3t$~\cite{honerkampUltracoldFermionsSUN2004}, and the patch model of the PRG gives $(NM)^{\rm crit}=3$ for the square lattice and $(NM)^{\rm crit}=4$ for the triangular lattice.
The critical value on the square lattice thus increases with the momentum resolution of the method from $(NM)^{\rm crit}=3$ (two patches) over $(NM)^{\rm crit}=6$ (patched Fermi surface) to $(NM)^{\rm crit}=11$ (TUfRG at $U=3t$).
We attribute this trend to the different momentum structure of the two orders.
The SDW is driven by the momentum-independent part of the $s$-wave PHC kernel, which every resolution represents well.
The $d$-wave iCDW, in contrast, is driven exclusively by the part of the kernel $V_{\rm eff}\Pi_+$ that is odd under $k\to k+Q$ because of its $d$-wave nature. 
Since the attraction in this channel is generated by the PHC diagram, \textit{i.e.}, by spin fluctuations, it is sensitive to the difference $\varphi^{\rm PHC}(q+Q)-\varphi^{\rm PHC}(q)$ of the effective interaction in the crossed channel.
For a given bubble, this difference is maximal if only a single pair of nested Van Hove momenta contributes coherently and the regular bubble $\Pi_+(\Gamma)$, which enters the flow of the iCDW channel via the spin fluctuations with opposite sign, is absent.  
These are precisely the assumptions of the patch model.
Any description that resolves the momentum dependence spreads the weight over several momenta and keeps $\Pi_+(\Gamma)$, which lowers the attraction and thus shifts $(NM)^{\rm crit}$ upwards.

\begin{figure}[t]
    \centering
    \includegraphics[width = \columnwidth]{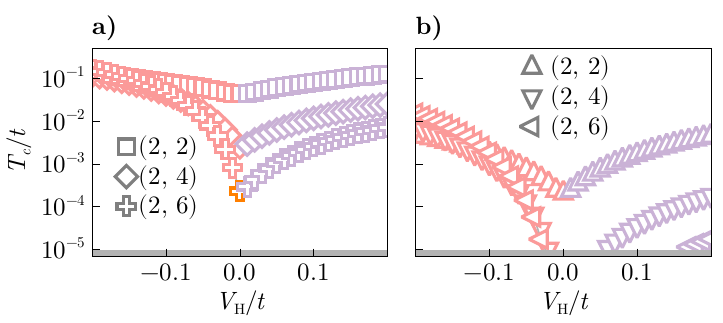}
    \phasekey{\kSDW\kiCDW\kFDW}
    \caption{
        \textbf{TUfRG instabilities} Critical temperature $T_c$ and type of leading instability vs.\ $\VH$ at $\mu_{\rm VH}$ with $U=3t$, $N=2$ for different values of $M$.
        a) square lattice.
        b) triangular lattice.
        The marker-shape indicates the $(N,M)$ combination and the color the type of instability.
        The gray bar denotes the numerical cut-off temperature $T_{\rm{cut-off}}/t=10^{-5}$.
    }
    \label{fig:tufrg_phasediagram}
\end{figure}

\textit{Dependence on the Hund's coupling.} \cref{fig:tufrg_phasediagram} shows the critical temperature and the leading instability for $U=3t$ and $N=2$ as a function of $\VH$ and for $M=2,4,6$, for the square (a) and triangular (b) lattices.
At $\VH/t=0$ the results coincide with \cref{fig:tufrg_sun_ncrit}.
Because of the exact duality of \cref{sec:exact_vertex_decomposition,app:sec:exact_flavor_duality}, the corresponding results for $N>M$ follow from those for $N<M$ by $\VH\to-\VH$ and SDW$\leftrightarrow$FDW.

For all values of $\VH$ we find a density wave at the nesting vector $Q$ (\cref{sec:van_hove_patch_model:van_hove_singularity_and_patch_geometry}), consistent with the dominance of the PH bubble at perfect nesting.
The sign of $\VH$ selects its type: an SDW for $\VH/t<0$ and an FDW for $\VH/t>0$.
This follows from the bare couplings in the channel compositions \cref{eq:tufrg_SDW,eq:tufrg_FDW}, $\Gamma_0^{(4),\mathrm{SDW}}=-U+M\VH$ and $\Gamma_0^{(4),\mathrm{FDW}}=-U-N\VH$, where the sign of $\VH$ determines which of the two is more attractive, and it is preserved by the RPA-like resummation.
For $N=2$, the ferromagnetic Hund coupling ($\VH<0$) thus favors the SDW.

\begin{figure}
    \centering
    \includegraphics[width=1\linewidth]{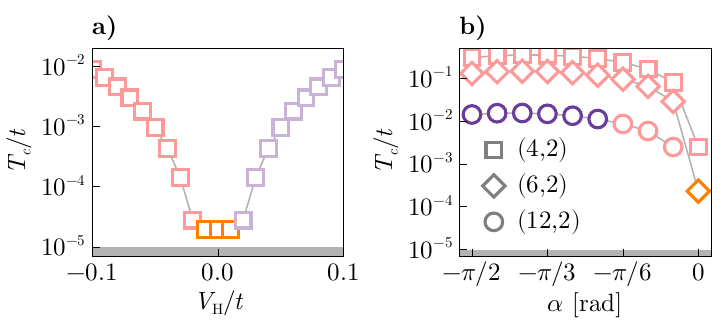}
    \phasekey{\kSDW\kiCDW\kFDW\kiFDW}
    \caption{
        a) Critical temperature $T_c$ and type of leading instability vs.\ $\VH$ at $\mu_{\rm VH}$ with $U=3t$, $N=M=4$ for the square lattice.
        b) A circular cut through interaction space $(U/t,\VH/t) = 3 \cdot(\cos \alpha, \sin \alpha)$, $-\pi/2\le\alpha\le0$, for $(N,M) \in \{(4,2),(6,2),(12,2)\}$.
    }
    \label{fig:su4su4_circularcut}
\end{figure}

Near $\VH/t=0$ the SU($NM$)-symmetric competition between the SDW and the charge-type orders is recovered, and its outcome depends on $NM$.
At $(N,M)=(2,6)$, the iCDW is found only at the point $\VH/t=0$ of our $\VH$ grid, \textit{i.e.}, already a small Hund's coupling destroys the staggered-flux state in favor of the SDW or FDW.
For larger $N$ or $M$ (see \cref{fig:su4su4_circularcut}~a) for $N=M=4$), the iCDW extends over a larger range of $\VH$ around $\VH=0$, consistent with the closed-loop factor $NM$ in the charge-channel composition \cref{eq:tufrg_CDW}.

For small $|\VH/t|$, the critical temperature is suppressed with increasing $N$ or $M$, in line with the SU($NM$) screening discussed above, which depends on $NM$ only.
For larger $|\VH/t| \gtrsim 0.1$, this suppression is progressively lifted, and the curves for different $M$ approach and eventually cross on the $\VH/t<0$ side (\cref{fig:tufrg_phasediagram}). 
The SDW ordering temperature for $\VH/t<0$ grows with $M$, and, by duality, the FDW temperature for $\VH/t>0$ grows with $N$, consistent with the multiplicities $M$ and $N$ in the bare couplings \cref{eq:tufrg_SDW,eq:tufrg_FDW}.
On the other side, $\VH/t>0$ ($\VH/t<0$), the leading FDW (SDW) channel carries the factor $N$ ($M$) instead, and the closed-loop screening $\propto NM$ dominates, so that the suppression with $M$ ($N$) persists.
For this regime where the transition to an imaginary DW did not yet occur (see next paragraph), the duality relation can be summarized as
\begin{equation}
    T_c^{\rm SDW}(N,M,\VH<0)=T_c^{\rm FDW}(M,N,-\VH>0)
\end{equation}
which holds numerically up to relative errors $\sim 10^{-15}$.

If we sufficiently increase the ratios $N/M$ and $-\VH/U$ simultaneously, a transition from SDW to iFDW occurs, see Fig.~\ref{fig:su4su4_circularcut} b).
In this case, a KL-like mechanism for unconventional density waves sets in, only now in the exchange component of the vertex (Fig.~\ref{fig:interactions} e)). 
This is consistent with \cref{eq:tufrg_SDW,eq:tufrg_FDW,eq:tufrg_CDW}, where renormalizations change the sign of $\phi^{\mathrm{PHD}}$ in the $d$-wave channel, which eventually tips the balance between SDW and iFDW towards the latter.
The large ratios are needed to make sure the iCDW stays subleading despite the large number of components. 
The general duality $(N,M,\VH)\leftrightarrow(M,N,-\VH)$ implies the very same crossover between FDW and iSDW for $\VH>0$ and $M>N$.

\subsection{Comparison of methods}\label{sec:results:comparison}
The patch model and the TUfRG treat the same flow equations with different momentum resolution and different sets of retained diagrams.
Where they agree, the result is robust; where they disagree, the difference is a property of the approximation. 
The patch model keeps only the leading $\ln^2$ terms of a few momentum patches, so that it captures which orders compete and how $N$, $M$ and $\VH$ enter their couplings. Non-universal contributions are neglected.
The TUfRG also retains single-logarithmic and regular contributions and resolves momenta in the entire Brillouin zone so that critical values and the fate of near-degenerate orders depend on $U$ and on momenta away from the Van Hove points.

\textit{Screening and the staggered-flux state.}
In both approaches, the closed loop $\propto NM$ of \cref{eq:betafunctions,eq:phd_V} screens the repulsive $s$-wave interaction but amplifies the $d$-wave iCDW channel once its effective interaction has turned attractive, which drives the transition from the SDW to the iCDW on the square lattice for $NM>(NM)^{\rm crit}$.
In both, this iCDW survives a small Hund's coupling $\VH\neq0$, with a larger $U$ increasing the $\VH$ width of this window.
The value of $(NM)^{\rm crit}$ is not universal. 
It is $NM=3$ on the square lattice and independent of $U$ in the patch model, but $U$-dependent in the TUfRG, with $(NM)^{\rm crit}=11$ at $U=3t$.
The same holds for the ordering scale, which the TUfRG finds to decrease with $NM$ in the studied range, whereas the critical scale of the patch model saturates.

\textit{Density waves selected by the Hund's coupling.}
On the square lattice, both approaches find the SDW for $\VH<0$ and the FDW for $\VH>0$ at $N=M=2$, and the SDW (FDW) for $\VH<0$ ($\VH>0$) if $M>N$ ($N>M$).
Both also find that the $d$-wave variants can take over on the side favored by the larger multiplicity: the iFDW for $\VH<0$ and $N>M$, and, by duality, the iSDW for $\VH>0$ and $M>N$.
The two approaches differ in when this happens.
In the patch model, any $N>M$ suffices for the iFDW to replace the SDW outside the iCDW window, and at $N=M$ the two are degenerate (\cref{fig:prg_phasediagrams}).
In the TUfRG, the SDW remains leading for $(N,M)=(4,2)$ and $(6,2)$ and, at the values of $\VH$ studied, for $N=M=4$ (\cref{fig:su4su4_circularcut}).
The iFDW appears only at $(N,M)=(12,2)$ and for $\alpha\le-2\pi/9$, while the SDW still leads for $-\pi/6\le\alpha\le-\pi/18$ ($\VH/U\lesssim-0.84$ and $-0.58\lesssim\VH/U\lesssim-0.18$, respectively). 
The reason is that the two competitors are not equivalent beyond the patch approximation.
The SDW is momentum independent and driven by the bare coupling already at the RPA level, \cref{eq:tufrg_SDW}, whereas the $d$-wave iFDW has no bare attraction and must first be generated by fluctuations in the crossed channel.
The patch model, which only knows the momenta at the Van Hove points, treats both with the same logarithmic weight.
Away from these points the $d$-wave form factor is less favorable, so that larger ratios $N/M$ and $-\VH/U$ are required.

\textit{Superconductivity.}
The patch model finds $d$-wave pairing degenerate with the SDW on the square lattice for $NM=2$ and $\VH=0$~\cite{schulzSuperconductivityAntiferromagnetismTwoDimensional1987,furukawaRenormalizationGroupStudy2000,furukawaTruncationTwoDimensionalFermi1998,dzialoshinskiiSuperconductingTransitionsDue1987,kampfCompetingPhasesExtended2003}.
On the triangular lattice it finds $d$-wave pairing for $NM<4$ \cite{nandkishoreChiralSuperconductivityRepulsive2012}, and at $N=M=2$ pairing also for $\VH\neq0$.
The TUfRG, although it treats the particle-particle channel on the same footing as the particle-hole channels, finds a density wave in all runs that reach an instability on the triangular lattice: an SDW at $\VH=0$  for $NM\le5$ (\cref{fig:tufrg_sun_ncrit}~a)), and an SDW or FDW for $\VH\neq0$ (\cref{fig:tufrg_phasediagram}~b)).
The reason is that (near-)degeneracies of leading logarithms are lifted by subleading contributions. With full momentum resolution, the particle-hole nesting also away from the Van Hove points favors the SDW at Van Hove filling~\cite{metznerFunctionalRenormalizationGroup2012}, while doping away from it generically favors $d$-wave pairing, which is beyond the scope of this work.

\section{Conclusion}\label{sec:conclusion}

We studied how a Hund's coupling between the SU($N$) spins reshapes the competition between density-wave and superconducting instabilities in Hubbard models with SU($N$)\,$\times$\,SU($M$) flavor symmetry at Van Hove filling on the square and triangular lattices.
To this end, we combined a $\log^2$-controlled parquet RG for a Van Hove patch model with a truncated-unity fRG that resolves the momentum dependence in the full Brillouin zone.
On the formal side, the product-group symmetry together with fermionic antisymmetry reduces the two-particle vertex to two scalar functions. 
This closes the one-loop flow in both approaches and implies an exact duality $(N,M,\VH)\leftrightarrow(M,N,-\VH)$, which we verified numerically in the TUfRG.

In the SU($NM$)-symmetric limit, the number of components enters the one-loop flow only through the closed fermion loop. 
It screens the interaction in all channels and thereby lowers the ordering scales.
The same loop amplifies the $d$-wave charge channel once it has turned attractive.
With increasing $NM$, the SDW instability gives way to an imaginary CDW (staggered flux) instability. 
The corresponding critical number of components is $(NM)^{\rm crit}=3$ in the patch model on the square lattice, independent of $U$, and $(NM)^{\rm crit}=11$ at $U=3t$ in the TUfRG, where it decreases with increasing $U$. 
We attribute this difference to the $d$-wave kernel of the iCDW, which is maximal for a single coherent pair of nested Van Hove momenta and is reduced as the momentum resolution increases.
A Hund's coupling $\VH$ confines the iCDW to a narrow window around $\VH=0$ for the parameters studied.
Outside of this window, the sign of $\VH$ selects the leading density wave.
On the square lattice, both approaches find an SDW instability for $\VH<0$ and an FDW instability for $\VH>0$ at $N=M=2$, \textit{i.e.}, a ferromagnetic Hund's coupling favors magnetic order. 
For unequal $N$ and $M$, imaginary density waves favored by the larger multiplicity can take over, \textit{i.e.}, an iFDW instability for $\VH<0$ and $N>M$, and an iSDW instability for $\VH>0$ and $M>N$. 
These correspond to flavor or spin loop current orders.
In the patch model, this happens for any such imbalance, whereas in the TUfRG it requires a large ratio $N/M$ (or $M/N$) and a sizable $|\VH|/U$.
The two cases are related by the duality.
In addition, the patch model finds $d$-wave pairing for $U>0$ and $NM<4$ on the triangular lattice, and at $N=M=2$ also for $\VH\neq0$, where nesting is less effective, whereas pairing is absent in the TUfRG calculations because contributions of the nested Fermi surface away from Van Hove points promote density wave orders.

Our results open several directions for future work.
Including self-energy corrections will show how Fermi-surface deformations and the resulting reduction of nesting reshape the hierarchy of competing orders, which is of particular interest at large $NM$, where the channels lie close together.
On the methodological side, the patch model can be extended beyond leading logarithms and to odd-parity pairing, and the TUfRG beyond the static one-loop approximation, which will make the intermediate-coupling regime around $U=3t$ quantitatively accessible.
Since the TUfRG includes superconductivity on equal footing, it is well suited to clarify the role of pairing away from (perfectly) nested Van Hove filling and on the triangular lattice at larger $U$.
Further natural extensions are finite doping, other lattices such as the honeycomb and kagome lattices, and a treatment of the ordered phases, in particular the staggered-flux state and the flavor-density wave.

The SU($N$)\,$\times$\,SU($M$) structure we studied here is realized, at least approximately, in several platforms. 
Alkaline-earth(-like) atoms in optical lattices realize SU($N$)-symmetric fermions with an additional two-level orbital degree of freedom and an exchange interaction between the orbitals (in our notation, $\sigma$ is the orbital with $N=2$ and $\tau$ the nuclear spin)~\cite{gorshkovTwoorbitalSUNMagnetism2010,cazalillaUltracoldFermiGases2014}, and twisted transition-metal dichalcogenide bilayers can realize approximate SU(2)\,$\times$\,SU(2) structures~\cite{zhangSpinLiquidsPseudogap2020}.
A systematic comparison between theory and experiment and an analysis of symmetry-breaking effects beyond a Hund-like coupling will be interesting in future studies.

\section*{Acknowledgments}

We thank Lorenzo Del Re and Kilian Fraboulet for discussions. M.M.S. was funded by DFG within Project-ID 277146847, SFB 1238 (project C02), and the DFG Heisenberg programme (Project-ID 452976698). LC was supported by the Simons Foundation SFI-MPS-NFS-00006741-11, the Deutsche Forschungsgemeinschaft (DFG, German Research Foundation) under Germany’s Excellence Strategy–EXC–2111–390814868 and TRR 360 – 492547816, and by the European Union (ERC-2023-STG, Project 101115758 - QuantEmerge). Views and opinions expressed are, however, those of the authors only and do not necessarily reflect those of the European Union or the European Research Council Executive Agency. Neither the European Union nor the granting authority can be held responsible for them.

\bibliographystyle{apsrev4-2}
\bibliography{bibliography.bib}

\begin{thebibliography}{70}%
\makeatletter
\providecommand \@ifxundefined [1]{%
 \@ifx{#1\undefined}
}%
\providecommand \@ifnum [1]{%
 \ifnum #1\expandafter \@firstoftwo
 \else \expandafter \@secondoftwo
 \fi
}%
\providecommand \@ifx [1]{%
 \ifx #1\expandafter \@firstoftwo
 \else \expandafter \@secondoftwo
 \fi
}%
\providecommand \natexlab [1]{#1}%
\providecommand \enquote  [1]{``#1''}%
\providecommand \bibnamefont  [1]{#1}%
\providecommand \bibfnamefont [1]{#1}%
\providecommand \citenamefont [1]{#1}%
\providecommand \href@noop [0]{\@secondoftwo}%
\providecommand \href [0]{\begingroup \@sanitize@url \@href}%
\providecommand \@href[1]{\@@startlink{#1}\@@href}%
\providecommand \@@href[1]{\endgroup#1\@@endlink}%
\providecommand \@sanitize@url [0]{\catcode `\\12\catcode `\$12\catcode
  `\&12\catcode `\#12\catcode `\^12\catcode `\_12\catcode `\%12\relax}%
\providecommand \@@startlink[1]{}%
\providecommand \@@endlink[0]{}%
\providecommand \url  [0]{\begingroup\@sanitize@url \@url }%
\providecommand \@url [1]{\endgroup\@href {#1}{\urlprefix }}%
\providecommand \urlprefix  [0]{URL }%
\providecommand \Eprint [0]{\href }%
\providecommand \doibase [0]{https://doi.org/}%
\providecommand \selectlanguage [0]{\@gobble}%
\providecommand \bibinfo  [0]{\@secondoftwo}%
\providecommand \bibfield  [0]{\@secondoftwo}%
\providecommand \translation [1]{[#1]}%
\providecommand \BibitemOpen [0]{}%
\providecommand \bibitemStop [0]{}%
\providecommand \bibitemNoStop [0]{.\EOS\space}%
\providecommand \EOS [0]{\spacefactor3000\relax}%
\providecommand \BibitemShut  [1]{\csname bibitem#1\endcsname}%
\let\auto@bib@innerbib\@empty
\bibitem [{\citenamefont
  {Khaliullin}(2005)}]{khaliullinOrbitalOrderFluctuations2005}%
  \BibitemOpen
  \bibfield  {author} {\bibinfo {author} {\bibfnamefont {G.}~\bibnamefont
  {Khaliullin}},\ }\href {https://doi.org/10.1143/PTPS.160.155} {\bibfield
  {journal} {\bibinfo  {journal} {Progress of Theoretical Physics Supplement}\
  }\textbf {\bibinfo {volume} {160}},\ \bibinfo {pages} {155} (\bibinfo {year}
  {2005})}\BibitemShut {NoStop}%
\bibitem [{\citenamefont
  {Gunnarsson}(1997)}]{gunnarssonHubbardModelOrbital1997}%
  \BibitemOpen
  \bibfield  {author} {\bibinfo {author} {\bibfnamefont {O.}~\bibnamefont
  {Gunnarsson}},\ }\href {https://doi.org/10.1007/s002570050450} {\bibfield
  {journal} {\bibinfo  {journal} {Zeitschrift f{\"u}r Physik B Condensed
  Matter}\ }\textbf {\bibinfo {volume} {104}},\ \bibinfo {pages} {279}
  (\bibinfo {year} {1997})}\BibitemShut {NoStop}%
\bibitem [{\citenamefont {Mak}\ and\ \citenamefont
  {Shan}(2022)}]{makSemiconductorMoireMaterials2022}%
  \BibitemOpen
  \bibfield  {author} {\bibinfo {author} {\bibfnamefont {K.~F.}\ \bibnamefont
  {Mak}}\ and\ \bibinfo {author} {\bibfnamefont {J.}~\bibnamefont {Shan}},\
  }\href {https://doi.org/10.1038/s41565-022-01165-6} {\bibfield  {journal}
  {\bibinfo  {journal} {Nature Nanotechnology}\ }\textbf {\bibinfo {volume}
  {17}},\ \bibinfo {pages} {686} (\bibinfo {year} {2022})}\BibitemShut
  {NoStop}%
\bibitem [{\citenamefont {Liao}\ \emph {et~al.}(2021)\citenamefont {Liao},
  \citenamefont {Xu}, \citenamefont {Meng},\ and\ \citenamefont
  {Kang}}]{liaoCorrelatedInsulatingPhases2021}%
  \BibitemOpen
  \bibfield  {author} {\bibinfo {author} {\bibfnamefont {Y.-D.}\ \bibnamefont
  {Liao}}, \bibinfo {author} {\bibfnamefont {X.-Y.}\ \bibnamefont {Xu}},
  \bibinfo {author} {\bibfnamefont {Z.-Y.}\ \bibnamefont {Meng}},\ and\
  \bibinfo {author} {\bibfnamefont {J.}~\bibnamefont {Kang}},\ }\href
  {https://doi.org/10.1088/1674-1056/abcfa3} {\bibfield  {journal} {\bibinfo
  {journal} {Chinese Physics B}\ }\textbf {\bibinfo {volume} {30}},\ \bibinfo
  {pages} {017305} (\bibinfo {year} {2021})}\BibitemShut {NoStop}%
\bibitem [{\citenamefont {Xu}\ and\ \citenamefont
  {Balents}(2018)}]{PhysRevLett.121.087001}%
  \BibitemOpen
  \bibfield  {author} {\bibinfo {author} {\bibfnamefont {C.}~\bibnamefont
  {Xu}}\ and\ \bibinfo {author} {\bibfnamefont {L.}~\bibnamefont {Balents}},\
  }\href {https://doi.org/10.1103/PhysRevLett.121.087001} {\bibfield  {journal}
  {\bibinfo  {journal} {Phys. Rev. Lett.}\ }\textbf {\bibinfo {volume} {121}},\
  \bibinfo {pages} {087001} (\bibinfo {year} {2018})}\BibitemShut {NoStop}%
\bibitem [{\citenamefont {Stanescu}\ \emph {et~al.}(2008)\citenamefont
  {Stanescu}, \citenamefont {Galitski},\ and\ \citenamefont
  {Das~Sarma}}]{stanescuOrbitalFluctuationMechanism2008}%
  \BibitemOpen
  \bibfield  {author} {\bibinfo {author} {\bibfnamefont {T.~D.}\ \bibnamefont
  {Stanescu}}, \bibinfo {author} {\bibfnamefont {V.}~\bibnamefont {Galitski}},\
  and\ \bibinfo {author} {\bibfnamefont {S.}~\bibnamefont {Das~Sarma}},\ }\href
  {https://doi.org/10.1103/PhysRevB.78.195114} {\bibfield  {journal} {\bibinfo
  {journal} {Physical Review B}\ }\textbf {\bibinfo {volume} {78}},\ \bibinfo
  {pages} {195114} (\bibinfo {year} {2008})}\BibitemShut {NoStop}%
\bibitem [{\citenamefont {Li}\ \emph {et~al.}(1998)\citenamefont {Li},
  \citenamefont {Ma}, \citenamefont {Shi},\ and\ \citenamefont
  {Zhang}}]{liSU4TheorySpin1998}%
  \BibitemOpen
  \bibfield  {author} {\bibinfo {author} {\bibfnamefont {Y.~Q.}\ \bibnamefont
  {Li}}, \bibinfo {author} {\bibfnamefont {M.}~\bibnamefont {Ma}}, \bibinfo
  {author} {\bibfnamefont {D.~N.}\ \bibnamefont {Shi}},\ and\ \bibinfo {author}
  {\bibfnamefont {F.~C.}\ \bibnamefont {Zhang}},\ }\href
  {https://doi.org/10.1103/PhysRevLett.81.3527} {\bibfield  {journal} {\bibinfo
   {journal} {Physical Review Letters}\ }\textbf {\bibinfo {volume} {81}},\
  \bibinfo {pages} {3527} (\bibinfo {year} {1998})}\BibitemShut {NoStop}%
\bibitem [{\citenamefont {Kugel}\ \emph {et~al.}(2015)\citenamefont {Kugel},
  \citenamefont {Khomskii}, \citenamefont {Sboychakov},\ and\ \citenamefont
  {Streltsov}}]{kugelSpinorbitalInteractionFacesharing2015}%
  \BibitemOpen
  \bibfield  {author} {\bibinfo {author} {\bibfnamefont {K.~I.}\ \bibnamefont
  {Kugel}}, \bibinfo {author} {\bibfnamefont {D.~I.}\ \bibnamefont {Khomskii}},
  \bibinfo {author} {\bibfnamefont {A.~O.}\ \bibnamefont {Sboychakov}},\ and\
  \bibinfo {author} {\bibfnamefont {S.~V.}\ \bibnamefont {Streltsov}},\ }\href
  {https://doi.org/10.1103/PhysRevB.91.155125} {\bibfield  {journal} {\bibinfo
  {journal} {Physical Review B}\ }\textbf {\bibinfo {volume} {91}},\ \bibinfo
  {pages} {155125} (\bibinfo {year} {2015})}\BibitemShut {NoStop}%
\bibitem [{\citenamefont {Yamada}\ \emph {et~al.}(2018)\citenamefont {Yamada},
  \citenamefont {Oshikawa},\ and\ \citenamefont
  {Jackeli}}]{yamadaEmergent$mathrmSU4$Symmetry2018}%
  \BibitemOpen
  \bibfield  {author} {\bibinfo {author} {\bibfnamefont {M.~G.}\ \bibnamefont
  {Yamada}}, \bibinfo {author} {\bibfnamefont {M.}~\bibnamefont {Oshikawa}},\
  and\ \bibinfo {author} {\bibfnamefont {G.}~\bibnamefont {Jackeli}},\ }\href
  {https://doi.org/10.1103/PhysRevLett.121.097201} {\bibfield  {journal}
  {\bibinfo  {journal} {Physical Review Letters}\ }\textbf {\bibinfo {volume}
  {121}},\ \bibinfo {pages} {097201} (\bibinfo {year} {2018})}\BibitemShut
  {NoStop}%
\bibitem [{\citenamefont {Chichinadze}\ \emph {et~al.}(2022)\citenamefont
  {Chichinadze}, \citenamefont {Classen}, \citenamefont {Wang},\ and\
  \citenamefont {Chubukov}}]{chichinadzeSU4SymmetryTwisted2022a}%
  \BibitemOpen
  \bibfield  {author} {\bibinfo {author} {\bibfnamefont {D.~V.}\ \bibnamefont
  {Chichinadze}}, \bibinfo {author} {\bibfnamefont {L.}~\bibnamefont
  {Classen}}, \bibinfo {author} {\bibfnamefont {Y.}~\bibnamefont {Wang}},\ and\
  \bibinfo {author} {\bibfnamefont {A.~V.}\ \bibnamefont {Chubukov}},\ }\href
  {https://doi.org/10.1103/PhysRevLett.128.227601} {\bibfield  {journal}
  {\bibinfo  {journal} {Physical Review Letters}\ }\textbf {\bibinfo {volume}
  {128}},\ \bibinfo {pages} {227601} (\bibinfo {year} {2022})}\BibitemShut
  {NoStop}%
\bibitem [{\citenamefont {Zhang}\ and\ \citenamefont
  {Senthil}(2019)}]{zhangBridgingHubbardModel2019}%
  \BibitemOpen
  \bibfield  {author} {\bibinfo {author} {\bibfnamefont {Y.-H.}\ \bibnamefont
  {Zhang}}\ and\ \bibinfo {author} {\bibfnamefont {T.}~\bibnamefont
  {Senthil}},\ }\href {https://doi.org/10.1103/PhysRevB.99.205150} {\bibfield
  {journal} {\bibinfo  {journal} {Physical Review B}\ }\textbf {\bibinfo
  {volume} {99}},\ \bibinfo {pages} {205150} (\bibinfo {year}
  {2019})}\BibitemShut {NoStop}%
\bibitem [{\citenamefont {Zhang}\ and\ \citenamefont
  {Mao}(2020)}]{zhangSpinLiquidsPseudogap2020}%
  \BibitemOpen
  \bibfield  {author} {\bibinfo {author} {\bibfnamefont {Y.-H.}\ \bibnamefont
  {Zhang}}\ and\ \bibinfo {author} {\bibfnamefont {D.}~\bibnamefont {Mao}},\
  }\href {https://doi.org/10.1103/PhysRevB.101.035122} {\bibfield  {journal}
  {\bibinfo  {journal} {Physical Review B}\ }\textbf {\bibinfo {volume}
  {101}},\ \bibinfo {pages} {035122} (\bibinfo {year} {2020})}\BibitemShut
  {NoStop}%
\bibitem [{\citenamefont {Kiese}\ \emph {et~al.}(2020)\citenamefont {Kiese},
  \citenamefont {Buessen}, \citenamefont {Hickey}, \citenamefont {Trebst},\
  and\ \citenamefont {Scherer}}]{kieseEmergenceStabilitySpinvalley2020}%
  \BibitemOpen
  \bibfield  {author} {\bibinfo {author} {\bibfnamefont {D.}~\bibnamefont
  {Kiese}}, \bibinfo {author} {\bibfnamefont {F.~L.}\ \bibnamefont {Buessen}},
  \bibinfo {author} {\bibfnamefont {C.}~\bibnamefont {Hickey}}, \bibinfo
  {author} {\bibfnamefont {S.}~\bibnamefont {Trebst}},\ and\ \bibinfo {author}
  {\bibfnamefont {M.~M.}\ \bibnamefont {Scherer}},\ }\href
  {https://doi.org/10.1103/PhysRevResearch.2.013370} {\bibfield  {journal}
  {\bibinfo  {journal} {Physical Review Research}\ }\textbf {\bibinfo {volume}
  {2}},\ \bibinfo {pages} {013370} (\bibinfo {year} {2020})}\BibitemShut
  {NoStop}%
\bibitem [{\citenamefont {Gresista}\ \emph {et~al.}(2023)\citenamefont
  {Gresista}, \citenamefont {Kiese}, \citenamefont {Trebst},\ and\
  \citenamefont {Scherer}}]{gresistaSpinvalleyMagnetismTriangular2023}%
  \BibitemOpen
  \bibfield  {author} {\bibinfo {author} {\bibfnamefont {L.}~\bibnamefont
  {Gresista}}, \bibinfo {author} {\bibfnamefont {D.}~\bibnamefont {Kiese}},
  \bibinfo {author} {\bibfnamefont {S.}~\bibnamefont {Trebst}},\ and\ \bibinfo
  {author} {\bibfnamefont {M.~M.}\ \bibnamefont {Scherer}},\ }\href
  {https://doi.org/10.1103/PhysRevB.108.045102} {\bibfield  {journal} {\bibinfo
   {journal} {Physical Review B}\ }\textbf {\bibinfo {volume} {108}},\ \bibinfo
  {pages} {045102} (\bibinfo {year} {2023})}\BibitemShut {NoStop}%
\bibitem [{\citenamefont {Zhang}\ \emph {et~al.}(2021)\citenamefont {Zhang},
  \citenamefont {Sheng},\ and\ \citenamefont
  {Vishwanath}}]{zhangSU4ChiralSpin2021}%
  \BibitemOpen
  \bibfield  {author} {\bibinfo {author} {\bibfnamefont {Y.-H.}\ \bibnamefont
  {Zhang}}, \bibinfo {author} {\bibfnamefont {D.~N.}\ \bibnamefont {Sheng}},\
  and\ \bibinfo {author} {\bibfnamefont {A.}~\bibnamefont {Vishwanath}},\
  }\href {https://doi.org/10.1103/PhysRevLett.127.247701} {\bibfield  {journal}
  {\bibinfo  {journal} {Physical Review Letters}\ }\textbf {\bibinfo {volume}
  {127}},\ \bibinfo {pages} {247701} (\bibinfo {year} {2021})}\BibitemShut
  {NoStop}%
\bibitem [{\citenamefont {Zhang}\ \emph {et~al.}(2023)\citenamefont {Zhang},
  \citenamefont {Zhou},\ and\ \citenamefont
  {Zhang}}]{zhangApproximateSU4Spin2023}%
  \BibitemOpen
  \bibfield  {author} {\bibinfo {author} {\bibfnamefont {S.}~\bibnamefont
  {Zhang}}, \bibinfo {author} {\bibfnamefont {B.}~\bibnamefont {Zhou}},\ and\
  \bibinfo {author} {\bibfnamefont {Y.-H.}\ \bibnamefont {Zhang}},\ }\href
  {https://doi.org/10.48550/arXiv.2302.07750} {\bibinfo {title} {Approximate
  {{SU}}(4) spin models on triangular and honeycomb lattices in twisted
  {{AB-Stacked WSe}}\$\_2\$ homo-bilayer}} (\bibinfo {year} {2023}),\ \Eprint
  {https://arxiv.org/abs/2302.07750} {arXiv:2302.07750 [cond-mat.str-el]}
  \BibitemShut {NoStop}%
\bibitem [{\citenamefont {Xu}\ \emph {et~al.}(2022)\citenamefont {Xu},
  \citenamefont {Kang}, \citenamefont {Watanabe}, \citenamefont {Taniguchi},
  \citenamefont {Mak},\ and\ \citenamefont
  {Shan}}]{xuTunableBilayerHubbard2022}%
  \BibitemOpen
  \bibfield  {author} {\bibinfo {author} {\bibfnamefont {Y.}~\bibnamefont
  {Xu}}, \bibinfo {author} {\bibfnamefont {K.}~\bibnamefont {Kang}}, \bibinfo
  {author} {\bibfnamefont {K.}~\bibnamefont {Watanabe}}, \bibinfo {author}
  {\bibfnamefont {T.}~\bibnamefont {Taniguchi}}, \bibinfo {author}
  {\bibfnamefont {K.~F.}\ \bibnamefont {Mak}},\ and\ \bibinfo {author}
  {\bibfnamefont {J.}~\bibnamefont {Shan}},\ }\href
  {https://doi.org/10.1038/s41565-022-01180-7} {\bibfield  {journal} {\bibinfo
  {journal} {Nature Nanotechnology}\ }\textbf {\bibinfo {volume} {17}},\
  \bibinfo {pages} {934} (\bibinfo {year} {2022})}\BibitemShut {NoStop}%
\bibitem [{\citenamefont {Richaud}\ \emph {et~al.}(2022)\citenamefont
  {Richaud}, \citenamefont {Ferraretto},\ and\ \citenamefont
  {Capone}}]{richaudMimickingMultiorbitalSystems2022}%
  \BibitemOpen
  \bibfield  {author} {\bibinfo {author} {\bibfnamefont {A.}~\bibnamefont
  {Richaud}}, \bibinfo {author} {\bibfnamefont {M.}~\bibnamefont
  {Ferraretto}},\ and\ \bibinfo {author} {\bibfnamefont {M.}~\bibnamefont
  {Capone}},\ }\href {https://doi.org/10.3390/condmat7010018} {\bibfield
  {journal} {\bibinfo  {journal} {Condensed Matter}\ }\textbf {\bibinfo
  {volume} {7}},\ \bibinfo {pages} {18} (\bibinfo {year} {2022})}\BibitemShut
  {NoStop}%
\bibitem [{\citenamefont {Yamamoto}\ and\ \citenamefont
  {Morita}(2024)}]{yamamotoEngineeringLowEntropyQuantum2024}%
  \BibitemOpen
  \bibfield  {author} {\bibinfo {author} {\bibfnamefont {D.}~\bibnamefont
  {Yamamoto}}\ and\ \bibinfo {author} {\bibfnamefont {K.}~\bibnamefont
  {Morita}},\ }\href {https://doi.org/10.1103/PhysRevLett.132.213401}
  {\bibfield  {journal} {\bibinfo  {journal} {Physical Review Letters}\
  }\textbf {\bibinfo {volume} {132}},\ \bibinfo {pages} {213401} (\bibinfo
  {year} {2024})}\BibitemShut {NoStop}%
\bibitem [{\citenamefont {Cazalilla}\ and\ \citenamefont
  {Rey}(2014)}]{cazalillaUltracoldFermiGases2014}%
  \BibitemOpen
  \bibfield  {author} {\bibinfo {author} {\bibfnamefont {M.~A.}\ \bibnamefont
  {Cazalilla}}\ and\ \bibinfo {author} {\bibfnamefont {A.~M.}\ \bibnamefont
  {Rey}},\ }\href {https://doi.org/10.1088/0034-4885/77/12/124401} {\bibfield
  {journal} {\bibinfo  {journal} {Reports on Progress in Physics}\ }\textbf
  {\bibinfo {volume} {77}},\ \bibinfo {pages} {124401} (\bibinfo {year}
  {2014})}\BibitemShut {NoStop}%
\bibitem [{\citenamefont {Taie}\ \emph {et~al.}(2010)\citenamefont {Taie},
  \citenamefont {Takasu}, \citenamefont {Sugawa}, \citenamefont {Yamazaki},
  \citenamefont {Tsujimoto}, \citenamefont {Murakami},\ and\ \citenamefont
  {Takahashi}}]{taieRealizationSU2xSU6System2010}%
  \BibitemOpen
  \bibfield  {author} {\bibinfo {author} {\bibfnamefont {S.}~\bibnamefont
  {Taie}}, \bibinfo {author} {\bibfnamefont {Y.}~\bibnamefont {Takasu}},
  \bibinfo {author} {\bibfnamefont {S.}~\bibnamefont {Sugawa}}, \bibinfo
  {author} {\bibfnamefont {R.}~\bibnamefont {Yamazaki}}, \bibinfo {author}
  {\bibfnamefont {T.}~\bibnamefont {Tsujimoto}}, \bibinfo {author}
  {\bibfnamefont {R.}~\bibnamefont {Murakami}},\ and\ \bibinfo {author}
  {\bibfnamefont {Y.}~\bibnamefont {Takahashi}},\ }\href
  {https://doi.org/10.1103/PhysRevLett.105.190401} {\bibfield  {journal}
  {\bibinfo  {journal} {Physical Review Letters}\ }\textbf {\bibinfo {volume}
  {105}},\ \bibinfo {pages} {190401} (\bibinfo {year} {2010})}\BibitemShut
  {NoStop}%
\bibitem [{\citenamefont {de' Medici}(2017)}]{medici2017hundsmetalsexplained}%
  \BibitemOpen
  \bibfield  {author} {\bibinfo {author} {\bibfnamefont {L.}~\bibnamefont {de'
  Medici}},\ }\href {https://arxiv.org/abs/1707.03282} {\bibinfo {title}
  {Hund's metals, explained}} (\bibinfo {year} {2017}),\ \Eprint
  {https://arxiv.org/abs/1707.03282} {arXiv:1707.03282 [cond-mat.str-el]}
  \BibitemShut {NoStop}%
\bibitem [{\citenamefont {Yin}\ \emph {et~al.}(2011)\citenamefont {Yin},
  \citenamefont {Haule},\ and\ \citenamefont {Kotliar}}]{Yin2011kineticfrust}%
  \BibitemOpen
  \bibfield  {author} {\bibinfo {author} {\bibfnamefont {Z.~P.}\ \bibnamefont
  {Yin}}, \bibinfo {author} {\bibfnamefont {K.}~\bibnamefont {Haule}},\ and\
  \bibinfo {author} {\bibfnamefont {G.}~\bibnamefont {Kotliar}},\ }\href
  {https://doi.org/10.1038/nmat3120} {\bibfield  {journal} {\bibinfo  {journal}
  {Nature Materials}\ }\textbf {\bibinfo {volume} {10}},\ \bibinfo {pages}
  {932} (\bibinfo {year} {2011})}\BibitemShut {NoStop}%
\bibitem [{\citenamefont {Hirjibehedin}(2015)}]{Hirjibehedin2015}%
  \BibitemOpen
  \bibfield  {author} {\bibinfo {author} {\bibfnamefont {C.~F.}\ \bibnamefont
  {Hirjibehedin}},\ }\href {https://doi.org/10.1038/nnano.2015.225} {\bibfield
  {journal} {\bibinfo  {journal} {Nature Nanotechnology}\ }\textbf {\bibinfo
  {volume} {10}},\ \bibinfo {pages} {914} (\bibinfo {year} {2015})}\BibitemShut
  {NoStop}%
\bibitem [{\citenamefont {Honerkamp}\ and\ \citenamefont
  {Hofstetter}(2004)}]{honerkampUltracoldFermionsSUN2004}%
  \BibitemOpen
  \bibfield  {author} {\bibinfo {author} {\bibfnamefont {C.}~\bibnamefont
  {Honerkamp}}\ and\ \bibinfo {author} {\bibfnamefont {W.}~\bibnamefont
  {Hofstetter}},\ }\href {https://doi.org/10.1103/PhysRevLett.92.170403}
  {\bibfield  {journal} {\bibinfo  {journal} {Physical Review Letters}\
  }\textbf {\bibinfo {volume} {92}},\ \bibinfo {pages} {170403} (\bibinfo
  {year} {2004})}\BibitemShut {NoStop}%
\bibitem [{\citenamefont {Lin}\ and\ \citenamefont
  {Nandkishore}(2019)}]{linChiralTwistHigh$T_c$2019}%
  \BibitemOpen
  \bibfield  {author} {\bibinfo {author} {\bibfnamefont {Y.-P.}\ \bibnamefont
  {Lin}}\ and\ \bibinfo {author} {\bibfnamefont {R.~M.}\ \bibnamefont
  {Nandkishore}},\ }\href {https://doi.org/10.1103/PhysRevB.100.085136}
  {\bibfield  {journal} {\bibinfo  {journal} {Physical Review B}\ }\textbf
  {\bibinfo {volume} {100}},\ \bibinfo {pages} {085136} (\bibinfo {year}
  {2019})},\ \Eprint {https://arxiv.org/abs/1901.00500} {arXiv:1901.00500
  [cond-mat]} \BibitemShut {NoStop}%
\bibitem [{\citenamefont {Classen}\ \emph {et~al.}(2019)\citenamefont
  {Classen}, \citenamefont {Honerkamp},\ and\ \citenamefont
  {Scherer}}]{classenCompetingPhasesInteracting2019}%
  \BibitemOpen
  \bibfield  {author} {\bibinfo {author} {\bibfnamefont {L.}~\bibnamefont
  {Classen}}, \bibinfo {author} {\bibfnamefont {C.}~\bibnamefont {Honerkamp}},\
  and\ \bibinfo {author} {\bibfnamefont {M.~M.}\ \bibnamefont {Scherer}},\
  }\href {https://doi.org/10.1103/PhysRevB.99.195120} {\bibfield  {journal}
  {\bibinfo  {journal} {Physical Review B}\ }\textbf {\bibinfo {volume} {99}},\
  \bibinfo {pages} {195120} (\bibinfo {year} {2019})}\BibitemShut {NoStop}%
\bibitem [{\citenamefont {Braun}\ \emph
  {et~al.}(2025{\natexlab{a}})\citenamefont {Braun}, \citenamefont {Scherer},\
  and\ \citenamefont {Classen}}]{PhysRevB.111.195157}%
  \BibitemOpen
  \bibfield  {author} {\bibinfo {author} {\bibfnamefont {H.}~\bibnamefont
  {Braun}}, \bibinfo {author} {\bibfnamefont {M.~M.}\ \bibnamefont {Scherer}},\
  and\ \bibinfo {author} {\bibfnamefont {L.}~\bibnamefont {Classen}},\ }\href
  {https://doi.org/10.1103/PhysRevB.111.195157} {\bibfield  {journal} {\bibinfo
   {journal} {Phys. Rev. B}\ }\textbf {\bibinfo {volume} {111}},\ \bibinfo
  {pages} {195157} (\bibinfo {year} {2025}{\natexlab{a}})}\BibitemShut
  {NoStop}%
\bibitem [{\citenamefont {Hur}\ and\ \citenamefont {{Maurice
  Rice}}(2009)}]{HUR20091452}%
  \BibitemOpen
  \bibfield  {author} {\bibinfo {author} {\bibfnamefont {K.~L.}\ \bibnamefont
  {Hur}}\ and\ \bibinfo {author} {\bibfnamefont {T.}~\bibnamefont {{Maurice
  Rice}}},\ }\href {https://doi.org/https://doi.org/10.1016/j.aop.2009.02.004}
  {\bibfield  {journal} {\bibinfo  {journal} {Annals of Physics}\ }\textbf
  {\bibinfo {volume} {324}},\ \bibinfo {pages} {1452} (\bibinfo {year}
  {2009})},\ \bibinfo {note} {july 2009 Special Issue}\BibitemShut {NoStop}%
\bibitem [{\citenamefont {Furukawa}\ \emph
  {et~al.}(1998{\natexlab{a}})\citenamefont {Furukawa}, \citenamefont {Rice},\
  and\ \citenamefont {Salmhofer}}]{PhysRevLett.81.3195}%
  \BibitemOpen
  \bibfield  {author} {\bibinfo {author} {\bibfnamefont {N.}~\bibnamefont
  {Furukawa}}, \bibinfo {author} {\bibfnamefont {T.~M.}\ \bibnamefont {Rice}},\
  and\ \bibinfo {author} {\bibfnamefont {M.}~\bibnamefont {Salmhofer}},\ }\href
  {https://doi.org/10.1103/PhysRevLett.81.3195} {\bibfield  {journal} {\bibinfo
   {journal} {Phys. Rev. Lett.}\ }\textbf {\bibinfo {volume} {81}},\ \bibinfo
  {pages} {3195} (\bibinfo {year} {1998}{\natexlab{a}})}\BibitemShut {NoStop}%
\bibitem [{\citenamefont {Nandkishore}\ \emph {et~al.}(2012)\citenamefont
  {Nandkishore}, \citenamefont {Levitov},\ and\ \citenamefont
  {Chubukov}}]{nandkishoreChiralSuperconductivityRepulsive2012}%
  \BibitemOpen
  \bibfield  {author} {\bibinfo {author} {\bibfnamefont {R.}~\bibnamefont
  {Nandkishore}}, \bibinfo {author} {\bibfnamefont {L.~S.}\ \bibnamefont
  {Levitov}},\ and\ \bibinfo {author} {\bibfnamefont {A.~V.}\ \bibnamefont
  {Chubukov}},\ }\href {https://doi.org/10.1038/nphys2208} {\bibfield
  {journal} {\bibinfo  {journal} {Nature Physics}\ }\textbf {\bibinfo {volume}
  {8}},\ \bibinfo {pages} {158} (\bibinfo {year} {2012})}\BibitemShut {NoStop}%
\bibitem [{\citenamefont {Classen}\ \emph {et~al.}(2020)\citenamefont
  {Classen}, \citenamefont {Chubukov}, \citenamefont {Honerkamp},\ and\
  \citenamefont {Scherer}}]{classenCompetingOrdersHigherorder2020}%
  \BibitemOpen
  \bibfield  {author} {\bibinfo {author} {\bibfnamefont {L.}~\bibnamefont
  {Classen}}, \bibinfo {author} {\bibfnamefont {A.~V.}\ \bibnamefont
  {Chubukov}}, \bibinfo {author} {\bibfnamefont {C.}~\bibnamefont
  {Honerkamp}},\ and\ \bibinfo {author} {\bibfnamefont {M.~M.}\ \bibnamefont
  {Scherer}},\ }\href {https://doi.org/10.1103/PhysRevB.102.125141} {\bibfield
  {journal} {\bibinfo  {journal} {Physical Review B}\ }\textbf {\bibinfo
  {volume} {102}},\ \bibinfo {pages} {125141} (\bibinfo {year}
  {2020})}\BibitemShut {NoStop}%
\bibitem [{\citenamefont {Metzner}\ \emph {et~al.}(2012)\citenamefont
  {Metzner}, \citenamefont {Salmhofer}, \citenamefont {Honerkamp},
  \citenamefont {Meden},\ and\ \citenamefont
  {Schoenhammer}}]{metznerFunctionalRenormalizationGroup2012}%
  \BibitemOpen
  \bibfield  {author} {\bibinfo {author} {\bibfnamefont {W.}~\bibnamefont
  {Metzner}}, \bibinfo {author} {\bibfnamefont {M.}~\bibnamefont {Salmhofer}},
  \bibinfo {author} {\bibfnamefont {C.}~\bibnamefont {Honerkamp}}, \bibinfo
  {author} {\bibfnamefont {V.}~\bibnamefont {Meden}},\ and\ \bibinfo {author}
  {\bibfnamefont {K.}~\bibnamefont {Schoenhammer}},\ }\href
  {https://doi.org/10.1103/RevModPhys.84.299} {\bibfield  {journal} {\bibinfo
  {journal} {Reviews of Modern Physics}\ }\textbf {\bibinfo {volume} {84}},\
  \bibinfo {pages} {299} (\bibinfo {year} {2012})},\ \Eprint
  {https://arxiv.org/abs/1105.5289} {arXiv:1105.5289 [cond-mat]} \BibitemShut
  {NoStop}%
\bibitem [{\citenamefont {Platt}\ \emph {et~al.}(2013)\citenamefont {Platt},
  \citenamefont {Hanke},\ and\ \citenamefont
  {Thomale}}]{plattFunctionalRenormalizationGroup2013}%
  \BibitemOpen
  \bibfield  {author} {\bibinfo {author} {\bibfnamefont {C.}~\bibnamefont
  {Platt}}, \bibinfo {author} {\bibfnamefont {W.}~\bibnamefont {Hanke}},\ and\
  \bibinfo {author} {\bibfnamefont {R.}~\bibnamefont {Thomale}},\ }\href
  {https://doi.org/10.1080/00018732.2013.862020} {\bibfield  {journal}
  {\bibinfo  {journal} {Advances in Physics}\ }\textbf {\bibinfo {volume}
  {62}},\ \bibinfo {pages} {453} (\bibinfo {year} {2013})}\BibitemShut
  {NoStop}%
\bibitem [{\citenamefont {Dupuis}\ \emph {et~al.}(2021)\citenamefont {Dupuis},
  \citenamefont {Canet}, \citenamefont {Eichhorn}, \citenamefont {Metzner},
  \citenamefont {Pawlowski}, \citenamefont {Tissier},\ and\ \citenamefont
  {Wschebor}}]{dupuisNonperturbativeFunctionalRenormalization2021}%
  \BibitemOpen
  \bibfield  {author} {\bibinfo {author} {\bibfnamefont {N.}~\bibnamefont
  {Dupuis}}, \bibinfo {author} {\bibfnamefont {L.}~\bibnamefont {Canet}},
  \bibinfo {author} {\bibfnamefont {A.}~\bibnamefont {Eichhorn}}, \bibinfo
  {author} {\bibfnamefont {W.}~\bibnamefont {Metzner}}, \bibinfo {author}
  {\bibfnamefont {J.~M.}\ \bibnamefont {Pawlowski}}, \bibinfo {author}
  {\bibfnamefont {M.}~\bibnamefont {Tissier}},\ and\ \bibinfo {author}
  {\bibfnamefont {N.}~\bibnamefont {Wschebor}},\ }\href
  {https://doi.org/10.1016/j.physrep.2021.01.001} {\bibfield  {journal}
  {\bibinfo  {journal} {Physics Reports}\ }\bibinfo {series} {The
  Nonperturbative Functional Renormalization Group and Its Applications},\
  \textbf {\bibinfo {volume} {910}},\ \bibinfo {pages} {1} (\bibinfo {year}
  {2021})}\BibitemShut {NoStop}%
\bibitem [{\citenamefont {Honerkamp}\ \emph {et~al.}(2022)\citenamefont
  {Honerkamp}, \citenamefont {Kennes}, \citenamefont {Meden}, \citenamefont
  {Scherer},\ and\ \citenamefont {Thomale}}]{Honerkamp2022}%
  \BibitemOpen
  \bibfield  {author} {\bibinfo {author} {\bibfnamefont {C.}~\bibnamefont
  {Honerkamp}}, \bibinfo {author} {\bibfnamefont {D.~M.}\ \bibnamefont
  {Kennes}}, \bibinfo {author} {\bibfnamefont {V.}~\bibnamefont {Meden}},
  \bibinfo {author} {\bibfnamefont {M.~M.}\ \bibnamefont {Scherer}},\ and\
  \bibinfo {author} {\bibfnamefont {R.}~\bibnamefont {Thomale}},\ }\href
  {https://doi.org/10.1140/epjb/s10051-022-00463-1} {\bibfield  {journal}
  {\bibinfo  {journal} {The European Physical Journal B}\ }\textbf {\bibinfo
  {volume} {95}},\ \bibinfo {pages} {205} (\bibinfo {year} {2022})}\BibitemShut
  {NoStop}%
\bibitem [{\citenamefont {Halboth}\ and\ \citenamefont
  {Metzner}(2000)}]{halbothRenormalizationgroupAnalysisTwodimensional2000}%
  \BibitemOpen
  \bibfield  {author} {\bibinfo {author} {\bibfnamefont {C.~J.}\ \bibnamefont
  {Halboth}}\ and\ \bibinfo {author} {\bibfnamefont {W.}~\bibnamefont
  {Metzner}},\ }\href {https://doi.org/10.1103/PhysRevB.61.7364} {\bibfield
  {journal} {\bibinfo  {journal} {Physical Review B}\ }\textbf {\bibinfo
  {volume} {61}},\ \bibinfo {pages} {7364} (\bibinfo {year}
  {2000})}\BibitemShut {NoStop}%
\bibitem [{\citenamefont {Furukawa}\ \emph {et~al.}(2000)\citenamefont
  {Furukawa}, \citenamefont {Honerkamp}, \citenamefont {Salmhofer},\ and\
  \citenamefont {Rice}}]{furukawaRenormalizationGroupStudy2000}%
  \BibitemOpen
  \bibfield  {author} {\bibinfo {author} {\bibfnamefont {N.}~\bibnamefont
  {Furukawa}}, \bibinfo {author} {\bibfnamefont {C.}~\bibnamefont {Honerkamp}},
  \bibinfo {author} {\bibfnamefont {M.}~\bibnamefont {Salmhofer}},\ and\
  \bibinfo {author} {\bibfnamefont {T.}~\bibnamefont {Rice}},\ }\href
  {https://doi.org/10.1016/S0921-4526(99)02824-0} {\bibfield  {journal}
  {\bibinfo  {journal} {Physica B: Condensed Matter}\ }\textbf {\bibinfo
  {volume} {284--288}},\ \bibinfo {pages} {1571} (\bibinfo {year}
  {2000})}\BibitemShut {NoStop}%
\bibitem [{\citenamefont
  {Honerkamp}(2001)}]{honerkampElectrondopingHoledoping2D2001}%
  \BibitemOpen
  \bibfield  {author} {\bibinfo {author} {\bibfnamefont {C.}~\bibnamefont
  {Honerkamp}},\ }\href {https://doi.org/10.1007/PL00011117} {\bibfield
  {journal} {\bibinfo  {journal} {The European Physical Journal B - Condensed
  Matter and Complex Systems}\ }\textbf {\bibinfo {volume} {21}},\ \bibinfo
  {pages} {81} (\bibinfo {year} {2001})}\BibitemShut {NoStop}%
\bibitem [{\citenamefont {Eckhardt}\ \emph {et~al.}(2020)\citenamefont
  {Eckhardt}, \citenamefont {Honerkamp}, \citenamefont {Held},\ and\
  \citenamefont {Kauch}}]{eckhardtTruncatedUnityParquet2020}%
  \BibitemOpen
  \bibfield  {author} {\bibinfo {author} {\bibfnamefont {C.~J.}\ \bibnamefont
  {Eckhardt}}, \bibinfo {author} {\bibfnamefont {C.}~\bibnamefont {Honerkamp}},
  \bibinfo {author} {\bibfnamefont {K.}~\bibnamefont {Held}},\ and\ \bibinfo
  {author} {\bibfnamefont {A.}~\bibnamefont {Kauch}},\ }\href
  {https://doi.org/10.1103/PhysRevB.101.155104} {\bibfield  {journal} {\bibinfo
   {journal} {Physical Review B}\ }\textbf {\bibinfo {volume} {101}},\ \bibinfo
  {pages} {155104} (\bibinfo {year} {2020})}\BibitemShut {NoStop}%
\bibitem [{\citenamefont {Gneist}\ \emph
  {et~al.}(2022{\natexlab{a}})\citenamefont {Gneist}, \citenamefont {Classen},\
  and\ \citenamefont {Scherer}}]{gneistCompetingInstabilitiesExtended2022}%
  \BibitemOpen
  \bibfield  {author} {\bibinfo {author} {\bibfnamefont {N.}~\bibnamefont
  {Gneist}}, \bibinfo {author} {\bibfnamefont {L.}~\bibnamefont {Classen}},\
  and\ \bibinfo {author} {\bibfnamefont {M.~M.}\ \bibnamefont {Scherer}},\
  }\href {https://doi.org/10.1103/PhysRevB.106.125141} {\bibfield  {journal}
  {\bibinfo  {journal} {Physical Review B}\ }\textbf {\bibinfo {volume}
  {106}},\ \bibinfo {pages} {125141} (\bibinfo {year} {2022}{\natexlab{a}})},\
  \Eprint {https://arxiv.org/abs/2203.01226} {arXiv:2203.01226 [cond-mat]}
  \BibitemShut {NoStop}%
\bibitem [{\citenamefont {Gneist}(2022)}]{gneistCompetingOrdersTriangular2022}%
  \BibitemOpen
  \bibfield  {author} {\bibinfo {author} {\bibfnamefont {N.}~\bibnamefont
  {Gneist}},\ }\emph {\bibinfo {title} {{Competing Orders in the Triangular
  Lattice Hubbard Model, an Application of the Truncated-Unity Functional
  Renormalization Group}}},\ \href@noop {} {\bibinfo {type}
  {{text.thesis.doctoral}}},\ \bibinfo  {school} {Universit\"at zu K\"oln}
  (\bibinfo {year} {2022})\BibitemShut {NoStop}%
\bibitem [{\citenamefont {Gneist}\ \emph
  {et~al.}(2022{\natexlab{b}})\citenamefont {Gneist}, \citenamefont {Kiese},
  \citenamefont {Henkel}, \citenamefont {Thomale}, \citenamefont {Classen},\
  and\ \citenamefont {Scherer}}]{gneistFunctionalRenormalizationSpinless2022}%
  \BibitemOpen
  \bibfield  {author} {\bibinfo {author} {\bibfnamefont {N.}~\bibnamefont
  {Gneist}}, \bibinfo {author} {\bibfnamefont {D.}~\bibnamefont {Kiese}},
  \bibinfo {author} {\bibfnamefont {R.}~\bibnamefont {Henkel}}, \bibinfo
  {author} {\bibfnamefont {R.}~\bibnamefont {Thomale}}, \bibinfo {author}
  {\bibfnamefont {L.}~\bibnamefont {Classen}},\ and\ \bibinfo {author}
  {\bibfnamefont {M.~M.}\ \bibnamefont {Scherer}},\ }\href
  {https://doi.org/10.1140/epjb/s10051-022-00395-w} {\bibfield  {journal}
  {\bibinfo  {journal} {The European Physical Journal B}\ }\textbf {\bibinfo
  {volume} {95}},\ \bibinfo {pages} {157} (\bibinfo {year}
  {2022}{\natexlab{b}})},\ \Eprint {https://arxiv.org/abs/2205.12547}
  {arXiv:2205.12547 [cond-mat]} \BibitemShut {NoStop}%
\bibitem [{\citenamefont {Hille}\ \emph {et~al.}(2020)\citenamefont {Hille},
  \citenamefont {Kugler}, \citenamefont {Eckhardt}, \citenamefont {He},
  \citenamefont {Kauch}, \citenamefont {Honerkamp}, \citenamefont {Toschi},\
  and\ \citenamefont
  {Andergassen}}]{hilleQuantitativeFunctionalRenormalization2020}%
  \BibitemOpen
  \bibfield  {author} {\bibinfo {author} {\bibfnamefont {C.}~\bibnamefont
  {Hille}}, \bibinfo {author} {\bibfnamefont {F.~B.}\ \bibnamefont {Kugler}},
  \bibinfo {author} {\bibfnamefont {C.~J.}\ \bibnamefont {Eckhardt}}, \bibinfo
  {author} {\bibfnamefont {Y.-Y.}\ \bibnamefont {He}}, \bibinfo {author}
  {\bibfnamefont {A.}~\bibnamefont {Kauch}}, \bibinfo {author} {\bibfnamefont
  {C.}~\bibnamefont {Honerkamp}}, \bibinfo {author} {\bibfnamefont
  {A.}~\bibnamefont {Toschi}},\ and\ \bibinfo {author} {\bibfnamefont
  {S.}~\bibnamefont {Andergassen}},\ }\href
  {https://doi.org/10.1103/PhysRevResearch.2.033372} {\bibfield  {journal}
  {\bibinfo  {journal} {Physical Review Research}\ }\textbf {\bibinfo {volume}
  {2}},\ \bibinfo {pages} {033372} (\bibinfo {year} {2020})}\BibitemShut
  {NoStop}%
\bibitem [{\citenamefont {Kugler}\ and\ \citenamefont {{von
  Delft}}(2018)}]{kuglerMultiloopFunctionalRenormalization2018}%
  \BibitemOpen
  \bibfield  {author} {\bibinfo {author} {\bibfnamefont {F.~B.}\ \bibnamefont
  {Kugler}}\ and\ \bibinfo {author} {\bibfnamefont {J.}~\bibnamefont {{von
  Delft}}},\ }\href {https://doi.org/10.1103/PhysRevB.97.035162} {\bibfield
  {journal} {\bibinfo  {journal} {Physical Review B}\ }\textbf {\bibinfo
  {volume} {97}},\ \bibinfo {pages} {035162} (\bibinfo {year}
  {2018})}\BibitemShut {NoStop}%
\bibitem [{\citenamefont {Lichtenstein}\ \emph {et~al.}(2018)\citenamefont
  {Lichtenstein}, \citenamefont {Andergassen},\ and\ \citenamefont
  {Honerkamp}}]{lichtensteinFunctionalRenormalizationGroup2018}%
  \BibitemOpen
  \bibfield  {author} {\bibinfo {author} {\bibfnamefont {J.}~\bibnamefont
  {Lichtenstein}}, \bibinfo {author} {\bibfnamefont {S.}~\bibnamefont
  {Andergassen}},\ and\ \bibinfo {author} {\bibfnamefont {C.}~\bibnamefont
  {Honerkamp}},\ }\emph {\bibinfo {title} {Functional Renormalization Group
  Studies on Competing Orders in the Square Lattice}},\ \href@noop {} {Ph.D.
  thesis},\ \bibinfo  {school} {Dissertation, RWTH Aachen University, 2018}
  (\bibinfo {year} {2018})\BibitemShut {NoStop}%
\bibitem [{\citenamefont {Lichtenstein}\ \emph {et~al.}(2017)\citenamefont
  {Lichtenstein}, \citenamefont {{S{\'a}nchez de la Pe{\~n}a}}, \citenamefont
  {Rohe}, \citenamefont {Di~Napoli}, \citenamefont {Honerkamp},\ and\
  \citenamefont
  {Maier}}]{lichtensteinHighperformanceFunctionalRenormalization2017}%
  \BibitemOpen
  \bibfield  {author} {\bibinfo {author} {\bibfnamefont {J.}~\bibnamefont
  {Lichtenstein}}, \bibinfo {author} {\bibfnamefont {D.}~\bibnamefont
  {{S{\'a}nchez de la Pe{\~n}a}}}, \bibinfo {author} {\bibfnamefont
  {D.}~\bibnamefont {Rohe}}, \bibinfo {author} {\bibfnamefont {E.}~\bibnamefont
  {Di~Napoli}}, \bibinfo {author} {\bibfnamefont {C.}~\bibnamefont
  {Honerkamp}},\ and\ \bibinfo {author} {\bibfnamefont {S.~A.}\ \bibnamefont
  {Maier}},\ }\href {https://doi.org/10.1016/j.cpc.2016.12.013} {\bibfield
  {journal} {\bibinfo  {journal} {Computer Physics Communications}\ }\textbf
  {\bibinfo {volume} {213}},\ \bibinfo {pages} {100} (\bibinfo {year}
  {2017})}\BibitemShut {NoStop}%
\bibitem [{\citenamefont {O}(2024)}]{oConsistentCombinationTruncatedunity2024}%
  \BibitemOpen
  \bibfield  {author} {\bibinfo {author} {\bibfnamefont {S.-J.}\ \bibnamefont
  {O}},\ }\href {https://doi.org/10.1103/PhysRevB.109.205118} {\bibfield
  {journal} {\bibinfo  {journal} {Physical Review B}\ }\textbf {\bibinfo
  {volume} {109}},\ \bibinfo {pages} {205118} (\bibinfo {year} {2024})},\
  \Eprint {https://arxiv.org/abs/2312.06183} {arXiv:2312.06183 [cond-mat]}
  \BibitemShut {NoStop}%
\bibitem [{\citenamefont {Profe}\ and\ \citenamefont
  {Kennes}(2022)}]{profeTU$$^2$$FRGScalableApproach2022}%
  \BibitemOpen
  \bibfield  {author} {\bibinfo {author} {\bibfnamefont {J.~B.}\ \bibnamefont
  {Profe}}\ and\ \bibinfo {author} {\bibfnamefont {D.~M.}\ \bibnamefont
  {Kennes}},\ }\href {https://doi.org/10.1140/epjb/s10051-022-00316-x}
  {\bibfield  {journal} {\bibinfo  {journal} {The European Physical Journal B}\
  }\textbf {\bibinfo {volume} {95}},\ \bibinfo {pages} {60} (\bibinfo {year}
  {2022})}\BibitemShut {NoStop}%
\bibitem [{\citenamefont {Schober}\ \emph {et~al.}(2018)\citenamefont
  {Schober}, \citenamefont {Ehrlich}, \citenamefont {Reckling},\ and\
  \citenamefont
  {Honerkamp}}]{schoberTruncatedUnityFunctionalRenormalization2018}%
  \BibitemOpen
  \bibfield  {author} {\bibinfo {author} {\bibfnamefont {G.~A.~H.}\
  \bibnamefont {Schober}}, \bibinfo {author} {\bibfnamefont {J.}~\bibnamefont
  {Ehrlich}}, \bibinfo {author} {\bibfnamefont {T.}~\bibnamefont {Reckling}},\
  and\ \bibinfo {author} {\bibfnamefont {C.}~\bibnamefont {Honerkamp}},\ }\href
  {https://doi.org/10.3389/fphy.2018.00032} {\bibfield  {journal} {\bibinfo
  {journal} {Frontiers in Physics}\ }\textbf {\bibinfo {volume} {6}},\ \bibinfo
  {pages} {32} (\bibinfo {year} {2018})}\BibitemShut {NoStop}%
\bibitem [{\citenamefont {Isobe}\ \emph {et~al.}(2018)\citenamefont {Isobe},
  \citenamefont {Yuan},\ and\ \citenamefont
  {Fu}}]{isobeUnconventionalSuperconductivityDensity2018}%
  \BibitemOpen
  \bibfield  {author} {\bibinfo {author} {\bibfnamefont {H.}~\bibnamefont
  {Isobe}}, \bibinfo {author} {\bibfnamefont {N.~F.~Q.}\ \bibnamefont {Yuan}},\
  and\ \bibinfo {author} {\bibfnamefont {L.}~\bibnamefont {Fu}},\ }\href
  {https://doi.org/10.1103/PhysRevX.8.041041} {\bibfield  {journal} {\bibinfo
  {journal} {Physical Review X}\ }\textbf {\bibinfo {volume} {8}},\ \bibinfo
  {pages} {041041} (\bibinfo {year} {2018})}\BibitemShut {NoStop}%
\bibitem [{\citenamefont {Marston}\ and\ \citenamefont
  {Affleck}(1989)}]{marstonLarge$n$LimitHubbardHeisenberg1989}%
  \BibitemOpen
  \bibfield  {author} {\bibinfo {author} {\bibfnamefont {J.~B.}\ \bibnamefont
  {Marston}}\ and\ \bibinfo {author} {\bibfnamefont {I.}~\bibnamefont
  {Affleck}},\ }\href {https://doi.org/10.1103/PhysRevB.39.11538} {\bibfield
  {journal} {\bibinfo  {journal} {Physical Review B}\ }\textbf {\bibinfo
  {volume} {39}},\ \bibinfo {pages} {11538} (\bibinfo {year}
  {1989})}\BibitemShut {NoStop}%
\bibitem [{\citenamefont {Affleck}\ and\ \citenamefont
  {Marston}(1988)}]{affleckLargenLimitHeisenbergHubbard1988}%
  \BibitemOpen
  \bibfield  {author} {\bibinfo {author} {\bibfnamefont {I.}~\bibnamefont
  {Affleck}}\ and\ \bibinfo {author} {\bibfnamefont {J.~B.}\ \bibnamefont
  {Marston}},\ }\href {https://doi.org/10.1103/PhysRevB.37.3774} {\bibfield
  {journal} {\bibinfo  {journal} {Physical Review B}\ }\textbf {\bibinfo
  {volume} {37}},\ \bibinfo {pages} {3774} (\bibinfo {year}
  {1988})}\BibitemShut {NoStop}%
\bibitem [{\citenamefont {Hsu}\ \emph {et~al.}(1991)\citenamefont {Hsu},
  \citenamefont {Marston},\ and\ \citenamefont
  {Affleck}}]{hsuTwoObservableFeatures1991}%
  \BibitemOpen
  \bibfield  {author} {\bibinfo {author} {\bibfnamefont {T.~C.}\ \bibnamefont
  {Hsu}}, \bibinfo {author} {\bibfnamefont {J.~B.}\ \bibnamefont {Marston}},\
  and\ \bibinfo {author} {\bibfnamefont {I.}~\bibnamefont {Affleck}},\ }\href
  {https://doi.org/10.1103/PhysRevB.43.2866} {\bibfield  {journal} {\bibinfo
  {journal} {Physical Review B}\ }\textbf {\bibinfo {volume} {43}},\ \bibinfo
  {pages} {2866} (\bibinfo {year} {1991})}\BibitemShut {NoStop}%
\bibitem [{\citenamefont {Salmhofer}\ and\ \citenamefont
  {Honerkamp}(2001)}]{salmhoferFermionicRenormalizationGroup2001}%
  \BibitemOpen
  \bibfield  {author} {\bibinfo {author} {\bibfnamefont {M.}~\bibnamefont
  {Salmhofer}}\ and\ \bibinfo {author} {\bibfnamefont {C.}~\bibnamefont
  {Honerkamp}},\ }\href {https://doi.org/10.1143/PTP.105.1} {\bibfield
  {journal} {\bibinfo  {journal} {Progress of Theoretical Physics}\ }\textbf
  {\bibinfo {volume} {105}},\ \bibinfo {pages} {1} (\bibinfo {year}
  {2001})}\BibitemShut {NoStop}%
\bibitem [{\citenamefont {Honerkamp}\ \emph {et~al.}(2001)\citenamefont
  {Honerkamp}, \citenamefont {Salmhofer}, \citenamefont {Furukawa},\ and\
  \citenamefont {Rice}}]{honerkampBreakdownLandauFermiLiquid2001}%
  \BibitemOpen
  \bibfield  {author} {\bibinfo {author} {\bibfnamefont {C.}~\bibnamefont
  {Honerkamp}}, \bibinfo {author} {\bibfnamefont {M.}~\bibnamefont
  {Salmhofer}}, \bibinfo {author} {\bibfnamefont {N.}~\bibnamefont
  {Furukawa}},\ and\ \bibinfo {author} {\bibfnamefont {T.~M.}\ \bibnamefont
  {Rice}},\ }\href {https://doi.org/10.1103/PhysRevB.63.035109} {\bibfield
  {journal} {\bibinfo  {journal} {Physical Review B}\ }\textbf {\bibinfo
  {volume} {63}},\ \bibinfo {pages} {035109} (\bibinfo {year}
  {2001})}\BibitemShut {NoStop}%
\bibitem [{\citenamefont
  {Wetterich}(1993)}]{wetterichExactEvolutionEquation1993}%
  \BibitemOpen
  \bibfield  {author} {\bibinfo {author} {\bibfnamefont {C.}~\bibnamefont
  {Wetterich}},\ }\href {https://doi.org/10.1016/0370-2693(93)90726-X}
  {\bibfield  {journal} {\bibinfo  {journal} {Physics Letters B}\ }\textbf
  {\bibinfo {volume} {301}},\ \bibinfo {pages} {90} (\bibinfo {year} {1993})},\
  \Eprint {https://arxiv.org/abs/1710.05815} {arXiv:1710.05815 [hep-th]}
  \BibitemShut {NoStop}%
\bibitem [{\citenamefont {Honerkamp}\ and\ \citenamefont
  {Salmhofer}(2001)}]{PhysRevB.64.184516}%
  \BibitemOpen
  \bibfield  {author} {\bibinfo {author} {\bibfnamefont {C.}~\bibnamefont
  {Honerkamp}}\ and\ \bibinfo {author} {\bibfnamefont {M.}~\bibnamefont
  {Salmhofer}},\ }\href {https://doi.org/10.1103/PhysRevB.64.184516} {\bibfield
   {journal} {\bibinfo  {journal} {Phys. Rev. B}\ }\textbf {\bibinfo {volume}
  {64}},\ \bibinfo {pages} {184516} (\bibinfo {year} {2001})}\BibitemShut
  {NoStop}%
\bibitem [{\citenamefont {Honerkamp}\ \emph {et~al.}(2004)\citenamefont
  {Honerkamp}, \citenamefont {Rohe}, \citenamefont {Andergassen},\ and\
  \citenamefont {Enss}}]{honerkampInteractionFlowMethod2004}%
  \BibitemOpen
  \bibfield  {author} {\bibinfo {author} {\bibfnamefont {C.}~\bibnamefont
  {Honerkamp}}, \bibinfo {author} {\bibfnamefont {D.}~\bibnamefont {Rohe}},
  \bibinfo {author} {\bibfnamefont {S.}~\bibnamefont {Andergassen}},\ and\
  \bibinfo {author} {\bibfnamefont {T.}~\bibnamefont {Enss}},\ }\href
  {https://doi.org/10.1103/PhysRevB.70.235115} {\bibfield  {journal} {\bibinfo
  {journal} {Physical Review B}\ }\textbf {\bibinfo {volume} {70}},\ \bibinfo
  {pages} {235115} (\bibinfo {year} {2004})},\ \Eprint
  {https://arxiv.org/abs/cond-mat/0403633} {arXiv:cond-mat/0403633}
  \BibitemShut {NoStop}%
\bibitem [{\citenamefont {Husemann}\ and\ \citenamefont
  {Salmhofer}(2009)}]{husemannEfficientParametrizationVertex2009}%
  \BibitemOpen
  \bibfield  {author} {\bibinfo {author} {\bibfnamefont {C.}~\bibnamefont
  {Husemann}}\ and\ \bibinfo {author} {\bibfnamefont {M.}~\bibnamefont
  {Salmhofer}},\ }\href {https://doi.org/10.1103/PhysRevB.79.195125} {\bibfield
   {journal} {\bibinfo  {journal} {Physical Review B}\ }\textbf {\bibinfo
  {volume} {79}},\ \bibinfo {pages} {195125} (\bibinfo {year}
  {2009})}\BibitemShut {NoStop}%
\bibitem [{\citenamefont {Rao}\ \emph {et~al.}(2025)\citenamefont {Rao},
  \citenamefont {Knolle},\ and\ \citenamefont
  {Classen}}]{raoVanHoveSingularities2025}%
  \BibitemOpen
  \bibfield  {author} {\bibinfo {author} {\bibfnamefont {P.}~\bibnamefont
  {Rao}}, \bibinfo {author} {\bibfnamefont {J.}~\bibnamefont {Knolle}},\ and\
  \bibinfo {author} {\bibfnamefont {L.}~\bibnamefont {Classen}},\ }\href
  {https://doi.org/10.1103/zfk4-rxh1} {\bibfield  {journal} {\bibinfo
  {journal} {Physical Review B}\ }\textbf {\bibinfo {volume} {112}},\ \bibinfo
  {pages} {235140} (\bibinfo {year} {2025})}\BibitemShut {NoStop}%
\bibitem [{\citenamefont {Christos}\ \emph {et~al.}(2023)\citenamefont
  {Christos}, \citenamefont {Luo}, \citenamefont {Shackleton}, \citenamefont
  {Zhang}, \citenamefont {Scheurer},\ and\ \citenamefont
  {Sachdev}}]{christosModelDwaveSuperconductivity2023}%
  \BibitemOpen
  \bibfield  {author} {\bibinfo {author} {\bibfnamefont {M.}~\bibnamefont
  {Christos}}, \bibinfo {author} {\bibfnamefont {Z.-X.}\ \bibnamefont {Luo}},
  \bibinfo {author} {\bibfnamefont {H.}~\bibnamefont {Shackleton}}, \bibinfo
  {author} {\bibfnamefont {Y.-H.}\ \bibnamefont {Zhang}}, \bibinfo {author}
  {\bibfnamefont {M.~S.}\ \bibnamefont {Scheurer}},\ and\ \bibinfo {author}
  {\bibfnamefont {S.}~\bibnamefont {Sachdev}},\ }\href
  {https://doi.org/10.1073/pnas.2302701120} {\bibfield  {journal} {\bibinfo
  {journal} {Proceedings of the National Academy of Sciences}\ }\textbf
  {\bibinfo {volume} {120}},\ \bibinfo {pages} {e2302701120} (\bibinfo {year}
  {2023})}\BibitemShut {NoStop}%
\bibitem [{\citenamefont {Ghosh}\ and\ \citenamefont
  {Singh}(2002)}]{ghoshInterplayStaggeredFlux2002}%
  \BibitemOpen
  \bibfield  {author} {\bibinfo {author} {\bibfnamefont {H.}~\bibnamefont
  {Ghosh}}\ and\ \bibinfo {author} {\bibfnamefont {A.}~\bibnamefont {Singh}},\
  }\href {https://doi.org/10.1103/PhysRevB.66.064530} {\bibfield  {journal}
  {\bibinfo  {journal} {Physical Review B}\ }\textbf {\bibinfo {volume} {66}},\
  \bibinfo {pages} {064530} (\bibinfo {year} {2002})}\BibitemShut {NoStop}%
\bibitem [{\citenamefont {Braun}\ \emph
  {et~al.}(2025{\natexlab{b}})\citenamefont {Braun}, \citenamefont {Scherer},\
  and\ \citenamefont
  {Classen}}]{braunKohnLuttingerlikeMechanismUnconventional2025}%
  \BibitemOpen
  \bibfield  {author} {\bibinfo {author} {\bibfnamefont {H.}~\bibnamefont
  {Braun}}, \bibinfo {author} {\bibfnamefont {M.~M.}\ \bibnamefont {Scherer}},\
  and\ \bibinfo {author} {\bibfnamefont {L.}~\bibnamefont {Classen}},\ }\href
  {https://doi.org/10.1103/PhysRevB.111.195157} {\bibfield  {journal} {\bibinfo
   {journal} {Physical Review B}\ }\textbf {\bibinfo {volume} {111}},\ \bibinfo
  {pages} {195157} (\bibinfo {year} {2025}{\natexlab{b}})}\BibitemShut
  {NoStop}%
\bibitem [{\citenamefont
  {Schulz}(1987)}]{schulzSuperconductivityAntiferromagnetismTwoDimensional1987}%
  \BibitemOpen
  \bibfield  {author} {\bibinfo {author} {\bibfnamefont {H.~J.}\ \bibnamefont
  {Schulz}},\ }\href {https://doi.org/10.1209/0295-5075/4/5/016} {\bibfield
  {journal} {\bibinfo  {journal} {Europhysics Letters (EPL)}\ }\textbf
  {\bibinfo {volume} {4}},\ \bibinfo {pages} {609} (\bibinfo {year}
  {1987})}\BibitemShut {NoStop}%
\bibitem [{\citenamefont {Furukawa}\ \emph
  {et~al.}(1998{\natexlab{b}})\citenamefont {Furukawa}, \citenamefont {Rice},\
  and\ \citenamefont {Salmhofer}}]{furukawaTruncationTwoDimensionalFermi1998}%
  \BibitemOpen
  \bibfield  {author} {\bibinfo {author} {\bibfnamefont {N.}~\bibnamefont
  {Furukawa}}, \bibinfo {author} {\bibfnamefont {T.~M.}\ \bibnamefont {Rice}},\
  and\ \bibinfo {author} {\bibfnamefont {M.}~\bibnamefont {Salmhofer}},\ }\href
  {https://doi.org/10.1103/PhysRevLett.81.3195} {\bibfield  {journal} {\bibinfo
   {journal} {Physical Review Letters}\ }\textbf {\bibinfo {volume} {81}},\
  \bibinfo {pages} {3195} (\bibinfo {year} {1998}{\natexlab{b}})}\BibitemShut
  {NoStop}%
\bibitem [{\citenamefont
  {Dzialoshinskii}(1987)}]{dzialoshinskiiSuperconductingTransitionsDue1987}%
  \BibitemOpen
  \bibfield  {author} {\bibinfo {author} {\bibfnamefont {I.~E.}\ \bibnamefont
  {Dzialoshinskii}},\ }\href@noop {} {\bibfield  {journal} {\bibinfo  {journal}
  {Zhurnal Eksperimentalnoi i Teoreticheskoi Fiziki}\ }\textbf {\bibinfo
  {volume} {93}},\ \bibinfo {pages} {1487} (\bibinfo {year}
  {1987})}\BibitemShut {NoStop}%
\bibitem [{\citenamefont {Kampf}\ and\ \citenamefont
  {Katanin}(2003)}]{kampfCompetingPhasesExtended2003}%
  \BibitemOpen
  \bibfield  {author} {\bibinfo {author} {\bibfnamefont {A.~P.}\ \bibnamefont
  {Kampf}}\ and\ \bibinfo {author} {\bibfnamefont {A.~A.}\ \bibnamefont
  {Katanin}},\ }\href {https://doi.org/10.1103/PhysRevB.67.125104} {\bibfield
  {journal} {\bibinfo  {journal} {Physical Review B}\ }\textbf {\bibinfo
  {volume} {67}},\ \bibinfo {pages} {125104} (\bibinfo {year}
  {2003})}\BibitemShut {NoStop}%
\bibitem [{\citenamefont {Gorshkov}\ \emph {et~al.}(2010)\citenamefont
  {Gorshkov}, \citenamefont {Hermele}, \citenamefont {Gurarie}, \citenamefont
  {Xu}, \citenamefont {Julienne}, \citenamefont {Ye}, \citenamefont {Zoller},
  \citenamefont {Demler}, \citenamefont {Lukin},\ and\ \citenamefont
  {Rey}}]{gorshkovTwoorbitalSUNMagnetism2010}%
  \BibitemOpen
  \bibfield  {author} {\bibinfo {author} {\bibfnamefont {A.~V.}\ \bibnamefont
  {Gorshkov}}, \bibinfo {author} {\bibfnamefont {M.}~\bibnamefont {Hermele}},
  \bibinfo {author} {\bibfnamefont {V.}~\bibnamefont {Gurarie}}, \bibinfo
  {author} {\bibfnamefont {C.}~\bibnamefont {Xu}}, \bibinfo {author}
  {\bibfnamefont {P.~S.}\ \bibnamefont {Julienne}}, \bibinfo {author}
  {\bibfnamefont {J.}~\bibnamefont {Ye}}, \bibinfo {author} {\bibfnamefont
  {P.}~\bibnamefont {Zoller}}, \bibinfo {author} {\bibfnamefont
  {E.}~\bibnamefont {Demler}}, \bibinfo {author} {\bibfnamefont {M.~D.}\
  \bibnamefont {Lukin}},\ and\ \bibinfo {author} {\bibfnamefont {A.~M.}\
  \bibnamefont {Rey}},\ }\href {https://doi.org/10.1038/nphys1535} {\bibfield
  {journal} {\bibinfo  {journal} {Nature Physics}\ }\textbf {\bibinfo {volume}
  {6}},\ \bibinfo {pages} {289} (\bibinfo {year} {2010})}\BibitemShut {NoStop}%
\bibitem [{\citenamefont {Pawlowski}\ \emph {et~al.}(2017)\citenamefont
  {Pawlowski}, \citenamefont {Scherer}, \citenamefont {Schmidt},\ and\
  \citenamefont {Wetzel}}]{Pawlowski:2015mlf}%
  \BibitemOpen
  \bibfield  {author} {\bibinfo {author} {\bibfnamefont {J.~M.}\ \bibnamefont
  {Pawlowski}}, \bibinfo {author} {\bibfnamefont {M.~M.}\ \bibnamefont
  {Scherer}}, \bibinfo {author} {\bibfnamefont {R.}~\bibnamefont {Schmidt}},\
  and\ \bibinfo {author} {\bibfnamefont {S.~J.}\ \bibnamefont {Wetzel}},\
  }\href {https://doi.org/10.1016/j.aop.2017.06.017} {\bibfield  {journal}
  {\bibinfo  {journal} {Annals Phys.}\ }\textbf {\bibinfo {volume} {384}},\
  \bibinfo {pages} {165} (\bibinfo {year} {2017})},\ \Eprint
  {https://arxiv.org/abs/1512.03598} {arXiv:1512.03598 [hep-th]} \BibitemShut
  {NoStop}%
\end{thebibliography}%
\onecolumngrid
\appendix
\renewcommand{\thesubsection}{\Roman{subsection}}

\section{Exact vertex decomposition}\label{app:sec:exact_vertex_decomposition}

Here we show that SU($N $)\,$\times$\,SU($M $) invariance together with fermionic anti-symmetry reduces the two-particle vertex to exactly two scalar functions.

\subsection{Invariant tensors in the fundamental representation}\label{app:sec:exact_vertex_decomposition:invariant_tensors_in_the_fundamental_representation}

The fermion fields $\psi_{\sigma\tau}$ transform under independent $\mathrm{SU}(N)$ and $\mathrm{SU}(M)$ rotations as
\begin{equation}
    \psi_{\sigma\tau} \to V_{\sigma\sigma'} W_{\tau\tau'} \psi_{\sigma'\tau'},
    \quad V\in\mathrm{SU}(N),\, W\in\mathrm{SU}(M).
    \label{app:eq:sun_sum_transformations}
\end{equation}
Invariance of the two-particle vertex $\Gamma^{(4)}_{\sigma_1'\sigma_2'\sigma_1\sigma_2;,\tau_1'\tau_2'\tau_1\tau_2}$ under these rotations restricts its dependence on the internal indices to a small number of independent tensor structures. 
For the $\mathrm{SU}(N)$ indices, the two independent invariant tensors are
\begin{equation}
    D_\sigma = \delta_{\sigma_1'\sigma_1}\delta_{\sigma_2'\sigma_2},
    \qquad
    E_\sigma = \delta_{\sigma_1'\sigma_2}\delta_{\sigma_2'\sigma_1},
    \label{app:eq:d_e_tensors}
\end{equation}
corresponding to direct and exchange contractions, respectively. 
This follows from the fact that an invariant interaction can act independently on the symmetric and antisymmetric two-particle flavor sectors, but cannot distinguish states within either sector. 
Equivalently, the Fierz completeness relation
\begin{equation}
    \sum_a \lambda^a_{ij}\lambda^a_{kl}
    = \delta_{il}\delta_{jk}
    - \frac{1}{N}\delta_{ij}\delta_{kl}
    \label{app:eq:fierz_completeness_relation}
\end{equation}
expresses contractions involving $\mathrm{SU}(N)$ generators in terms of these two tensors. 
The same reasoning applies independently to the $\mathrm{SU}(M)$ indices, yielding $D_\tau$ and $E_\tau$. 
Hence, for $N,M\geq 2$, the most general $\mathrm{SU}(N)\times\mathrm{SU}(M)$-invariant four-point vertex is a linear combination of the four products $D_\sigma D_\tau$, $D_\sigma E_\tau$, $E_\sigma D_\tau$, and $E_\sigma E_\tau$
\begin{align}
    \Gamma^{(4)} &= A\,D_\sigma D_\tau
                  + B\,D_\sigma E_\tau
                  + C\,E_\sigma D_\tau
                  + F\,E_\sigma E_\tau,
    \label{app:eq:general_vertex_decomposition}
\end{align}
where $A$, $B$, $C$, $F$ are a priori independent scalar functions of the four momenta.
No further independent invariant tensor structures exist. 
For $N=1$ or $M=1$, the corresponding direct and exchange tensors coincide, reducing the number of independent structures.

\subsection{Reduction by fermionic anti-symmetry}\label{app:sec:exact_vertex_decomposition:reduction_by_fermionic_anti_symmetry}

The anti-symmetry of the vertex \cref{eq:anti-symmetry} imposes that exchanging the two outgoing (or the two incoming) fermions flips the sign of $\Gamma^{(4)}$.
Exchanging $K_1'\leftrightarrow K_2'$ exchanges $D_\rho\leftrightarrow E_\rho$ in both, spin and flavor, spaces, while the amplitudes are evaluated at permuted momenta.
With the notation $X^{P}(k_1',k_2',k_1,k_2)\equiv X(k_2',k_1',k_1,k_2)$ and $X^{Q}(k_1',k_2',k_1,k_2)\equiv X(k_1',k_2',k_2,k_1)$,
\begin{equation}
    \Gamma^{(4)}(K_2',K_1',K_1,K_2)
    =
    A^{P}E_\sigma E_\tau
    +
    B^{P}E_\sigma D_\tau
    +
    C^{P}D_\sigma E_\tau
    +
    F^{P}D_\sigma D_\tau\,,
\end{equation}
and the condition $\Gamma^{(4)}(K_1',K_2',K_1,K_2)=-\Gamma^{(4)}(K_2',K_1',K_1,K_2)$ requires, tensor by tensor,
\begin{align}
    A=-F^{P},\qquad 
    F=-A^{P},\qquad 
    B=-C^{P},\qquad 
    C=-B^{P}.
\end{align}
The exchange $K_1\leftrightarrow K_2$ acts in the same way with $P\to Q$ and gives $A=-F^{Q}$, $F=-A^{Q}$, $B=-C^{Q}$, $C=-B^{Q}$.
Hence $F$ and $C$ are determined by $A$ and $B$,
\begin{align}
    F(k_1',k_2',k_1,k_2)=-A(k_1',k_2',k_2,k_1),\qquad
    C(k_1',k_2',k_1,k_2)=-B(k_1',k_2',k_2,k_1).
    \label{app:eq:A_B_C_F_relations}
\end{align}
The two exchanges are compatible if $A(k_1',k_2',k_1,k_2)=A(k_2',k_1',k_2,k_1)$, and likewise for $B$, which constrains the momentum dependence of the amplitudes.
Defining $\varphi\equiv -A$ and $\phi\equiv -B$, one arrives at the decomposition~\eqref{eq:vertex_decomposition} with two independent scalar functions using the relation
\begin{align}
    \varphi(k_1',k_2',k_1,k_2) = - \tilde \varphi(k_1',k_2',k_2,k_1)\ ,
    \label{app:eq:varphi_antisymmetry}
\end{align}
and the analogous relation for $\phi$.

\section{One-loop flow equations in the decomposed basis}\label{app:sec:one_loop_flow_equations_in_the_decomposed_basis}

\subsection{Momentum-space flow equations and channel parametrization}
\label{app:sec:one_loop_flow_equations_in_the_decomposed_basis:momentum_space_flow_equations_and_channel_parametrization}
The one-loop contributions of \cref{eq:FRGflow} read
\begin{align}
    \tau^{\mathrm{PP}, \Lambda} = - 
    \frac{1}{2} 
    \sum_{\nu_1',\nu_2',\nu_1^{\phantom{'}},\nu_2^{\phantom{'}}}\int_p
    \frac{d}{d\Lambda}
    &
    \left[
        \mathcal{G}_{\nu_1', \nu_1^{\phantom{'}}}^{\Lambda,0}(i\omega, p + k_1' + k_2')
        \mathcal{G}_{\nu_2', \nu_2^{\phantom{'}}}^{\Lambda,0}(-i\omega, -p)
    \right]\nonumber \\
    & \qquad\times 
    \Gamma^{(4),\Lambda}_{\mu_1', \mu_2', \nu_1', \nu_2'}(k_1', k_2', p + k_1' + k_2')
    \Gamma^{(4),\Lambda}_{\nu_1^{\phantom{'}}, \nu_2^{\phantom{'}}, \mu_1^{\phantom{'}}, \mu_2^{\phantom{'}}}(p + k_1' + k_2', -p, k_1^{\phantom{'}})\,,
    \label{app:eq:tau_pp}
    \\
    \tau^{\mathrm{PHD}, \Lambda} = 
    \sum_{\nu_1',\nu_2',\nu_1^{\phantom{'}},\nu_2^{\phantom{'}}}
    \int_p 
    \frac{d}{d\Lambda}
    &
    \left[
    \mathcal{G}_{\nu_1', \nu_1^{\phantom{'}}}^{\Lambda,0}(i\omega, p + k_1' - k_1^{\phantom{'}})
    \mathcal{G}_{\nu_2', \nu_2^{\phantom{'}}}^{\Lambda,0}(i\omega, p)
    \right]
    \nonumber \\
    & \qquad\times 
    \Gamma^{(4),\Lambda}_{\mu_1', \nu_2', \mu_1^{\phantom{'}}, \nu_1'}(k_1', p , k_1^{\phantom{'}}) 
    \Gamma^{(4),\Lambda}_{\nu_1^{\phantom{'}}, \mu_2', \nu_2^{\phantom{'}}, \mu_2^{\phantom{'}}}(p + k_1' - k_1^{\phantom{'}}, k_2', p)\,,
    \label{app:eq:tau_phd}
    \\
    \tau^{\mathrm{PHC}, \Lambda} = -
    \sum_{\nu_1',\nu_2',\nu_1^{\phantom{'}},\nu_2^{\phantom{'}}}
    \int_p 
    \frac{d}{d\Lambda}
    &
    \left[
    \mathcal{G}_{\nu_1', \nu_1^{\phantom{'}}}^{\Lambda,0}(i\omega, p + k_1' - k_2^{\phantom{'}})
    \mathcal{G}_{\nu_2', \nu_2^{\phantom{'}}}^{\Lambda,0}(i\omega, p)
    \right]\nonumber \\
    & \qquad\times 
    \Gamma^{(4),\Lambda}_{\mu_1', \nu_2', \nu_1', \mu_2^{\phantom{'}}}(k_1', p,  p+ k_1' - k_2^{\phantom{'}})
    \Gamma^{(4),\Lambda}_{\nu_1^{\phantom{'}}, \mu_2', \mu_1^{\phantom{'}}, \nu_2^{\phantom{'}}}(p + k_1' - k_2^{\phantom{'}}, k_2', k_1^{\phantom{'}})
    \, , \label{app:eq:tau_phc}
\end{align}
where $\mu_i$ ($\nu_i$) are the external (internal) multi-indices combining spin and flavor and
$ \mathcal{G}_{\nu', \nu}^{\Lambda,0}(i\omega,k) = R(\Lambda) \mathcal{G}_{\nu}^{0}(i\omega,k)\delta_{\nu,\nu'}$ is the free single-particle propagator multiplied by a scale-dependent regulator $R(\Lambda)$.

The regulator interpolates between an ultraviolet scale $\Lambda_{\mathrm{UV}}$, where fluctuations are suppressed and the effective action reduces to the regularised bare action, and the infrared limit $\Lambda\to0$, where all fluctuations are included; different regulator choices are possible~\cite{metznerFunctionalRenormalizationGroup2012,Pawlowski:2015mlf}, and we use the temperature flow (\cref{app:sec:tufrg_implementation_details}).

To prepare a numerically efficient parametrization of the flow equation in \cref{eq:FRGflow} we relabel the momenta in the different diagrammatic contributions following~\cite{husemannEfficientParametrizationVertex2009}.
We write
\begin{alignat}{3}
     \text{PP:}&\quad q=k_1' + k_2',\quad  &&k = -k_2' ,\quad &&k' = -k_2\,,
    \nonumber \\
    \text{PHD:}&\quad  q=k_1' - k_1,\quad    &&k = k_1,\quad   &&k' = k_2'\,,
    \nonumber \\
    \text{PHC:}&\quad q=k_1' - k_2,\quad  &&k = k_2,\quad   &&k' = k_2'\,.
    \label{app:eq:bosonic_parametrization}
\end{alignat}
Then we decompose the interaction $\Gamma^{(4),\Lambda}$ (and correspondingly the scalar functions $\varphi$ and $\phi$) into the bare interaction contribution $V^{\Lambda,0}$ and the three different channels, \textit{i.e.},
\begin{align}
    \Gamma^{(4),\Lambda} =\, & 
    V^{\Lambda,0}(k_1',k_2',k_1, k_2)
    +
    V^{\rm{PP},\Lambda}(q;k,k')
    +
    V^{\rm{PHD},\Lambda}(q;k,k')
    +
    V^{\rm{PHC},\Lambda}(q;k,k')
\end{align}
where the $q,k,k'$ dependence on the external momenta is now governed by the respective parametrizations \cref{app:eq:bosonic_parametrization} and we dropped the index structure for readability.

We can identify 
\begin{equation}
    \frac{d}{d\Lambda}
    V^{\rm{X},\Lambda}(q;k,k') = 
    \tau^{\mathrm{X}, \Lambda}(q;k,k')\,,
\end{equation}
and reformulate the flow equation~\cref{eq:FRGflow} with relabelled momenta accordingly.

The left and right vertices of the schematic flow equations of the main text are
\begin{align}
    &\varphi_L^{\rm PP} = \varphi(q+k,-k, p + q)\,,\ \varphi_R^{\rm PP} = \varphi(p+q, -p, q+k')\,,
    \nonumber \\
    &\varphi_L^{\rm PHD} = \varphi(q+k, p , k)\,,\qquad \varphi_R^{\rm PHD} = \varphi(p + q, k', p)\,,
    \nonumber \\
    &\varphi_L^{\rm PHC} = \varphi(q+k, p,  p+ q)
    \,,\ \varphi_R^{\rm PHC} = \varphi(p + q, k', q+k')\,,
    \nonumber
\end{align}
and correspondingly for $\phi$.

\subsection{Tensor contractions}\label{app:sec:one_loop_flow_equations_in_the_decomposed_basis:tensor_contractions}

Products of two vertices appearing in the one-loop diagrams generate contractions of $D$ and $E$ tensors with summation over internal indices.
In the PP channel, where the two vertices share an outgoing pair of indices, the relevant identities are
\begin{align}
    D_{\alpha_1'\alpha_2' mn}D_{mn\alpha_1\alpha_2}
    = E_{\alpha_1'\alpha_2' mn}E_{mn\alpha_1\alpha_2}
    &= D_\alpha,
    \label{app:eq:DD_pp}\\
    D_{\alpha_1'\alpha_2' mn}E_{mn\alpha_1\alpha_2}
    = E_{\alpha_1'\alpha_2' mn}D_{mn\alpha_1\alpha_2}
    &= E_\alpha,
    \label{app:eq:DE_pp}
\end{align}
where summation over $m,n$ is implied.
In the PH channels the index topology differs:
\begin{align}
    D_{\alpha_1' mn \alpha_2}D_{n\alpha_2'\alpha_1 m} 
    &= N_\alpha D_\alpha,
    \label{app:eq:DD_ph}\\
    D_{\alpha_1' mn \alpha_2}E_{m\alpha_2'\alpha_1 m}
    &= 
    E_{\alpha_1' mn \alpha_2}D_{n\alpha_2'\alpha_1 m}
    = D_\alpha,
    \label{app:eq:DE_ph}\\
    E_{\alpha_1' mn \alpha_2}E_{n\alpha_2'\alpha_1 m} 
    &= E_\alpha,
    \label{app:eq:EE_ph}
\end{align}
where $N_\alpha\in\{N ,M \}$ is the dimension of the respective SU group.
The factor $N_\alpha$ in Eq.~\eqref{app:eq:DD_ph} is the trace over the internal flavor index of the loop, and is the origin of the factors of $N $ and $M $ in the $\beta$-functions \cite{metznerFunctionalRenormalizationGroup2012}.

\section{Complete derivation of the beta-functions}\label{app:sec:complete_derivation_of_the_beta_functions}

\subsection{Effective Lagrangian at the Van Hove patches}\label{app:sec:complete_derivation_of_the_beta_functions:effective_lagrangian_at_the_van_hove_patches}

The low-energy effective Lagrangian in patch space is 
\begin{align}
    \mathcal{L} &= \sum_{\alpha=1}^{N_p}
    \psi_{\sigma,\tau}^\dagger(P_\alpha)
    \bigl(\partial_\tau + \varepsilon_{\mathbf{P}_\alpha}\bigr)
    \psi_{\sigma,\tau}^{\phantom\dagger}(P_\alpha)
    \nonumber\\
    &- g_1 \sum_{\alpha\neq\beta}
      \psi_{\sigma,\tau}^\dagger(P_\alpha)
      \psi_{\sigma',\tau'}^\dagger(P_\beta)
      \psi_{\sigma',\tau'}^{\phantom\dagger}(P_\alpha)
      \psi_{\sigma,\tau}^{\phantom\dagger}(P_\beta)
    \nonumber\\
    &- g_2 \sum_{\alpha\neq\beta}
      \psi_{\sigma,\tau}^\dagger(P_\alpha)
      \psi_{\sigma',\tau'}^\dagger(P_\beta)
      \psi_{\sigma',\tau'}^{\phantom\dagger}(P_\beta)
      \psi_{\sigma,\tau}^{\phantom\dagger}(P_\alpha)
    \nonumber\\
    &- g_3 \sum_{\alpha\neq\beta}
      \psi_{\sigma,\tau}^\dagger(P_\alpha)
      \psi_{\sigma',\tau'}^\dagger(P_\alpha)
      \psi_{\sigma',\tau'}^{\phantom\dagger}(P_\beta)
      \psi_{\sigma,\tau}^{\phantom\dagger}(P_\beta)
    \nonumber\\
    &- g_4 \sum_{\alpha}
      \psi_{\sigma,\tau}^\dagger(P_\alpha)
      \psi_{\sigma',\tau'}^\dagger(P_\alpha)
      \psi_{\sigma',\tau'}^{\phantom\dagger}(P_\alpha)
      \psi_{\sigma,\tau}^{\phantom\dagger}(P_\alpha)
    \nonumber\\
    &- h_1 \sum_{\alpha\neq\beta}
      \psi_{\sigma,\tau}^\dagger(P_\alpha)
      \psi_{\sigma',\tau'}^\dagger(P_\beta)
      \psi_{\sigma',\tau}^{\phantom\dagger}(P_\alpha)
      \psi_{\sigma,\tau'}^{\phantom\dagger}(P_\beta)
    \nonumber\\
    &- h_2 \sum_{\alpha\neq\beta}
      \psi_{\sigma,\tau}^\dagger(P_\alpha)
      \psi_{\sigma',\tau'}^\dagger(P_\beta)
      \psi_{\sigma',\tau}^{\phantom\dagger}(P_\beta)
      \psi_{\sigma,\tau'}^{\phantom\dagger}(P_\alpha)
    \nonumber\\
    &- h_3 \sum_{\alpha\neq\beta}
      \psi_{\sigma,\tau}^\dagger(P_\alpha)
      \psi_{\sigma',\tau'}^\dagger(P_\alpha)
      \psi_{\sigma',\tau}^{\phantom\dagger}(P_\beta)
      \psi_{\sigma,\tau'}^{\phantom\dagger}(P_\beta)
    \nonumber\\
    &- h_4 \sum_{\alpha}
      \psi_{\sigma,\tau}^\dagger(P_\alpha)
      \psi_{\sigma',\tau'}^\dagger(P_\alpha)
      \psi_{\sigma',\tau}^{\phantom\dagger}(P_\alpha)
      \psi_{\sigma,\tau'}^{\phantom\dagger}(P_\alpha)
    \label{app:eq:Lagrangian}
\end{align}
where $\alpha,\beta$ are patch indices and $\sigma,\sigma'$, $\tau,\tau'$ are implicitly summed over all values; no restriction is needed, since the terms in which the two fermion operators of one patch carry identical flavor indices vanish by Fermi statistics.
$\varepsilon_{\mathbf{P}_\alpha}$ is the energy dispersion expanded around the patch $\mathbf P_\alpha$.
It has saddle point-like behavior $\kappa_x k_x^2 - \kappa_y k_y^2 + \mathcal O( k^4)$.

\subsection{Derivation of the beta-functions}\label{app:sec:complete_derivation_of_the_beta_functions:derivation_of_the_beta_functions}

As an example, we derive the terms arising from the $\partial_\Lambda\varphi^{\mathrm{PP}}$ equation for intra-patch and inter-patch pair scattering; the remaining terms follow analogously.
The fRG equation reads in the pairing momentum convention (see \cref{eq:pp_V} expressed via bosonic parametrization \cref{app:eq:bosonic_parametrization})
\begin{align}
    \partial_\Lambda&\varphi^{\mathrm{PP}}(q-k, k, q-k',k') 
    =
    \nonumber \\
    &\frac{d}{d\Lambda}
    \int_p
    \left[
        \mathcal{G}^{\Lambda, 0}(i\omega, p+q)
        \mathcal{G}^{\Lambda, 0}(-i\omega, -p)
    \right]
    \left[
        \varphi(q-p,p,q-k', k')
        \varphi(q-k, k, q-p,p)
        +
        (\varphi \leftrightarrow \phi)
    \right]
\end{align}
Now we reduce the external momenta $k,k',p$ to patches $P_\alpha, P_\beta, P_\gamma$ and make use of periodicity $P_\alpha=-P_\alpha$ up to a reciprocal lattice vector.
The particle-particle bubble diverges as $\log^2$ at $q=\Gamma$, which gives the leading contribution to the flow equation; we therefore drop combinations that involve $\Pi_-(Q)$ with $Q\neq \Gamma$.
The remaining terms are then
\begin{align}
    \partial_\Lambda&\varphi^{\mathrm{PP}}(P_\alpha, P_\alpha, P_\beta, P_\beta) 
    =\frac{d}{d\Lambda}
    \Pi_-(\Gamma)
    \sum_\gamma
    \left[
        \varphi(P_\alpha, P_\alpha, P_\gamma, P_\gamma)
        \varphi(P_\gamma,P_\gamma,P_\beta, P_\beta)
        +
        \phi(P_\alpha, P_\alpha, P_\gamma, P_\gamma)
        \phi(P_\gamma,P_\gamma,P_\beta, P_\beta)
    \right]
\end{align}
The definition of couplings \cref{eq:g_couplings,eq:h_couplings} give us
\begin{align}
    \varphi(P_\alpha, P_\alpha, P_\beta, P_\beta)
    = 
    \begin{cases} 
        g_4 & \mbox{if } P_\alpha = P_\beta
        \\ 
        g_3 & \mbox{if } P_\alpha \neq P_\beta 
    \end{cases}
    \\
    \phi(P_\alpha, P_\alpha, P_\beta, P_\beta)
    = 
    \begin{cases} 
        h_4 & \mbox{if } P_\alpha = P_\beta
        \\ 
        h_3 & \mbox{if } P_\alpha \neq P_\beta 
    \end{cases}
\end{align}
and we have to weight the sum over $\gamma$ with $N_p-1$ or $N_p-2$ depending on the number of options for $\alpha\neq \gamma$ or $\beta\neq\gamma$.
We also replace the $\Pi_-(\Gamma)$ by the RG-time $y$.
In total we get the terms 
\begin{align}
    \partial_\Lambda&\varphi^{\Lambda, \mathrm{pp}}(\alpha, \alpha, \beta, \beta)
    =
    \nonumber \\
    &
    -\left(\frac{dy}{d\Lambda}\right)
    \left[
        (
            g_4^2 
            + 
            h_4^2 
            + 
            (N_p-1)(g_3^2+h_3^2)
        )\delta_{\alpha,\beta}
    +
        (
            2 (g_3g_4 + h_3h_4)
            + 
            (N_p-2)(g_3^2 + h_3^2)
            )(1-\delta_{\alpha,\beta})
    \right]
\end{align}
which will then give contributions depending on $\alpha\neq\beta$ or $\alpha=\beta$ to 
\begin{align}
    \left.
    \frac{d g_3}{dy}
    \right|_{\mathrm{pp}} 
    &=  
    -2 (g_3g_4 + h_3h_4)
    -(N_p-2)(g_3^2+h_3^2)
    \nonumber \\
    \left. 
    \frac{d g_4}{dy}
    \right|_{\mathrm{pp}} 
    &= 
    -(g_4^2 + h_4^2 
    + (N_p-1)(g_3^2+h_3^2))\,,
\end{align}
where we moved from a scale derivative with respect to  $\Lambda$ to $y=\Pi_{-}(\Gamma)$. 
This procedure is repeated for $\partial_\Lambda \varphi^{\mathrm{PHD}}(\alpha,\alpha,\beta,\beta)$ and $\partial_\Lambda \varphi^{\mathrm{PHC}}(\alpha,\alpha,\beta,\beta)$. 
In the particle-hole contributions, a factor of $d(y)$ appears because $d/d\Lambda\, \Pi_{+}(Q)=d(y)(dy/d\Lambda)$.
Summing up the right hand sides gives the flow equations for $g_3$ and $g_4$ in \cref{eq:betafunctions}. 
The other flow equations are obtained analogously considering the remaining patch combinations  $\partial_\lambda\varphi(\alpha,\beta,\beta,\alpha)$ and $\partial_\lambda\varphi(\alpha,\beta,\alpha,\beta)$ for $\alpha\neq\beta$, as well as $\partial_\Lambda \phi^X$ for all patch combinations and $X\in$\{PP;\, PHC;\, PHD\}.

\section{Invariant manifold: SU($NM$)-symmetric limit}\label{app:sec:invariant_manifold_sun_symmetric_limit}

Setting $h_i=0$ in Eqs.~\eqref{eq:betafunctions}, every $\beta$-function for $h_i$ is at least linear in $\{h_j\}$: $dh_i/dy|_{h_j=0} = 0$ for all $i$.
Therefore, $\{h_i=0\}$ is a fixed set under the flow, confirming that the SU($NM$)-symmetric manifold is closed at one loop.
On this manifold, the flow of $g_i$ reduces to the $\beta$-functions of the SU($NM$) model \cite{linChiralTwistHigh$T_c$2019}
\begin{align}
    \frac{dg_1}{dy} &= d(y) \Big[
    -NM  (g_1^2 +g_3^2)
    +2 (g_1 g_2 + g_3^2)
    \Big]\nonumber \\
    \frac{d g_2}{dy} &= d(y) \Big[ g_2^2 +g_3^2 \Big]\nonumber \\
    \frac{d g_3}{dy} &= -2g_3g_4  - (N_p-2)g_3^2 + d(y)\Big[
        -2NM  g_1 g_3
        +2 (g_1 g_3  +2 g_2 g_3 )
    \Big]\nonumber\\
    \frac{d g_4}{dy} &= -g_4^2  - (N_p-1)g_3^2 .
    \label{eq:SUN_betafunctions}
\end{align}

The manifold is invariant to all orders as long as the SU($NM$)-symmetric initial condition is preserved.

\section{Parquet RG: fixed trajectories and numerical determination}\label{app:sec:parquet_rg_fixed_trajectories_and_numerical_determination}
This appendix contains the numerical procedure behind the PRG phase diagrams.

\paragraph*{Scale invariance and fixed trajectories.}
For $d\equiv d_0$ the right-hand side of \cref{eq:betafunctions} is a homogeneous quadratic form in the couplings, $\boldsymbol\beta(\lambda\mathbf g)=\lambda^2\boldsymbol\beta(\mathbf g)$, where $\mathbf g=(g_1,\dots,g_4,h_1,\dots,h_4)$.
Hence, under $\mathbf g(y)\mapsto\lambda\,\mathbf g(\lambda y)$ or a rescaling of the bare couplings $(\tilde U,\tilde{V}_{\rm H})\to\lambda(\tilde U,\tilde{V}_{\rm H})$, only the point of divergence is rescaled $y_c\to y_c/\lambda$, while the asymptotic coupling ratios, and thereby the leading instability, depend on the ratio $\tilde{V}_{\rm H}/\tilde U$ only.
Close to the divergence, the flow approaches a scale-invariant fixed trajectory,
\begin{equation}
    \mathbf g(y)\to\frac{\mathbf G}{y_c-y}\,,
    \label{eq:fixedtraj_ansatz_app}
\end{equation}
which, inserted into $d\mathbf g/dy=\boldsymbol\beta(\mathbf g)$, yields the algebraic condition
\begin{equation}
    \boldsymbol\beta(\mathbf G)=\mathbf G\,.
    \label{eq:fixedtraj}
\end{equation}
Fixing a reference coupling $g_{\rm ref}$ and defining the ratios $r_i=g_i/g_{\rm ref}$ ($r_{\rm ref}=1$), \cref{eq:fixedtraj} is equivalent to the $7$ (or $3$ for $\tilde\VH=0$) equations $\beta_i(\mathbf r)=r_i\,\beta_{\rm ref}(\mathbf r)$, $i\neq{\rm ref}$, with the amplitudes $\mathbf G=\mathbf r/\beta_{\rm ref}(\mathbf r)$. 
Here, we used that close to $y_c$ where Eq.~\eqref{eq:fixedtraj_ansatz_app} holds, the ratios are given by $r_i = g_i/g_{ref} = G_i/G_{ref}$. Combined with Eq.~\eqref{eq:fixedtraj}, we obtain $r_i G_{ref}
    = G_i
    = \beta_i( \mathbf G) 
    = \beta_i(G_{\mathrm{ref}} \mathbf r)
    = G_{\mathrm{ref}}^2 \beta_i(\mathbf r)$
from which follows $G_{ref} \beta_i(\mathbf r) = r_i$ and specifically $G_{ref}\beta_{\mathrm{ref}}(\mathbf{r}) = 1$ since $r_{\mathrm{ref}} = 1$. 
This gives then $r_i = G_i \beta_\mathrm{ref}(\mathbf{r})$, the amplitude equation.
The set of solutions depends only on $(N,M,N_p)$ and on the choice of reference, but not on the bare couplings, which merely select the solution to which the flow is attracted.

\paragraph*{Numerical determination of the fixed trajectory.}
Extracting $\mathbf G$ from the raw flow in $y$ is limited by the divergence of the couplings (finite-precision cancellations and slow convergence of the ratios).
We therefore proceed in three steps.
(i)~We integrate \cref{eq:betafunctions} with the initial conditions \cref{eq:initial_conditions} (Verner's 9th-order Runge--Kutta scheme, relative and absolute tolerances $10^{-13}$ and $10^{-15}$) until $\max_i|g_i|=10^{6}$ is triggered.
The coupling of largest magnitude defines $g_{\rm ref}$, and the critical scale is estimated from the inverse of \cref{eq:fixedtraj_ansatz} $y_c\simeq y+[g_{\rm ref}\beta_{\rm ref}(\mathbf r)]^{-1}$, averaged over the last $5\%$ of the integration steps.
(ii)~Using the homogeneity, $dg_{\rm ref}/dy=g_{\rm ref}^2\beta_{\rm ref}(\mathbf r)$, we change the flow parameter to $s=\ln|g_{\rm ref}|$, which turns \cref{eq:betafunctions} into the autonomous and bounded flow of the ratios,
\begin{equation}
    \frac{dr_i}{ds}=\frac{\beta_i(\mathbf r)}{\beta_{\rm ref}(\mathbf r)}-r_i\,,\qquad i\neq{\rm ref}\,.
    \label{eq:ratioflow}
\end{equation}
Its fixed points $\mathbf r^\ast$ are precisely the solutions of \cref{eq:fixedtraj}.
Since $\mathbf r$ stays $\mathcal O(1)$, \cref{eq:ratioflow} can be integrated to $s_{\max}\gg\ln 10^{6}$ without loss of precision.
If a component $|r_j|>50$ develops during this integration, $g_j$ rather than $g_{\rm ref}$ dominates the divergence; we then switch the reference to $g_j$ and restart.
Convergence is certified by the residual $\max_{i}|\beta_i(\mathbf r^\ast)/\beta_{\rm ref}(\mathbf r^\ast)-r^\ast_i|$, which reaches machine precision, and the amplitudes follow as $\mathbf G^\ast=\mathbf r^\ast/\beta_{\rm ref}(\mathbf r^\ast)$.
(iii)~Linearizing around the fixed trajectory, $\mathbf g=\mathbf G^\ast/(y_c-y)+\boldsymbol\delta$, gives $\boldsymbol\delta\propto(y_c-y)^{-\mu}$ for each eigenvalue $\mu$ of the Jacobian $\partial\boldsymbol\beta/\partial\mathbf g|_{\mathbf G^\ast}$.
For a fixed trajectory $\mathbf G^\ast$ there is an eigenvalue $\mu=2$, which merely reflects the freedom to shift $y_c$ since $(y_c+\varepsilon-y)^{-1} = (y_c-y)^{-1} - \varepsilon(y_c-y)^{-2} + \mathcal{O}(\epsilon^2)$. 
For a stable fixed trajectory $\mathbf G^\ast$ is a genuine attractor, i.e.\ $\boldsymbol\delta$ is subleading with respect to $\mathbf G^\ast/(y_c-y)$, if and only if all other eigenvalues satisfy $\mathrm{Re}\,\mu<1$.
We require this stability criterion for each point of the phase diagrams, which excludes saddle points that the flow merely passes close to.
For the few parameter points where the ratios approach the fixed trajectory very slowly, the integration is repeated with $s_{\max}$ increased from $150$ to $500$, $2000$ and $8000$ until the criterion is satisfied.

\paragraph*{Check against the closest analytical fixed trajectory.}
As an independent check, we compare the numerical fixed trajectory to the exact solutions of the algebraic problem \cref{eq:fixedtraj}.
These are obtained by a multi-start Newton method (automatic differentiation for the Jacobian), applied to $\beta_i(\mathbf r)-r_i\beta_{\rm ref}(\mathbf r)=0$ from the seeds $\mathbf r=\mathbf 0,\pm\mathbf 1$ and $500$ random seeds drawn uniformly from $[-5,5]^{7}$; a fixed trajectory is accepted if the residual is below $10^{-8}$ and it differs from all previously found fixed trajectories by more than $10^{-6}$.
Because the fixed trajectories do not depend on the bare couplings, this search is performed once per $(N,M,N_p)$ and reference coupling rather than for every point $(\tilde U,\tilde\VH)$.
For every stable numerical fixed trajectory we then identify the closest analytical fixed trajectory $\mathbf r_{\rm an}$ and take $\|\mathbf r^\ast-\mathbf r_{\rm an}\|_2$ as the figure of merit.
Where the search box did not contain the true fixed trajectory (some ratios reach $|r_i|\sim 50$ for $N_p=3$), the search was repeated with seeds in $[-100,100]^7$ and $2000$ starts.
With this, numerical and closest analytical fixed trajectory coincide to between $10^{-8}$ and $10^{-14}$ for all investigated $(N,M,N_p)$, so the exponents \cref{eq:sc_swave,eq:sc_dwave,eq:gCDW,eq:giCDW,eq:gSDW,eq:giSDW,eq:gFDW,eq:giFDW,eq:gSFDW,eq:giSFDW} and the leading channels reported below can be evaluated equivalently at $\mathbf G^\ast$ or at the analytical fixed trajectory.
The instabilities shown in the PRG phase diagrams are the leading analytical instabilities of the closest analytical fixed trajectory to the numerical one, which is the one approached by the flow for the given bare couplings.

\section{Test vertex projections}\label{app:sec:test_vertex_projections}

\subsection{Formalism}\label{app:sec:test_vertex_projections:formalism}

An infinitesimal source field $\Delta^{X}_0( k)$ with the channel $X$ and generators $M,\, T$ coupling to a fermion bilinear 
\begin{align}
    \mathcal{O}^{\rm SC}( k)
    &=
    \sum_{\sigma_1\sigma_2\tau_1\tau_2}
    \psi_{ k,\sigma_1\tau_1}\,
    M^\sigma_{\sigma_1\sigma_2}
    T^\tau_{\tau_1\tau_2}
    \psi_{- k,\sigma_2\tau_2}
    \quad ,
    \nonumber \\
    \mathcal{O}^{\rm DW}_{{Q}}( k)
    &=
    \sum_{\sigma_1\sigma_2\tau_1\tau_2}
    \bar\psi_{ k+ Q,\sigma_1\tau_1}\,
    M^\sigma_{\sigma_1\sigma_2}
    T^\tau_{\tau_1\tau_2}
    \psi_{ k,\sigma_2\tau_2}
    \quad ,
    \label{eq:bilinear}
\end{align}
is added to the action
\begin{equation}
    \mathcal{S}
    \to
    \mathcal{S}
    -
    \int_K
    \left(
        \bar\Delta^{X}_0( k)\,
        \mathcal{O}^{\rm X}({k})
        +
        \Delta^{X}_0( k)\,
        \bar{\mathcal{O}}^{\rm X}({k})
    \right)
    \quad .
\end{equation}
The physical response to the source field, the susceptibility, is given by
\begin{equation}
    \chi^X = 
    \frac{
        \partial \ln \mathcal Z
        }{
        \partial \Delta_0^X \partial \bar \Delta_0^X
    }
    = \braket{\mathcal O^X \bar{\mathcal{O}}^X}_c
    \quad.
\end{equation}
where the $\langle\ldots\rangle_c$ denots the connected correlation function.
During the flow, the response vertex $\Delta^X$, which couples the source $\Delta^X_0$ to the bilinears, and the susceptibility get renormalized. 

In the one-loop approximation, integrating out a thin shell at scale $\Lambda$ yields a linear flow equation
\begin{align}
    \frac{d\Delta^X(y)}{dy} &= 
    -\Gamma^{(4),X}(y)\,
    \frac{d\Pi_X}{dy}\,
    \Delta^X(y),
    \label{eq:testvertex_flow}
    \\
    \frac{d \chi^X(y)}{dy} &= 
    \bar{\Delta}^X(y) \,
    \frac{d\Pi_X}{dy}\,
    \Delta^X(y)
    \label{eq:susceptibility_flow}
\end{align}
where $\Gamma^{(4),X}(y)$ is the effective interaction projected on the channel $X$. 
On the patches, $\Delta^X$ are vectors and the projection is a matrix in patch space whose eigenvalues are the channel couplings $g_i^{\rm X}$ of \cref{sec:van_hove_patch_model:instability_classification_via_test_vertices}.
The most negative eigenvalue of this matrix at the critical scale determines the leading instability and its form factor.
Equivalently to \cref{eq:testvertex_flow_main}, Eq.~\eqref{eq:testvertex_flow} is the ladder (RPA) resummation of the channel with the running interaction: the response vertex dressed by one bubble and one interaction line gives $d\Delta/dy=-\Gamma^{(4),X}\Delta$ when the bubble derivative is expressed in terms of $dy$.
The spin and flavor indices in \cref{eq:susceptibility_flow} are contracted and there is an implied integration over the internal fermions.
We normalize $\Delta^X_0=1$.

\subsection{Susceptibility exponents}\label{app:sec:test_vertex_projections:susceptibility}

The response vertex $\Delta^X(y)$ itself is not an observable, the physical response is the susceptibility $\chi^X(y)$. 

Along a fixed trajectory the couplings approach $g^X(y)=G^X/(y_c-y)$, so that \cref{eq:testvertex_flow} integrates to the pure power law,
\begin{equation}
    \Delta^X(y) \sim (y_c-y)^{\beta^X},
\end{equation}
with $\beta^X$ the linear combination of $G$'s appearing in \cref{eq:sc_swave,eq:sc_dwave,eq:gCDW,eq:giCDW,eq:gSDW,eq:giSDW,eq:gFDW,eq:giFDW,eq:gSFDW,eq:giSFDW}.
Inserting this into \cref{eq:susceptibility_flow} and using $d \Pi_X/dy|_{y\rightarrow y_c}=\mathrm{const.}$ (1 for $\Pi_-$ and $d_0$ for $\Pi_+$) near the critical scale,
\begin{equation}
    \chi^X(y) 
    \simeq 
    \frac{d \Pi_X}{dy}\Big|_{y=y_c}
    \int^y \! dy'\,(y_c-y')^{2\beta^X}.
\end{equation}
Two regimes follow from the convergence of this integral. 
For $2\beta^X+1>0$, the integral is dominated by its lower limit and $\chi^X(y)$ saturates to a finite value as $y\to y_c$, i.e., the channel is enhanced but does not truly diverge. 
For $2\beta^X+1<0$, the integral is dominated by the endpoint $y'\to y_c$, giving
\begin{equation}
    \chi^X(y) \sim (y_c-y)^{2\beta^X+1} \;\xrightarrow{\,y\to y_c\,}\; \infty .
\end{equation}
Defining the susceptibility exponent
\begin{equation}
    \alpha^X = 2\beta^X + 1 ,
    \label{app:eq:alpha_beta_relation}
\end{equation}
the divergence condition is $\alpha^X<0$, equivalently $\beta^X<-1/2$, which is the criterion quoted in \cref{sec:van_hove_patch_model:instability_classification_via_test_vertices} and matches \cite{linChiralTwistHigh$T_c$2019}. 
Since the mapping $\alpha^X=2\beta^X+1$ is monotonic, ranking channels by the most negative $\beta^X$ (response vertex exponent) is equivalent to ranking them by the most negative $\alpha^X$ (susceptibility exponent), so the leading-instability identification in \cref{sec:van_hove_patch_model:instability_classification_via_test_vertices} is unaffected by working with $\beta^X$ directly. 
However, only $\alpha^X$ carries the direct meaning of a power law of a physical response function: a channel with $-1/2<\beta^X<0$ is still formally attractive ($g^X<0$ at $y_c$), but its susceptibility does not diverge. 
This is why the divergence criterion in the main text is formulated in terms of $\beta^X$ relative to $-1/2$, and not of the sign of $\beta^X$ alone.

\subsection{Trace identities for generalized Gell-Mann matrices}\label{app:sec:test_vertex_projections:trace_identities_for_generalized_gell_mann_matrices}

For a normalized traceless generator $\lambda^i$ with $\mathrm{Tr}[\lambda^i\lambda^j]=\delta^{ij}$:
\begin{align}
    D_{\sigma_1'\sigma_2'\sigma_1\sigma_2}(\lambda^i)^\dagger_{\sigma_2\sigma_1'}\lambda^i_{\sigma_1\sigma_2'} &= \mathrm{Tr}[(\lambda^i)^\dagger\lambda^i] = N , \label{app:eq:D_T_ph}
    \\
    E_{\sigma_1'\sigma_2'\sigma_1\sigma_2}(\lambda^i)^\dagger_{\sigma_2\sigma_1'}\lambda^i_{\sigma_1\sigma_2'} &= \mathrm{Tr}[(\lambda^i)^\dagger]\,\mathrm{Tr}[\lambda^i] = 0,\label{app:eq:E_T_ph}
    \\
    D_{\sigma_1'\sigma_2'\sigma_1\sigma_2}(\lambda^i)^\dagger_{\sigma_2'\sigma_1'}\lambda^i_{\sigma_1'\sigma_2'}
    &=
    \mathrm{Tr}[(\lambda^i)^\dagger\lambda^i]
    =N \label{app:eq:D_T_pp}
    \\
    E_{\sigma_1'\sigma_2'\sigma_1\sigma_2}(\lambda^i)^\dagger_{\sigma_2'\sigma_1'}\lambda^i_{\sigma_1'\sigma_2'}
    &=
    \mathrm{Tr}[((\lambda^i)^\dagger)^T\lambda^i]
    =\pm N \label{app:eq:E_T_pp}
\end{align}
where the $\pm$ depends on $\lambda^i$ being symmetric or anti-symmetric.
For the identity $\mathbf{1}_\sigma$:
\begin{align}
    D_{\sigma_1'\sigma_2'\sigma_1\sigma_2}\delta_{\sigma_2\sigma_1'}\delta_{\sigma_1\sigma_2'} &= \mathrm{Tr}[\mathbf{1}_\sigma] = N ,\label{app:eq:D_1_ph}
    \\
    E_{\sigma_1'\sigma_2'\sigma_1\sigma_2}\delta_{\sigma_2\sigma_1'}\delta_{\sigma_1\sigma_2'} &= \mathrm{Tr}[\mathbf{1}_\sigma]^2 = N^2.\label{app:eq:E_1_ph}
    \\
    D_{\sigma_1'\sigma_2'\sigma_1\sigma_2}\delta_{\sigma_2'\sigma_1'}\delta_{\sigma_1\sigma_2} &= \mathrm{Tr}[\mathbf{1}_\sigma] = N ,\label{app:eq:D_1_pp}
    \\
    E_{\sigma_1'\sigma_2'\sigma_1\sigma_2}\delta_{\sigma_2'\sigma_1'}\delta_{\sigma_1\sigma_2} &= \mathrm{Tr}[\mathbf{1}_\sigma] = N ,\label{app:eq:E_1_pp}
\end{align}
Identical identities hold in flavor space with $N \to M $.

\subsection{Superconducting channel}\label{app:sec:test_vertex_projections:superconducting_channel}
We calculate the flow of the response response vertex for the pairing bilinear \cref{eq:bilinear} where the $M$ ($T$) is an anti-symmetric generator of the spin (flavor) space while the flavor (spin) generator $T$ ($M$) is the identity matrix $\mathbf{1}_\tau$ ($\mathbf{1}_\sigma$)
\begin{align}
    \frac{d \Delta^{\rm SC}( k) X_{a',b'}}{dy}
    &=
    -
    \sum_{a,b  k'}
    \Gamma_{a',b',a,b}^{(4)}( k, - k,  k', - k')
    \Delta^{\rm SC}( k') X_{a,b}
    \quad ,
\end{align}
where we used the multi-indices $a=(\sigma,\tau)$.
Now we project onto the channel pairing channel and contract both sides with $X^\ast_{a',b'}$ and sum over $a'$ and $b'$.
On the same time we exploit the SU($N$)$\times$SU($M$) invariance of the vertex $\Gamma^{(4)}$ and denote its spin/flavor dependence via the matrices $D$ and $E$.
\begin{align}
    \frac{d \Delta^{\rm SC}( k)}{dy}
    =-
    \frac{1}{\mathcal N}
    \sum_{ k'}
    \sum_{\substack{\sigma_1' \sigma_2' \tau_1' \tau_2'\\ \sigma_1 \sigma_2 \tau_1 \tau_2}}
    M_{\sigma_1' \sigma_2'}^\ast
    T_{\tau_1' \tau_2'}^\ast
    \Big[
        &
        -\varphi\,
        D_{\sigma_1' \sigma_2' \sigma_1 \sigma_2}
        D_{\tau_1' \tau_2' \tau_1 \tau_2}
        -
        \phi\,
        D_{\sigma_1' \sigma_2' \sigma_1 \sigma_2}
        E_{\tau_1' \tau_2' \tau_1 \tau_2}
        \nonumber \\
        &
        +
        \tilde \phi\,
        E_{\sigma_1' \sigma_2' \sigma_1 \sigma_2}
        D_{\tau_1' \tau_2' \tau_1 \tau_2}
        +
        \tilde \varphi\,
        E_{\sigma_1' \sigma_2' \sigma_1 \sigma_2}
        E_{\tau_1' \tau_2' \tau_1 \tau_2}
    \Big]
    M_{\sigma_1 \sigma_2}
    T_{\tau_1 \tau_2}\,
    \Delta^{\rm SC}( k')\,,
\end{align}
where $\varphi, \phi, \tilde \varphi$ adn $\tilde \phi$ are evaluated at $( k , - k,  k', - k')$ and $\mathcal N =\mathrm{Tr}[M^\dagger M]\,\mathrm{Tr}[T^\dagger T]$.
The contraction over the spin and flavor indices can be simplified using \cref{app:eq:D_T_pp,app:eq:E_T_pp,app:eq:D_1_pp,app:eq:E_1_pp}.
In total we get depending on the choice of $M$ and $T$
\begin{align}
    \Gamma^{(4), \rm{SC}, \sigma}
    &= 
    -
    \left(
        \varphi
        +
        \phi
        +
        \tilde{\phi}
        + 
        \tilde{\varphi}
    \right)
    \nonumber\\
    \Gamma^{(4), \rm{SC}, \tau}
    &= 
    -
    \left(
        \varphi 
        -
        \phi 
        -
        \tilde{\phi} 
        + 
        \tilde{\varphi}
    \right)
    \quad.
\end{align}
Exchanging the two incoming or the two outgoing legs does not change the momentum structure, therefore $\varphi = \tilde{\varphi}$ and $\phi = \tilde{\phi}$.
We restrict the momenta on the patches $k\rightarrow \mathbf P_\alpha, \, k' \rightarrow \mathbf P_\beta$.
If $\alpha = \beta$, we find $\varphi = g_4$ ($\phi=h_4$) and if $\alpha \neq \beta$ we find $\varphi = g_3$ ($\phi=h_3$).
For the pairing vertex, the particle-particle loop enters with the opposite sign of the particle-hole loop and with a factor $1/2$ from the two identical internal fermions, such that $d\Delta/dy=\tfrac12\Gamma^{(4),\rm SC}\Delta$.
That gives for the flow of the test vertex
\begin{align}
    \frac{d \Delta^{\mathrm{SC}}_{\sigma/\tau}(\alpha)}{dy}
    &=
    -(g_4\pm h_4) \Delta^{\mathrm{SC}}_{\sigma/\tau}(\alpha) 
    -(g_3\pm h_3) \sum_{\beta\neq\alpha}
    \Delta^{\mathrm{SC}}_{\sigma/\tau}(\beta) \,.
\end{align}
Solving this set of differential equations gives the non-degenerate $s$-wave eigenvalue $g_{\sigma/\tau}^{\rm{SC,s}} = g_4 \pm h_4 + (N_p-1)(g_3 \pm h_3)$ (eigenvector $(1,\dots,1)$ in patch space) and the $(N_p-1)$-fold degenerate eigenvalue for the $d$-wave pairing states $g_{\sigma/\tau}^{\rm{SC,d}} = g_4 \pm h_4 - (g_3 \pm h_3)$.

\subsection{Density-wave channels}\label{app:sec:test_vertex_projections:density_wave_channels}

The projection of the vertex decomposition~\eqref{eq:vertex_decomposition} onto the four DW source fields $\Delta^{\rm DW}( k,  q) M^\sigma_{\sigma_1\sigma_2}T^\tau_{\tau_1\tau_2} $, using the trace identities \cref{app:eq:D_T_ph,app:eq:E_T_ph,app:eq:D_1_ph,app:eq:E_1_ph}, yields
\begin{align}
    &\Gamma^{(4),\rm CDW}  = -\varphi - M \phi + N \tilde\phi + N M \tilde\varphi, \nonumber\\
    &\Gamma^{(4),\rm SDW}  = -\varphi - M \phi, \nonumber\\
    &\Gamma^{(4),\rm FDW}  = -\varphi + N \tilde\phi, \nonumber\\
    &\Gamma^{(4),\rm SFDW} = -\varphi.
    \label{eq:test_vertex_analysis}
\end{align}
The $M$ and $T$ matrices for the orders are given in \cref{tab:OP_generators}.
The factors $N ,\ M $ come from \cref{app:eq:E_1_ph}.
$\varphi, \phi, \tilde \varphi$ and $\tilde \phi$ are evaluated at $( k+q , k', k, k'+q)$, the PHD momentum convention.

The $d$-wave (equivalently, imaginary $s$-wave) density-wave couplings follow by imposing $\Delta^{\rm DW}_{M,T}(k,q) = - \Delta^{\rm DW}_{M,T}(k,-q)$ ($\Delta = - \Delta^\ast$) and solving the resulting set of differential equations.
We restrict the momenta to patches $k\rightarrow \mathbf P_\alpha, \, k' \rightarrow \mathbf P_\beta$
\begin{align}
    \frac{d \Delta^{\rm DW}(\mathbf P_\alpha)}{dy}
    &=
    -g^{\rm DW, intra}\Delta^{\rm DW}(\mathbf P_\alpha)
    -g^{\rm DW, inter}\Delta^{\rm DW}(\mathbf P_\beta)
    \label{eq:DW_ODE_system}
\end{align}
where $g^{\rm DW, intra}$ is \cref{eq:test_vertex_analysis} evaluated at $\mathbf P_\alpha = \mathbf P_\beta$ which means $( k+q , k',  k,  k'+q)\rightarrow (\mathbf P_\gamma, \mathbf P_\alpha, \mathbf P_\alpha, \mathbf P_\gamma)$ with $\alpha \neq \gamma$.
For $g^{\rm DW, inter}$ we evaluate \cref{eq:test_vertex_analysis} at $\mathbf P_\alpha + q= \mathbf P_\gamma$ which means $( k+q , k',  k,  k'+q)\rightarrow (\mathbf P_\gamma, \mathbf P_\gamma, \mathbf P_\alpha, \mathbf P_\alpha)$ with $\alpha \neq \gamma$ and nesting vector $q$.

Solving \cref{eq:DW_ODE_system} yields the $d$-wave (imaginary) and $s$-wave (real) couplings
\begin{align}
    g^{r/iDW}&= 
    g^{\rm DW, intra}
    \pm 
    g^{\rm DW, inter}
\end{align}
where the first term is $\propto g_{1/2}/h_{1/2}$ and the second term is $\propto g_3/h_3$. 
The remaining $d$-wave (imaginary $s$-wave) couplings follow in the same manner.
Inserting those with the correct prefactors gives ~\cref{eq:gCDW,eq:giCDW,eq:gSDW,eq:giSDW,eq:gFDW,eq:giFDW,eq:gSFDW,eq:giSFDW} depending on the choice of $M$ and $T$.
\paragraph*{Imaginary character of the iCDW.}
The iCDW order parameter is
\begin{equation}
  \Delta^{\mathrm{iCDW}}=\sum_k d_{x^2-y^2}(k)\,
  \braket{\psi^\dagger_{k+Q}\,\mathbf 1_\sigma\mathbf 1_\tau\,\psi_{k}},
\end{equation}
with the real form factor $d_{x^2-y^2}(k)=\cos k_x-\cos k_y$ (nodal lines along $\Gamma$--$M$), which obeys $d_{x^2-y^2}(k+Q)=-d_{x^2-y^2}(k)$ at the nesting vector, $2Q\equiv0$.
Hermitian conjugation gives $\braket{\psi^\dagger_{k+Q}\psi_k}^\ast=\braket{\psi^\dagger_{k}\psi_{k+Q}}$. 
Relabeling $k=k'+Q$ in the sum,
\begin{align}
  \bigl(\Delta^{\mathrm{iCDW}}\bigr)^\ast
  &=\sum_{k} d_{x^2-y^2}(k)\braket{\psi^\dagger_{k}\psi_{k+Q}}
   =\sum_{k'} d_{x^2-y^2}(k'+Q)\braket{\psi^\dagger_{k'+Q}\psi_{k'}}\nonumber\\
  &=-\Delta^{\mathrm{iCDW}},
\end{align}
so $\Delta^{\mathrm{iCDW}}$ is purely imaginary.
This is a bond-current order (staggered orbital currents, loop currents)~\cite{christosModelDwaveSuperconductivity2023, ghoshInterplayStaggeredFlux2002}.
Since a time-reversal-invariant (spinless, $\Theta=K$) ground state requires a real $\Phi$, it breaks time-reversal symmetry.
The same argument shows that the order parameters of the imaginary SDW, FDW and SFDW are imaginary as well, \textit{i.e.} bond-current orders. 
Whether they also break time reversal depends on how time reversal acts on the spin and flavor indices. 
For the electron spin ($N=2$, $\Theta=i\sigma_yK$) spin-odd bilinears are T-odd, so the real SDW breaks time reversal and the iSDW is a time-reversal-symmetric staggered spin-current order; for a flavor index transforming as $\Theta=K$ the roles are reversed.
\section{TUfRG: implementation details}\label{app:sec:tufrg_implementation_details}

\subsection{Truncated-unity scheme}\label{app:sec:tufrg_implementation_details:truncated_unity_scheme}

We identify the external momentum dependence in the argument of a propagator in each channel with momentum~$q$.
As the instability is dominated by this momentum, the dependence on the other two external momenta $k,k'$ can be treated with a lower resolution. 
To do so, it is expressed in terms of a form factor expansion, \textit{i.e.}, 
\begin{align}
    V^{\rm{X},\Lambda}(q;k,k') = 
    \sum_{l,l'}
    V^{\rm{X},\Lambda,(l,l')}(q)
    f_{l^{\phantom{'}}}^\ast(k) 
    f_{l'}^{\phantom{\ast}}(k')
    \nonumber \\
    V^{\rm{X},\Lambda,(l,l')}(q) =
    \int_k
    \int_{k'}
    f_{l^{\phantom{'}}}(k)
    f_{l'}^\ast(k')
    V^{\rm{X},\Lambda}(q;k,k')\,.
    \label{app:eq:ff_projection}
\end{align}
where the form factors form an orthonormal basis, \textit{i.e.}, 
\begin{align}
    \hspace{-0.3cm}\sum_l 
    f_{l}^\ast(k) 
    f_{l}^{\phantom{\ast}}(k')
    = \delta(k\!-\!k')\nonumber \\
    \int_k
    f_{l^{\phantom{'}}}^\ast(k) 
    f_{l'}^{\phantom{\ast}}(k)
    =
    \delta_{l,l'}\,,
\end{align}
and the sum $\sum_{l,l'}$ is complete, but will be truncated in the numerical implementation.
The form factor expansion can be used to redefine the bubble derivatives as
\begin{align}
    \dot\Pi_\pm^{\Lambda,(n,m)}(q)
    = 
    &\frac{d}{d\Lambda}
    \int_k 
    f_n(k)\,
    f_m^\ast(k)
    \mathcal{G}^{\Lambda,0}(i\omega,k+q)
    \mathcal{G}^{\Lambda,0}(i\omega,\mp k)
    \,,\label{eq:bubble_derivatives_ffexpansion}
\end{align}
which simplifies the momentum structure of the flow equations to
\begin{align}
    \frac{d}{d\Lambda}
    &
    \varphi^{{\rm X},\Lambda,(l,l')}(q)
    =
    \sum_{l,l'}
    \varphi^{{\rm Y},\Lambda,(l,a)}(q)
    \dot\Pi_\pm^{\Lambda,(a,b)}(q)
    \varphi^{{\rm Z},\Lambda,(b,l')}(q)\,,
\end{align}
with the indices X,Y,Z as given in \cref{eq:pp_V,eq:pp_W,eq:phd_V,eq:phd_W,eq:phc_V,eq:phc_W,}.
The form factors used here are plane waves $f_l(k)=e^{i k\cdot R_l}$ with lattice vectors $ R_l$ up to the 4th-neighbor shell (see below); $q$ is the transfer momentum kept explicit.
The same expansion is used for $\phi$, and the momentum relabeling is given in \cref{app:eq:bosonic_parametrization}.

\subsection{Divergence analysis}\label{app:sec:tufrg_implementation_details:divergence_analysis}

To identify an instability, the diagrammatic channels at the end of the flow, $\Lc$, are transformed into physical ones.
This is trivial for the pairing instabilities.
For divergences in the particle-hole channel, one starts at \cref{eq:test_vertex_analysis}, identifies the momentum as the one of the particle-hole crossed and utilizes the anti-symmetry $\tilde{\varphi}^{\mathrm{PHC}} = \varphi^{\mathrm{PHD}}$ and likewise for $\phi$.
Finally one gets 
\begin{align}
    &\Gamma^{(4),\rm{CDW}} 
    = 
    -
    \varphi^{\rm PHC}
    - 
    M \phi^{\rm PHC} 
    + 
    N \phi^{\rm PHD} 
    + 
    N M \varphi^{\rm PHD} \label{eq:tufrg_CDW}
    \\
    &\Gamma^{(4),\rm{SDW}} = -\varphi^{\rm PHC} - M \phi^{\rm PHC}\label{eq:tufrg_SDW}\\
    &\Gamma^{(4),\rm{FDW}} = -\varphi^{\rm PHC} + N \phi^{\rm PHD}\label{eq:tufrg_FDW}\\
    &\Gamma^{(4),\rm{SFDW}} = -\varphi^{\rm PHC}\label{eq:tufrg_SFDW}
\end{align}
In the $M=1, \phi=0$, SU($NM$) invariant case the SDW, FDW and SFDW fall together as $-\varphi^{\rm PHC}$ and the CDW takes the well established form $N \varphi^{\rm PHD}-\varphi^{\rm PHC}$ \cite{honerkampUltracoldFermionsSUN2004}.
The momentum structure is then determined by analyzing the diverging components of the largest effective interaction.

\subsection{Numerical parameters}\label{app:sec:tufrg_implementation_details:numerical_parameters}

All TUFRG calculations are performed for a square (triangular) lattice with nearest-neighbor hopping $t=1$ at Van Hove filling $\mu_{\rm VH}/t=0$ ($\mu_{\rm VH}/t = 2.0$).
The Brillouin zone is discretized with transfer momentum points on the $\Gamma$-$X$/$\Gamma$-$Y$ ($\Gamma$-$M$/$\Gamma$-$K$) axis divided into 10 segments, filled to the full zone using rotational symmetry.
Form factors include plane waves up to the 4th-neighbor shell, yielding 41 (61) form factors per channel.
The bubble integrals are evaluated by adaptive triangulation of the Brillouin zone with relative/absolute error tolerances $10^{-5}/10^{-7}$.
Bubble integrals are precomputed as functions of temperature on a Chebyshev grid ($[\log_{10}(W)-5,\log_{10}(W)]$, 5 nodes) and interpolated during the flow, substantially reducing computational cost.
The flow is stopped when any vertex component exceeds $3W$; the initial scale is $\Lambda_0=W$, where $W$ is the bandwidth.
The bare vertex enters the on-site form factor of all three channels as $\varphi_0=U$ and $\phi_0=-\VH$ [\cref{eq:Utilde}].
No self-energy feedback is included.
The flow scheme employed is the temperature flow which is done by regularizing the bare propagator as $\mathcal{G}^{T,0}({k}, i\omega) = T^{1/2}/(i\omega - E({k}))$ \cite{salmhoferFermionicRenormalizationGroup2001}.

\section{Exact flavor duality}\label{app:sec:exact_flavor_duality}

The labels $\sigma$ and $\tau$ are interchangeable.
Interchanging them maps $D_\sigma\leftrightarrow D_\tau$ and $E_\sigma\leftrightarrow E_\tau$, so that in \cref{eq:vertex_decomposition} the structures $D_\sigma E_\tau$ and $E_\sigma D_\tau$ are exchanged.
For the bare vertex of \cref{eq:Utilde}, $\Gamma^{(4)}_0=- UD_\sigma D_\tau- V_{\rm H}D_\sigma E_\tau+  V_{\rm H}E_\sigma D_\tau+  U E_\sigma E_\tau$, this gives the same vertex with $\VH\to-\VH$ and $N\leftrightarrow M$.

Hence the model with parameters $(N,M,U,\VH)$ is the same model as $(M,N,U,-\VH)$ with the roles of the two flavor indices interchanged.
For the scalar functions, the interchange acts as
\begin{align}
    (N,M,\varphi,\phi, \tilde \varphi, \tilde \phi)\;\to\;(M,N,\tilde\varphi,\tilde\phi, \varphi, \phi),
    \label{eq:duality}
\end{align}
and on the patch couplings as $g_i\to g_i$, $h_1\to-h_2$, $h_2\to-h_1$, $h_3\to-h_3$, $h_4\to-h_4$.
The flow equations are covariant under this map: \cref{eq:betafunctions} is mapped onto itself, and the order parameters are mapped as (i)SDW$\leftrightarrow$(i)FDW and $\Delta^{\rm SC}_\sigma\leftrightarrow\Delta^{\rm SC}_\tau$, whereas the (i)CDW and (i)SFDW are self-dual (compare \cref{eq:gCDW,eq:giCDW,eq:gSDW,eq:gFDW,eq:gSFDW,eq:giSFDW,eq:sc_swave,eq:sc_dwave}).
Consequently
\begin{equation}
    T_c^{\rm SDW}(N,M,\VH)=T_c^{\rm FDW}(M,N,-\VH)
    \label{eq:Tc_duality}
\end{equation}
holds exactly in any approximation that respects the vertex symmetries, \textit{i.e.}, in the PRG and in the TUFRG, and the phase diagram for $N=M$ is symmetric under $\VH\to-\VH$ with SDW$\leftrightarrow$FDW.

\section{Additional Data}\label{app:sec:additional_data}
This appendix collects additional data that are discussed or mentioned in the main text.

\subsection{PRG Data}\label{app:sec:additional_data:prg_data}

\begin{figure}
    \centering
    \includegraphics[]{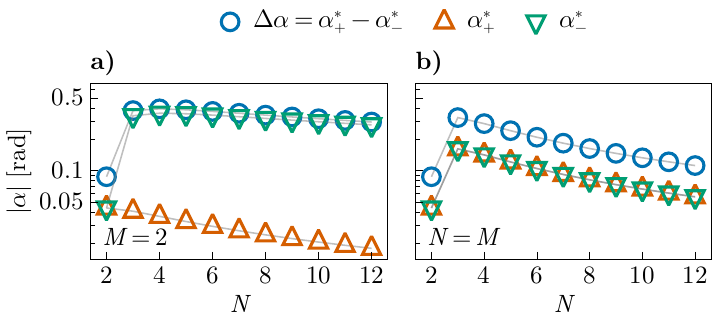}
    \caption{
        The angles $\alpha^\ast_\pm$ above and below $0^\circ$ ($\VH/t\gtrless 0$) for which the PRG iCDW wedge on the square lattice ends and another instability takes over as function of $N$ for
        a) fixed $M=2$ and
        b) $N=M$.
        }
    \label{app:fig:prg_results_square_lattice_icdw_wedge}
\end{figure}
\cref{app:fig:prg_results_square_lattice_icdw_wedge} shows the angles $\alpha^\ast_\pm$ which mark the phase boundary of the iCDW wedge.
For $N=M$, the iCDW wedge is symmetric and $\alpha^\ast_+ = \alpha^\ast_-$ whereas for $N>M$ the wedge is larger on the $\VH<0$ side $|\alpha^\ast_-|>\alpha^\ast_+$.

\begin{figure}[t]
    \centering
    \includegraphics[width=\linewidth]{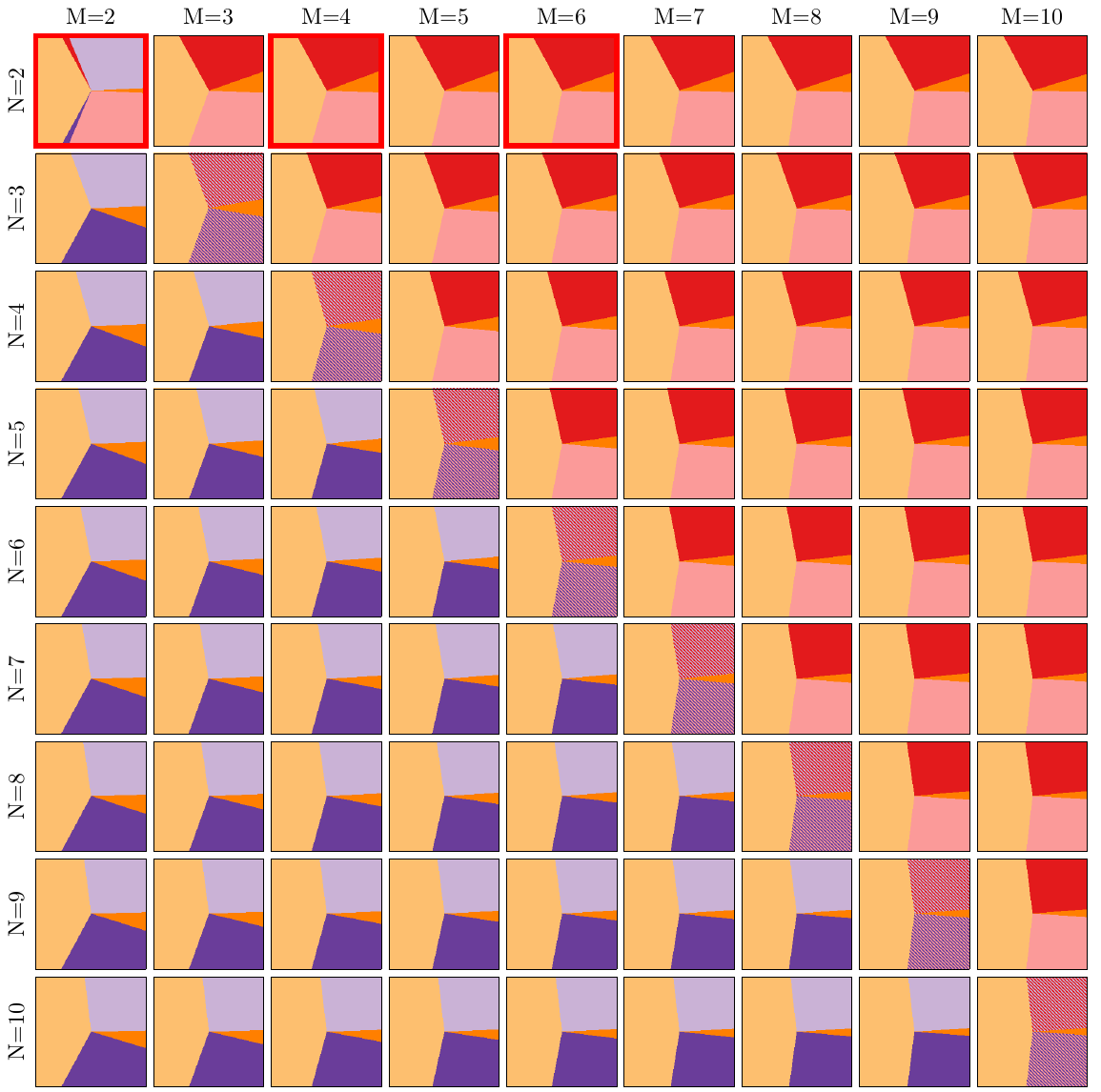}
    \phasekey{\kSDW\kiSDW\kCDW\kiCDW\kFDW\kiFDW}
    \caption{
        Parquet RG phase diagrams as a function of $U$ and $\VH$ for varying $N,M$ and square lattice geometry.
        Columns: $M =2,3,\dots,10$. 
        Row: $N=2,3,\dots,10$.
        The color code indicates the leading instability whereas striped colors mean degeneracy.
        The red frames indicate the combinations shown in \cref{fig:prg_phasediagrams}.
    }
    \label{app:fig:prg_phasediagram_square}
\end{figure}

\begin{figure}[t]
    \centering
    \includegraphics[width=\linewidth]{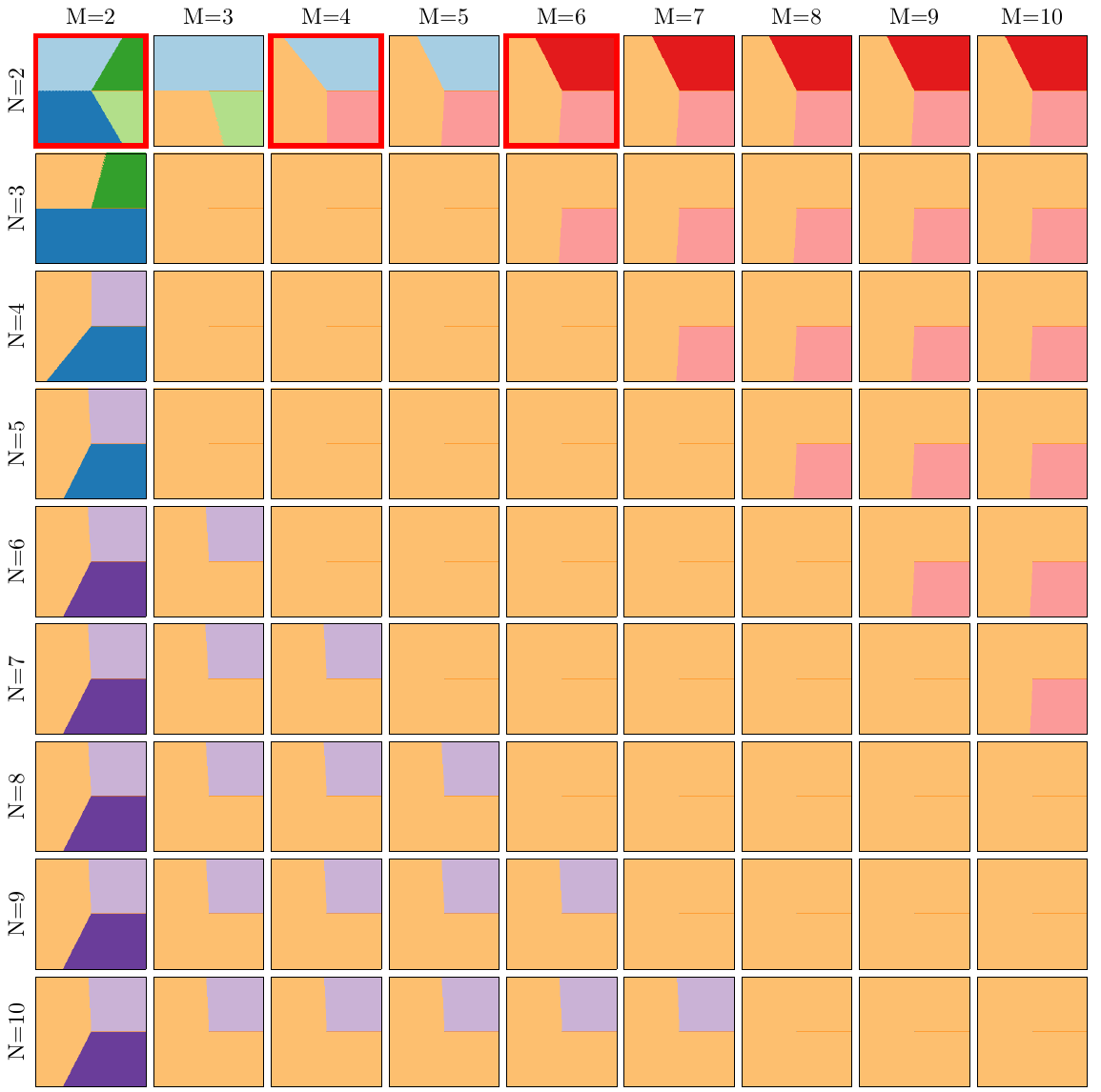}
    \phasekey{\kSCs\kOrbSCs\kSCd\kOrbSCd\kSDW\kiSDW\kCDW\kFDW\kiFDW}
    \caption{
        Parquet RG phase diagrams as a function of $U$ and $\VH$ for varying $N,M$ and triangular lattice geometry.
        Columns: $M =2,3,\dots,10$. 
        Row: $N=2,3,\dots,10$.
        The color code indicates the leading instability whereas striped colors mean degeneracy up to $\delta \beta <0.01$ between the two instabilities.
        Note that in all phase diagrams there is a small sliver of an iCDW instability at or around $V_H=0$ and $U>0$.
        The red frames indicate the combinations shown in \cref{fig:prg_phasediagrams}.
    }
    \label{app:fig:prg_phasediagram_triangular}
\end{figure}
\cref{app:fig:prg_phasediagram_square,app:fig:prg_phasediagram_triangular} show the PRG phase diagrams for further combinations of $N,M$.

\subsection{TUFRG Data}\label{app:sec:additional_data:tufrg_data}

\begin{figure}[t]
    \centering
    \includegraphics[width=0.5\linewidth]{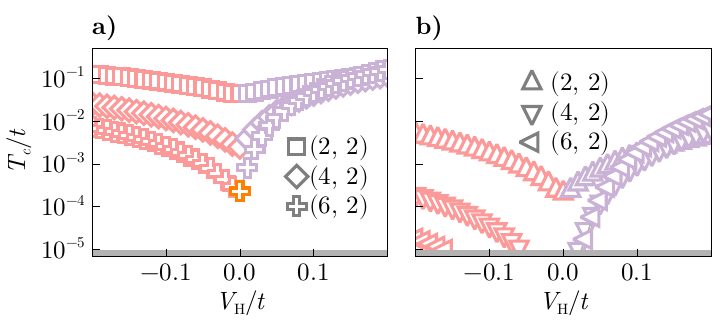}
    \phasekey{\kSDW\kiCDW\kFDW}
    \caption{
        TUfRG instabilities for the square and triangular lattices at $\mu_{\rm VH}$ with $U=3t$ for different values of $N$ at fixed $M=2$.
        a) square lattice
        b) triangular lattice.
        Colors indicate the leading instability.}
    \label{app:fig:tufrg_phasediagram_alternative}
\end{figure}
\cref{app:fig:tufrg_phasediagram_alternative} shows the equivalent data to \cref{fig:tufrg_phasediagram} for fixed $M$ and varied $N$.
By the duality \cref{eq:Tc_duality}, these data are the mirror image of \cref{fig:tufrg_phasediagram}, $T_c^{\rm FDW}(N,2,\VH)=T_c^{\rm SDW}(2,N,-\VH)$, and the figure therefore also serves as a check of the implementation.
For $N>M$, the FDW critical scales for $\VH<0$ are boosted relative to the SDW scales at $\VH>0$, mirroring the behavior for $N<M$.

\end{document}